\documentclass[12pt,letterpaper]{article}
\usepackage[T1]{fontenc}
\usepackage{lmodern}
\usepackage[margin=1in]{geometry}
\usepackage{amsmath,amssymb,amsthm,mathtools,bm}
\usepackage{booktabs,array,longtable,enumitem,needspace,setspace}
\usepackage{microtype,xcolor}
\usepackage{tikz}
\usetikzlibrary{calc,positioning}
\usepackage[authoryear,round]{natbib}
\usepackage{sectsty}
\subsectionfont{\fontsize{13}{16}\selectfont}
\paragraphfont{\fontsize{11}{13}\selectfont\bfseries}
\usepackage[hypertexnames=false]{hyperref}
\usepackage{bookmark}
\definecolor{citationblue}{rgb}{0.043,0,0.5}
\hypersetup{colorlinks=true,linkcolor=citationblue,citecolor=citationblue,
 urlcolor=citationblue,bookmarksdepth=2,
 pdfauthor={Drew Fudenberg and Kevin He},
 pdftitle={Off-Path Experimentation and Equilibrium Selection}}
\setlist{itemsep=2pt,topsep=4pt,leftmargin=*}
\setcitestyle{citesep={,}}
\allowdisplaybreaks[2]
\newtheorem{theorem}{Theorem}
\newtheorem{proposition}{Proposition}
\newtheorem{lemma}{Lemma}
\newtheorem{corollary}{Corollary}
\theoremstyle{definition}
\newtheorem{definition}{Definition}
\newtheorem{assumption}{Assumption}

\theoremstyle{remark}

\newcommand{\E}{\mathbb E}

\renewcommand{\P}{\mathbb P}

\newcommand{\Prb}{\mathbb P}

\newcommand{\eps}{\varepsilon}
\newcommand{\1}{\mathbf 1}

\DeclareMathOperator{\Beta}{Beta}

\DeclareMathOperator{\Dir}{Dir}
\DeclareMathOperator{\KL}{KL}
\DeclareMathOperator{\kl}{kl}

\DeclareMathOperator{\SPE}{SPE}
\DeclareMathOperator{\supp}{supp}
\DeclareMathOperator{\dist}{dist}
\DeclareMathOperator{\Opt}{Opt}
\DeclareMathOperator{\BR}{BR}
\DeclareMathOperator{\ri}{ri}

\newcommand{\paperdisplays}{%
 \setlength{\abovedisplayskip}{8pt plus 2pt minus 3pt}%
 \setlength{\belowdisplayskip}{8pt plus 2pt minus 3pt}%
 \setlength{\abovedisplayshortskip}{5pt plus 2pt minus 2pt}%
 \setlength{\belowdisplayshortskip}{5pt plus 2pt minus 2pt}}
\title{Off-Path Experimentation and Equilibrium Selection\thanks{We thank NSF grant 2417162 for financial support. We used GPT-6.2 Astra and Claude Fable 5.2 to generate the initial versions of the proofs  and  counterexamples. We posed the questions and read and edited the LLM output.} }
\author{Drew Fudenberg \and Kevin He}
\date{December 2026}
\begin{document}
\hypersetup{pageanchor=false}
\maketitle
\thispagestyle{empty}
\begin{abstract}
\singlespacing
We study how steady-state learning in finite games selects among Nash equilibria as agents become patient and
long-lived. Call a learning limit \emph{balanced} if it can arise while the planning
horizon remains at least a fixed positive fraction of expected lifetime. In perfect-information games
where no one   moves multiple times on any path, balanced learning
selects the unique subgame-perfect outcome under a no-ties payoff condition.
This conclusion can fail if the same player can act multiple times.
In signaling games with independent prior beliefs, balanced learning limits
are outcome-equivalent to \emph{experimentation-consistent equilibria} for almost all payoffs.
In these equilibria, every off-path signal is strictly unprofitable
for every type. If some types could gain under a different receiver
response to an off-path signal, the receiver's off-path belief is determined by the Kullback-Leibler divergences from the actual response to the sets of responses that make the signal profitable for different types.

\end{abstract}
\newpage
\setcounter{page}{1}
\hypersetup{pageanchor=true}
\onehalfspacing
\paperdisplays

\section{Introduction}

% Suppose that almost no one enters a market. Should we expect incumbents
% to have learned how best to respond to entry? And if entry is
% more profitable for some types of entrant than for others, what should an
% incumbent infer about the entrant who does show up?

% Both questions turn on how often inexperienced agents enter to find out
% what incumbents will do. 

% Suppose potential entrants and incumbents have the same expected
% lifetime. If potential entrants try the market ten times on average
% over their lives, incumbents also see ten entries on average, however
% long they live. If the number of trials grows with the entrant's
% planning horizon, but less than proportionally, the fraction of matches with entry can go to zero
% while the expected number of entrants an incumbent sees goes to
% infinity, giving the incumbents enough experience to learn a  best response.
% Now there are two equally common types of entrant, but one enters twice as
% often as the other. Upon observing entry, an incumbent should then
% assign probability two thirds to the type that experiments more, which may affect the incumbent's best response and whether entry is profitable for either type. 
Equilibrium concepts in game theory such as Nash equilibrium and subgame-perfect equilibrium embody situations where players know opponents' strategies and best respond to them. But when an agent plays a game for the first time, they are typically uncertain about others' behavior and may have to learn their best responses through experimentation. These experiments may in turn be observed by others who are learning to play at the same time and affect which equilibrium will emerge. 

We study how experimentation affects equilibrium selection as
agents become more patient and live longer, using  the steady-state
learning model of \citet{Fudenberg1993}, with geometric lifetimes
as in \citet{fudenberg2018type}. Agents are randomly matched to play an
extensive-form game. They start out uncertain about how their opponents
play and learn from the realized paths of their own matches. In a steady
state the distribution of play that agents learn about is generated
by their optimal learning policies. As agents become patient and
long-lived, \citet{fudenberg2026patient} gives conditions under which
every limit of steady-state play is Nash, regardless of the relative
rates at which patience and lifetimes increase. 

To obtain stronger restrictions on the outcomes of learning,
we study play conditional on reaching information sets whose
probability tends to zero,  and restrict the relative rates at which
agents become patient and long-lived. An agent's \emph{planning horizon} is the number of
periods for which she would have to receive a unit payoff with
certainty and without discounting to obtain the same expected
discounted payoff as receiving a unit payoff in every period of
her life. In the absence of discounting, it equals
her expected lifetime.\footnote{Let $\delta$ be the discount factor conditional on survival
and $\gamma$ the probability of surviving to the next period.
The agent's expected lifetime
is $T=1/(1-\gamma)$, and her planning horizon is $H=1/(1-\delta\gamma)$.} We call a sequence \emph{balanced} if the
planning horizon remains at least a fixed positive
fraction of expected lifetime. Along such a sequence, an incumbent
who expects to see arbitrarily many entrants over his lifetime
also expects to see arbitrarily many within his planning horizon.
We call the limits of steady-state play along these sequences
\emph{balanced learning limits}.

Section~\ref{pos:sec:selection} considers perfect-information games
in which no player moves more than once along a path. Players may hold
correlated beliefs across nodes and be uncertain about Nature's moves,
which must then have full support. Under a prior density bound and a
no-ties condition, balanced learning selects the outcome of the unique
subgame-perfect equilibrium even though players may plan strictly
suboptimal actions in rarely reached subgames.

To prove this result, we show in Lemma~\ref{pos:lem:local} that if the expected number of visits to a node
within an agent's planning horizon tends to infinity, then the agent's limiting play there is optimal no matter how opponents play in rarely reached subgames. This is because if an action that leads to such a rare subgame could be profitable under some continuation play, the agent would have experimented more with it and reached the subgame more often. An additional complication with correlated priors is that a player
might sacrifice payoff at one node to learn how to play at another
that she visits much more often. We use the absence of payoff ties
to bound the benefits of such experimentation. 

By Lemma~\ref{pos:lem:local}, we can replace behavior in rarely reached subgames using backward induction  without creating a profitable deviation or changing the limiting
outcome, proving that balanced learning converges to a subgame-perfect outcome. 
Online
Appendix~\ref{app:conditional} shows the same conclusion holds even when there are payoff ties, provided prior beliefs satisfy an independence condition across subgames.

With repeated moves,  the limiting outcome can fail to be
subgame perfect. We give an example where two players take turns choosing
whether to continue or stop the game. Backward induction predicts
that player~1 chooses In at the start of the game, yet she chooses Out in a balanced learning limit. Player~1 enters precisely when she wants to experiment
at her second move to learn what player~2 does at his second move.
Thus at his first move player~2 encounters only entrants who are
still experimenting. His best reply to the entrants he does
    observe deters experienced opponents from entering.

Section~\ref{sec:signaling} studies what receivers learn about the
composition of the experimenting population in signaling games.
Consider a signal that no type sends in the limit. Suppose that every
type strictly prefers its equilibrium payoff to what it would earn
from that signal, but some type could gain if the receiver responded
differently. The harder it is for a type to rule out a profitable response,
the more often she experiments with the signal and hence the
greater the weight receivers assign to her type relative to
its population share. For each type who could gain, the \emph{information
number} $I$ is the least Kullback--Leibler divergence from the actual
response to one making the signal worthwhile. Under balance, her
expected number of trials of this signal over her lifetime is
asymptotic to $\log H/I$, where $H$ is the planning horizon.
Thus the receiver's limiting posterior weight on each type
that could gain is proportional to its population share
divided by its information number.

 We call a Nash equilibrium \emph{experimentation-consistent} if
every unused signal is strictly unprofitable for every type and,
whenever some type could gain under a different response, the
receiver best responds to the belief induced by his own response.
Section~\ref{sec:stability}
shows that for almost all terminal payoffs the set of limiting
steady-state outcomes is the same for every choice of admissible
priors and every balanced sequence. This set consists of the
outcomes of experimentation-consistent equilibria and includes
every Mertens-stable outcome.

In Section~\ref{sec:entry}, our formula explains why one type enters
twice as often as the other. The resulting belief satisfies the
compatibility criterion of \citet{fudenberg2018type} yet supports
pooling that D1 excludes. In a second game, senders experiment to
rule out responses that are never optimal for the receiver, sustaining
an outcome that violates the Intuitive Criterion.

For generic payoffs, Mertens stability is sufficient but not
necessary for an outcome to be a balanced learning limit.
Our proof of sufficiency uses robustness to perturbations that
require different types to send an unused signal in proportions
that depend on the receiver's response, as do their relative
experimentation frequencies. \citet{Kohlberg1986} requires
robustness only to fixed perturbations. We give an example of
an outcome that is stable in this sense but is excluded by learning.

 Section~\ref{sec:rates} shows that the subgame-perfect outcome
    prediction can fail when $T=CH\log H$ for large $C$. In our
    example, player~1 enters on the order of $\log H$ times per
    lifetime. Player~2 thus sees many entrants over his lifetime
    but expects too few within his planning horizon to justify
    experimenting.

    In signaling games the belief formula still holds at these
    rates. With sufficiently long lifetimes, however, a few senders
    who give up on their best signal after a run of bad luck can
    account for almost all uses of a signal from which they could
    never gain. The same example shows why the strictness condition
    in \citet[Theorem~3]{fudenberg2018type} matters. When each type
    sends a single signal, patient stability and balanced learning
    select the same outcomes for almost all payoffs.

\paragraph{Related Work.}
\citet{fudenberg1988theory,FudenbergKreps1995}
point out that learning leads to Nash equilibrium only if players experiment sufficiently often with non-equilibrium actions.
\citet{Fudenberg1993} introduced the steady-state learning model
and showed that steady-state play approximates Nash equilibrium
when agents become long-lived before becoming patient. Much of
the subsequent literature on equilibrium refinements has retained
this order of limits, now known as patient stability.
\citet{Fudenberg1993} also asked, but did not answer, whether
steady-state learning could justify any refinement of Nash
equilibrium.

As \citet[Section~4.1]{FudenbergKreps1995} points out, mistakes
at rarely reached information sets can be negligible ex ante.
\citet{fudenberg2006superstition} shows how incorrect beliefs
about off-path play can sustain outcomes inconsistent with
subgame perfection. It also notes that an agent with correlated
beliefs may experiment in one part of the tree to learn about
play in another. The paper introduces subgame-confirmed
equilibrium, a Nash equilibrium that prescribes self-confirming
play in every subgame reached by a single deviation from the
equilibrium path. In games with no own ties, it shows that
for every nearly pure subgame-confirmed equilibrium there
are independent Dirichlet priors under which a patiently
stable profile induces the same outcome.\citet{LiPan2026} proves the converse under independence and
regularity conditions on priors, without requiring near purity
or no own ties. Both papers study games of perfect information
in which each player moves at most once along each path.
Agents live for exactly $T$ periods, and the limit as $T\to\infty$
is taken before the limit as $\delta\to1$.

Section~\ref{pos:sec:selection} addresses the questions raised in
Section~7 of that paper about the order of limits, repeated moves,
and correlation of beliefs in a model with geometric lifetimes.

\citet*[Section~7.1]{fudenberg2022CFH} obtains the
backward-induction profile in games with at most one move per player
on each path and no payoff ties when agents observe their opponents'
entire strategies after each match.

\citet{NoldekeSamuelson1993}, \citet{Hart2002}, and
\citet{Gorodeisky2006} study when evolutionary dynamics with rare
mutations select the backward-induction outcome. In signaling games, \citet{NoldekeSamuelson1997} and
\citet*{JacobsenJensenSloth2001} study equilibrium selection through
learning. The first paper introduces occasional perturbations to
buyers' beliefs following unused signals. In the second, trembles
generate observations of otherwise unused signals. 

\citet{fudenberg2018type} uses differences in experimentation  incentives to
order types by how often they send a given signal. Its compatibility
criterion restricts the posterior
odds of two types relative to the prior odds. This paper refines that restriction by computing  the exact posterior odds along balanced limits.  

To study sender behavior, we  combine results on the allocation of experiments across independent alternatives
\citep{Gittins1979,Whittle1980,Weber1992} and the information each trial provides
\citep{LaiRobbins1985,Lai1987,BurnetasKatehakis1996,ChangLai1987,BrezziLai2002}. Under  asymptotically efficient policies, the expected number of trials of a suboptimal arm is asymptotic to the logarithm of the horizon divided by a Kullback--Leibler information number \citep{LaiRobbins1985}. We obtain the analogous result for Bayesian-optimal policies with discounting, allowing the distribution of responses to vary with patience and converge to a pure response. To analyze receiver behavior, we draw on the literature on learning from
  rare events \citep*{fudenberg2017rare}. 
  % Here the response to an experiment
% can change with patience and can converge to a pure action. The
% estimates we need allow for both possibilities.

\citet{fudenberg2020payoff} studies how knowledge of opponents' payoffs
restricts experimentation and gives conditions under which suitable
priors support a given outcome. Our senders consider every receiver response possible.

Type-dependent trembles have a long history in the theory of
refinements. \citet{BanksSobel1987} and \citet{Cho1987} characterize
the stable outcomes of generic signaling games through the posteriors
that trembles by different types can generate at an unused signal,
and \citet{ChoSobel1990} gives conditions under which stability selects
a unique outcome. \citet{fudenberg2021player} interprets trembles as
experiments and orders their sizes across players by comparing
incentives to experiment. Here the relative sizes are determined
exactly, and they depend on the receiver's off-path response. The property of stable sets
that lets us handle this dependence is the one that defines stability
for \citet{Hillas1990}, in the form given by \citet*{HJPV2001}.

\section{Steady-State Learning}\label{mod:section}

There is a unit mass of agents in each player role of a finite
extensive-form game with perfect recall, possibly with moves by Nature. In each period, agents are
randomly matched across roles to play the game once. Each agent
observes the entire realized path in their match,  including Nature's moves.
 She remembers her strategy and the terminal
history of each past match and knows her payoff at every terminal node.
Matching and Nature's draws are independent across
matches. In the signaling games we study, a sender keeps her type for
life, and the receiver learns the sender's type at the end of the
match.

An agent survives to the next period with probability $\gamma\in(0,1)$,
independently of play, and discounts future utility conditional on
survival by $\delta\in(0,1]$. New agents replace those who leave.
Define 
\begin{equation}\label{eq:horizons}
 \beta=\delta\gamma,\qquad b=1-\beta,\qquad
 H=\frac1b,\qquad \eps=1-\gamma,\qquad T=\frac1\eps.
\end{equation}
An agent maximizes expected discounted payoffs with discount factor
$\beta$. Her planning horizon is $H$ and her expected
lifetime is $T$. In a stationary population, the share of agents who
have already played $t$ matches is $\eps\gamma^t$.

Each agent believes that her opponents use fixed but unknown
behavioral strategies. Following \citet{fudenberg2026patient}, we
call each opponent information set a \emph{source}. A node where Nature moves is also a source for a population if agents in that population do not know the probabilities of  Nature's randomization there.  Each source has its own parameter, the
distribution over actions at that source. Conditional on the parameters, agents view draws
as independent across sources and matches.

New agents in each population share a joint prior over their source
parameters, with a separate prior for each sender type in a signaling
game. Agents update by Bayes' rule.  A \emph{policy} maps an agent's
personal history to a distribution over pure strategies for the current
match, which specify actions at all her information sets in the game.
We also call a pure strategy a \emph{plan}. Agents
choose Bayesian-optimal policies. We allow any optimal resolution of
ties.

Write $\pi_i$ for the distribution of plans in role $i$.
For a fixed profile of policies, let $P_{it}(\pi_{-i})$ denote the
distribution of the plan chosen by an agent in role $i$ at age $t$
when opponents' plans are independently drawn in each match from
$\pi_{-i}$ and Nature's moves follow their true distributions.
We use these probabilities throughout when computing outcomes and
evaluating equilibrium play. In a \emph{steady state}, policies are optimal and the
\emph{induced aggregate strategies} reproduce the environment agents face,
\begin{equation}\label{eq:stationary}
 \pi_i=\eps\sum_{t=0}^{\infty}\gamma^t P_{it}(\pi_{-i})
 \qquad\text{for every }i.
\end{equation}
In a signaling game we compute this average separately for each
sender type. By perfect recall, the aggregate mixed strategies have
realization-equivalent behavioral strategies \citep{Kuhn1953}. We use
whichever representation is more convenient. Write
$\mathcal E(\delta,\gamma)$ for the set of steady-state profiles,
allowing the optimal policies to vary. Write $\mathcal O(\pi)$ for the
 distribution over terminal histories under $\pi$, which we call  the \emph{outcome}.

\begin{lemma}\label{mod:response}
For fixed optimal policies the aggregate responses in
\eqref{eq:stationary} are continuous in the opponents' aggregate
strategies. A steady state exists for every $(\delta,\gamma)$.
\end{lemma}
We give the proof in Appendix~\ref{app:local}.

Fix the game, including Nature's randomization probabilities, the sources
for each population, and the priors. Let $(\delta_n,\gamma_n)$ approach
$(1,1)$ at arbitrary relative rates and choose a steady state for
each $n$. We call any accumulation point of the resulting strategy
profiles or of the outcomes they induce a \emph{joint limit}. A result
holds \emph{at every joint rate} if it holds along every sequence
of parameter pairs converging to $(1,1)$.

\begin{definition}[Balanced learning limits]\label{def:balanced}
A sequence $(\delta_n,\gamma_n)\to(1,1)$ is \emph{balanced} if
\begin{equation}\label{eq:rate-condition}
 1-\delta_n\le K(1-\gamma_n)
 \qquad\text{for all }n\text{ and some fixed } K<\infty .
\end{equation}
A \emph{balanced learning limit} is a limit of steady-state profiles
or  steady-state outcomes along some balanced sequence.
\end{definition}

By
\eqref{eq:horizons} and \eqref{eq:rate-condition}, along a balanced sequence 
\begin{equation}\label{eq:relative}
 \frac{H_n}{T_n}
 =\frac{1}{1+\gamma_n(1-\delta_n)/(1-\gamma_n)}
 \in\left[\frac1{1+K},1\right].
\end{equation}
In particular, $\delta_n$ may approach one much faster than $\gamma_n$.
Examples of balanced sequences include $\delta_n=\gamma_n$,
$1-\delta_n=(1-\gamma_n)^2$, and $\delta_n=1$. Taking lifetimes to
infinity at each fixed $\delta<1$ drives $H/T$ to zero. Unless otherwise
stated, we consider balanced sequences.

One implication of \eqref{eq:stationary} will be useful throughout.
If an event occurs with stationary probability $c$, the expected
number of times a new agent experiences it over her lifetime is
\begin{equation}\label{eq:lifetime-count}
 \sum_{t\ge0}\gamma^t\Pr(\text{event at age }t\mid
                      \text{survival to }t)=cT.
\end{equation}
This identity allows the probability of the event to depend on the
agent's age and choices. For instance, all entry might occur in the
first few matches of an entrant's life. Along a balanced sequence,
\eqref{eq:relative} implies that $cT$ diverges if and only if $cH$ diverges.
In a game of perfect
information, we use the divergence of $cH$ to decide where a player
has enough experience with a subgame to learn a best response. In a signaling game we
use $cT$ to calculate the expected number of experiments with an off-path signal made by 
 each sender type.

\paragraph{Priors.}
For a collection $B$ of sources, we will often impose the following
restriction on the prior $q$ over their parameters
\citep[Assumption~1]{fudenberg2026patient}.
\begin{equation}\label{eq:prior}
 q(d\theta)=f(\theta)D(d\theta),\qquad
 D=\bigotimes_{j\in B}\Dir(\alpha_j),\qquad
 0<\underline f\le f\le\overline f<\infty
 \quad D\text{-a.e.}
\end{equation}
Every Dirichlet parameter is strictly positive. We allow any measurable
density satisfying the bounds, including densities that correlate
different sources. Independent uniform priors are an example with
$f=1$. We specify below which collections of sources must be
independent and where we can allow more general priors.

\section{Subgame Perfection under Strict Incentives}\label{pos:sec:selection}

We first establish subgame perfection of balanced learning outcomes when each player moves
at most once on a path and payoffs satisfy a no-ties condition. We then give examples
showing why the result concerns outcomes as opposed to strategy profiles and why repeated moves along the same path can break the result. 

Consider a finite game of perfect information in which no player moves
more than once along any path. A player may have several decision nodes
on mutually exclusive branches. For each player $i$, let $U_i$ be
the nodes where she does not know Nature's randomization probabilities. Her joint
prior over opponents' decision nodes and the nodes in $U_i$ satisfies
\eqref{eq:prior}. Thus she may learn about an opponent's behavior
by observing Nature's moves, or vice versa.

\begin{assumption}[No Own Ties]\label{ass:strict}
At any decision node of player $i$, fix any two
actions $a \ne b$ and any pure continuation profile of the players.
\begin{enumerate}[label=(\roman*)]
\item The two actions give $i$ different expected payoffs at Nature's
true probabilities.
\item Keep Nature's true probabilities after $a$. After $b$, select one pure action for Nature at each node in $U_i$ and retain the true
probabilities at Nature's nodes outside of $U_i$. The two expected payoffs
differ for every such selection.
\end{enumerate}
\end{assumption}

In a game without moves by Nature, a sufficient condition for Assumption~\ref{ass:strict} is that payoffs at all terminal nodes are distinct for each player. Known Nature's randomizations can create ties in backward induction even when all terminal payoffs are distinct: for example, Nature may randomize uniformly between two terminal nodes that give a player payoffs $1$ and $3$, while a different terminal node gives her $2$. These kinds of ties are ruled out by (i). Finally, (ii) rules out additional ties that can arise during the learning process when agents are initially uncertain about Nature's randomization probabilities.

\begin{theorem}[Subgame-Perfect Outcomes]\label{pos:thm:selection}
Consider a finite game of perfect information in which no player moves
more than once along a path. Suppose Nature's mixed action has full support at every node where the randomization probability is unknown to some player population. Under Assumption~\ref{ass:strict} and the density
bound \eqref{eq:prior} on each player's joint prior over her sources,
the unique balanced learning outcome is the outcome of the unique
subgame-perfect equilibrium (SPE).
\end{theorem}

Online Appendix~\ref{app:conditional} presents a variant of Theorem~\ref{pos:thm:selection} that allows payoff ties but imposes an
independence condition on beliefs across subgames. In that case every
balanced learning outcome is induced by an SPE, though the SPE outcome may not be unique.

Fix a balanced sequence of steady states. Since a player cannot affect
which of her decision nodes she reaches, the population frequencies of
actions at each node give the aggregate behavioral strategies
$\sigma^n$. Write $c_h^n$ for the probability of reaching node $h$.
Pass to a subsequence along which $\sigma^n\to\sigma^*$ and, for each
node $h$, $c_h^nH_n$ either diverges to infinity or stays bounded.
Call $h$ \emph{active} in the first case and \emph{inactive} in the
second. An active node may have a vanishing  probability of being reached and be off-path in the limit $\sigma^*$. The root
is active, and every descendant of an inactive node is inactive. By balance, the expected number of visits to an inactive node over an agent's lifetime stays bounded, whereas the expected number of visits to an active node within her planning horizon diverges.

\begin{lemma}[Conditional Optimality]\label{pos:lem:local}
Under the assumptions of Theorem~\ref{pos:thm:selection}, let $\tau$
be any strategy profile that agrees with $\sigma^*$ at every active
node. At each active decision node, every action played with positive
probability under $\sigma^*$ is optimal given the continuation play
under $\tau$. Nature's probabilities remain at their true values
throughout.
\end{lemma}

\begin{proof}[Proof of Theorem~\ref{pos:thm:selection}]
Choose a sequence of steady states with convergent outcomes along a balanced sequence of parameters.
Pass to a subsequence as above. Let $\tau$ agree with $\sigma^*$ at
active nodes and prescribe backward-induction play in each subtree
rooted at an inactive child of an active node. Since every inactive
node is reached with probability zero under $\sigma^*$, these
replacements preserve the limiting outcome.

At active nodes, every action used under $\tau$ is optimal by
Lemma~\ref{pos:lem:local}. At inactive nodes, optimality holds by
construction. Thus $\tau$ is subgame perfect. Assumption~\ref{ass:strict}
makes the SPE unique, and Lemma~\ref{mod:response} and compactness
ensure that a balanced learning outcome exists.
\end{proof}

\paragraph{Intuition for Lemma~\ref{pos:lem:local}.}
Suppose first that the player who moves at an active node $h$ has no other decision nodes. Any action $a$ she plays there with positive limiting
probability leads to an active child. The agent has many opportunities
to learn the consequences of her actions at $h$, so we would expect
her to learn to choose optimally among actions leading to active
children. Replacing play in inactive subtrees preserves the payoff
from each such action, since the conditional probability of reaching
an inactive descendant from an active child tends to zero. 
Now consider a deviation to an inactive child. Under balance, the
expected number of times the agent observes play in that subtree
over her lifetime stays bounded. If some continuation there made the
deviation profitable, she could not confidently rule out this
possibility. Given her many future opportunities to act at $h$, she
would have an incentive to experiment further with the deviation,
contradicting the child's inactivity.

When the player has several decision nodes and her prior beliefs
are correlated, she may be willing to sacrifice payoff at $h$
to learn how to play at another node. Suppose the lemma fails.
Passing to a further subsequence, choose one of the most
frequently reached nodes $h$ at which it fails and write
$s=c_h^nH_n$. At typical histories, the agent assigns probability
bounded away from zero to continuations under which an action
played with positive limiting probability at $h$ entails a loss
bounded away from zero. Her expected discounted number of visits
to $h$ is of order $s$, as is her expected discounted loss from
always taking this action there.

To see why the informational benefits of experimenting at $h$
cannot justify such a loss, consider how much it would cost the
agent to learn directly at her other decision nodes. At nodes
visited no more frequently than $h$, she can learn which actions
are nearly optimal by sampling each of them at a total expected
cost of $o(s)$.

Now consider nodes $v$ visited much more frequently
than $h$, with $c_v^n/c_h^n\to\infty$. Even a small improvement
in decisions at $v$ could justify substantial experimentation
at $h$. By our choice of $h$, the lemma holds at every such
node. Working backward through these nodes, Assumption~\ref{ass:strict}(i)
implies that limiting play at each of them is pure.

Let $a^*$ be the limiting action at $v$ and consider an
alternative $a'$. If $a'$ leads to a subgame visited much more
frequently than $h$, the agent eventually becomes confident
that $a^*$ is strictly better, limiting the value of further
information acquired at $h$. Otherwise, the agent can learn
about $a'$ by trying it directly at $v$. If it is substantially
worse than $a^*$, relatively few trials suffice to establish
this. If its payoff is close to that of $a^*$, each trial
costs little. The proof in Appendix~\ref{app:strict-proof}
uses Assumption~\ref{ass:strict}(ii) to bound the total cost
of learning directly at these more frequently visited nodes.

\subsection{Suboptimal Play off the Equilibrium Path}
\label{pos:sec:profile}

Theorem~\ref{pos:thm:selection} concerns outcomes. The following
game satisfies Assumption~\ref{ass:strict}, yet the limiting strategy
profile can prescribe a strictly suboptimal action off-path.
Player~1 chooses Out, giving $(1,0,0)$, or In. After In,
player~2 chooses Safe, giving $(0,3/4,0)$, or Try, after which player~3
chooses Good, giving $(0,1,1)$, or Bad, giving $(0,0,0)$.

\begin{center}
\begin{tikzpicture}[x=1cm,y=1cm,every node/.style={font=\small},
  move/.style={circle,draw,inner sep=1.8pt,minimum size=5.5mm},
  endpt/.style={circle,fill,inner sep=1.3pt}]
 \node[move] (a) at (0,0) {1};
 \node[move] (b) at (3.3,0) {2};
 \node[move] (c) at (6.6,0) {3};
 \draw (a) -- node[above] {In} (b) -- node[above] {Try} (c)
       -- node[above] {Good} (9.9,0) node[endpt] {}
          node[below=2pt] {$(0,1,1)$};
 \draw (a) -- node[left] {Out} (0,-1.2) node[endpt] {}
              node[below=2pt] {$(1,0,0)$};
 \draw (b) -- node[left] {Safe} (3.3,-1.2) node[endpt] {}
              node[below=2pt] {$(0,3/4,0)$};
 \draw (c) -- node[left] {Bad} (6.6,-1.2) node[endpt] {}
              node[below=2pt] {$(0,0,0)$};
\end{tikzpicture}
\end{center}

The unique SPE is (Out, Try, Good).
With independent uniform priors, player~1 always chooses Out and
player~3 always plans Good. In pays player~1 zero regardless of play,
and information cannot improve on Out. Together with any optimal policy
for player~2, these policies form a steady state with outcome Out.

Let $c$ and $p$ be the probabilities of In and Good. After $t$
observations of Out followed by In, player~2's independent posteriors
are $c\sim\Beta(2,t+1)$ and $p\sim\Beta(1,1)$. Try has a current
expected loss of $1/4$ relative to Safe. Even if it revealed $p$
perfectly, its future benefit would be at most
$\frac{\beta}{1-\beta}\E[c]\E[(p-3/4)_+]
=\frac{\beta}{16(1-\beta)(t+3)}$, since
$\E[c]=2/(t+3)$ and $\E[(p-3/4)_+]=1/32$.
Thus every agent of age at least
$t_\beta=\lceil\beta/[4(1-\beta)]\rceil$ strictly prefers Safe.
If $(1-\delta_n)/(1-\gamma_n)\to k$, their population share tends to
$\exp(-1/[4(1+k)])$, including $e^{-1/4}$ when
$1-\delta=o(1-\gamma)$ or $\delta=1$. These agents expect too few
future visits to justify experimenting. The limiting profile therefore
fails subgame perfection although its outcome is subgame perfect.

\subsection{Repeated Moves}\label{rep:sec:setup}

When a player can move twice along a path,  the limiting outcome
can differ from the unique SPE outcome. The following game, adapted from
\citet[Section~7.1]{LiPan2026}, satisfies the No Own Ties condition from Assumption~\ref{ass:strict}
and uses independent uniform priors.

\begin{center}
\begin{tikzpicture}[x=1cm,y=1cm,every node/.style={font=\small},
  move/.style={circle,draw,inner sep=1.8pt,minimum size=5.5mm},
  endpt/.style={circle,fill,inner sep=1.3pt}]
 \node[move] (a) at (0,0) {1};
 \node[move] (b) at (3.3,0) {2};
 \node[move] (c) at (6.6,0) {1};
 \node[move] (d) at (9.9,0) {2};
 \draw (a) -- node[above] {In} (b) -- node[above] {$h$} (c)
       -- node[above] {Probe} (d)
       -- node[above] {Good} (13.1,0) node[endpt] {}
          node[below=2pt] {$(1,-1)$};
 \draw (a) -- node[left] {Out} (0,-1.2) node[endpt] {}
              node[below=2pt] {$(0,0)$};
 \draw (b) -- node[left] {$g$} (3.3,-1.2) node[endpt] {}
              node[below=2pt] {$(1/100,0)$};
 \draw (c) -- node[left] {Safe} (6.6,-1.2) node[endpt] {}
              node[below=2pt] {$(-8,-1/10)$};
 \draw (d) -- node[left] {Bad} (9.9,-1.2) node[endpt] {}
              node[below=2pt] {$(-9,1)$};
\end{tikzpicture}
\end{center}

Player~2 strictly prefers Bad to Good, so backward induction gives
Safe after $h$. Player~2 therefore prefers $g$ to $h$, and
player~1 chooses In to obtain $1/100$.

Let $c$ be the probability of In, $x$ the probability of $g$ after
In, $q$ the probability of Probe after $(\mathrm{In},h)$, and $p$
the probability of Good after Probe. Player~1 has independent uniform
priors on $x$ and $p$, and player~2 has independent uniform priors on
$c$ and $q$. Player~2 knows that he will choose Bad whenever he gets
the chance. His expected payoff from $h$ at the true $q$ is
$q-(1-q)/10$, so he prefers $h$ to $g$ whenever $q>1/11$.

\begin{proposition}\label{rep:thm:counterexample}
For each $(\delta,\gamma)$ with $H=(1-\delta\gamma)^{-1}$
sufficiently large, there is a steady state in which every
player~2 agent chooses $h$ and Bad, and every player~1 agent chooses
In and Probe in her first $N_H$ matches and Out thereafter, where
\[
 N_H=\frac{\log H-\log\log H}{\log 10}+O(1).
\]
The aggregate strategies are
$(x,p,q,c)=\bigl(0,\,0,\,1,\,1-\gamma^{N_H}\bigr)$.
Since $c\le N_H/T\le N_H/H$, the probability of Out in these
steady states converges to one along every sequence
$\delta_n,\gamma_n\to1$, whereas the unique subgame-perfect
outcome is $(\mathrm{In},g)$.\footnote{We do not rule out other
steady states whose outcomes converge to the backward-induction
outcome.}
\end{proposition}

 In the steady states of Proposition~\ref{rep:thm:counterexample},
 player~1 initially chooses (In, Probe). She stands to gain more
 from learning whether player~2 chooses Good, which pays her $1$,
than from learning whether he chooses $g$, which pays her only $1/100$. By the time
she stops probing, she has seen $h$ often enough that entering
 solely to learn about $g$ is no longer worthwhile. She chooses Out.

 Player~2's prior mean of $q$ is $1/2>1/11$. Every time he chooses
 $h$, he observes Probe, raising his estimate of $q$. Thus he
continues to choose $h$, deterring experienced opponents from
entering. Online Appendix~\ref{app:repeated} gives the proof.

The limiting outcome also fails subgame confirmation. If $h$ were
played with positive probability in self-confirming play after In,
Probe could not occur with positive probability, since player~1
would observe Bad and prefer Safe. Player~2 would then learn that
$h$ pays $-1/10$ and prefer $g$. Thus player~1 gets $1/100$ from In, so she would prefer In to Out.

\section{Off-Path Beliefs in Signaling Games}\label{sec:signaling}

To determine how receivers respond to an off-path signal, we need
to know how often each type experiments with it. The analysis in
\citet{fudenberg2018type} bounds relative experimentation frequencies
under the independence assumptions below. Under balance and a strict
payoff condition, we determine these frequencies and hence receivers'
limiting beliefs.

\subsection{The Signaling Game}

There are finite sets of sender types $\Theta$ and signals $S$.
Type $\theta$ has population share $\lambda_\theta>0$, with
$\sum_\theta\lambda_\theta=1$. A sender knows her type and chooses
a signal $s\in S$. A receiver observes $s$ and chooses an action
$a$ from the finite set $A_s$. The payoffs are $u_1(\theta,s,a)$
and $u_2(\theta,s,a)$. Both agents then observe $(\theta,s,a)$.
A singleton $A_s$ allows us to include a known outside option.

Let $q_\theta(s)$ be the probability that a sender of type $\theta$
uses $s$, and $p_s(a)$ the probability of response $a$ to $s$.
The outcome assigns probability $\lambda_\theta q_\theta(s)p_s(a)$
to $(\theta,s,a)$. Write
$r_q(s)=\sum_\theta\lambda_\theta q_\theta(s)$
for the probability of $s$. At a limiting profile $(q^*,p^*)$ we
call $s$ \emph{on-path} if $r_{q^*}(s)>0$ and \emph{off-path}
otherwise.

\begin{assumption}\label{ass:priors}
Each type $\theta$ has a prior $\bigotimes_s\nu_{\theta s}$ on $p$,
where $\nu_{\theta s}$ has full support on $\Delta(A_s)$.
The receiver knows $\lambda$ and has a prior on $q$ that is independent
across types. For each type $\theta$, the marginal on $q_\theta$ has
a density $f_\theta$ relative to $\Dir((\alpha_{\theta s})_{s\in S})$
that is bounded above and away from zero as in \eqref{eq:prior}, and
every $\alpha_{\theta s}$ is strictly positive.
\end{assumption}

Theorem~\ref{pos:thm:selection} allows correlated beliefs across
subgames. Here we assume that senders' beliefs are independent
across signals and receivers' beliefs are independent across types.
These assumptions seem most plausible when the considerations
that determine the receiver's response are specific to each
signal and those that determine the sender's choice of signal
are specific to each type. Independence across signals also lets
us isolate differences in the types' incentives to experiment,
since a sender can learn how receivers respond to a signal only
by sending it.

In the steady-state learning framework, each sender faces a bandit  problem with one arm per signal.
 Receivers learn
the sender's type regardless of their action, so they always act myopically according to their current beliefs. For fixed optimal policies at $(\delta_n,\gamma_n)$, let $Q_n(p)$
be the aggregate sender strategy induced by the receiver strategy $p$ and $R_n(q)$ the
aggregate receiver strategy induced by the sender strategy $q$. In a steady state, aggregate strategies $p,q$ satisfy 
$q=Q_n(p)$ and $p=R_n(q)$.

\subsection{Experimentation Frequencies}

Fix a sequence of steady-state aggregate strategies $(q^n,p^n)\to(q^*,p^*)$ with
$(\delta_n,\gamma_n)\to(1,1)$. For a response $z\in\Delta(A_s)$
write
\begin{equation*}
 \mu_{\theta s}(z)=\sum_a z(a)u_1(\theta,s,a),\quad
 v_\theta=\max_{r\in S}\mu_{\theta r}(p_r^*),\quad
 M_{\theta s}=\max_{a\in A_s}u_1(\theta,s,a).
\end{equation*}
By Corollary~\ref{rx:nash-limit}, under Assumption~\ref{ass:priors}
every joint limit is Nash, so $v_\theta$ is type $\theta$'s
equilibrium payoff. We consider signals $s$ that are strictly
unprofitable for every type but would be profitable for some
type if the receiver responded differently. Thus
\begin{align}
 \mu_{\theta s}(p_s^*)&<v_\theta \quad\text{for each }\theta,
                       \label{eq:strict-loss}\\
 J_s&=\{\theta:M_{\theta s}>v_\theta\}\ne\varnothing.
                       \label{eq:nonempty-J}
\end{align}

Following \citet{LaiRobbins1985} and \citet{BurnetasKatehakis1996},
we define the \emph{information number} for $\theta\in J_s$
\begin{equation}\label{eq:information}
 I_{\theta s}(p_s;v_\theta)
  =\min_{\substack{z\in\Delta(A_s)\\\mu_{\theta s}(z)\ge v_\theta}}
      \KL(p_s\Vert z),\qquad
 \KL(p_s\Vert z)=\sum_{a:p_s(a)>0}p_s(a)\log\frac{p_s(a)}{z(a)}.
\end{equation}
The divergence is infinite if $z$ assigns zero probability to an
action in the support of $p_s$. Write
$I_{\theta s}=I_{\theta s}(p_s^*;v_\theta)$. By
\eqref{eq:strict-loss}, $I_{\theta s}>0$. Since some full-support
response makes $s$ profitable for $\theta$, $I_{\theta s}<\infty$.

The information number measures how quickly type $\theta$ learns
that $s$ is unprofitable. Along any sequence of observations of
responses to $s$ whose empirical distribution converges to $p_s^*$,
the posterior probability after $k$ trials that $s$ pays at least
$v_\theta$ is $\exp(-kI_{\theta s}+o(k))$ (Lemma~\ref{sa:information}).

When $p_s^*$ assigns probability one to $a$, write
$m=u_1(\theta,s,a)$. A response giving $\theta$ at least
$v_\theta$ can put at most $(M_{\theta s}-v_\theta)/(M_{\theta s}-m)$
on $a$. This bound is attained by assigning the remaining probability
to an action paying $M_{\theta s}$. Thus
\begin{equation}\label{eq:pure-information}
 I_{\theta s}=\log\frac{M_{\theta s}-m}{M_{\theta s}-v_\theta}.
\end{equation}

Let $\widehat w_s^n$ be a randomly drawn receiver's posterior
on the sender's type after observing $s$ in steady state $n$.
Write $\BR_2(w,s)$ for the set of best replies to belief $w$ at $s$. Recall that $\eps_n=1-\gamma_n=1/T_n$ is the reciprocal of
expected lifetime and $H_n=1/(1-\delta_n\gamma_n)$ is the
planning horizon.

\begin{theorem}[Off-path beliefs]\label{thm:A}
Suppose Assumption~\ref{ass:priors} holds and the parameter sequence
is balanced. At each signal satisfying \eqref{eq:strict-loss} and
\eqref{eq:nonempty-J},
\begin{equation}\label{eq:type-rates}
 \frac{q_\theta^n(s)}{\eps_n\log H_n}
 \longrightarrow
 \begin{cases}
  1/I_{\theta s},&\theta\in J_s,\\
  0,&\theta\notin J_s .
 \end{cases}
\end{equation}
The distribution of types conditional on $s$ converges to the
\emph{experimentation-consistent belief} $w_s$ given by
\begin{equation}\label{eq:weights}
 w_{\theta s}=
 \begin{cases}
 \displaystyle
 \frac{\lambda_\theta/I_{\theta s}}
 {\sum_{\vartheta\in J_s}\lambda_\vartheta/I_{\vartheta s}},
      &\theta\in J_s,\\[6pt]
 0,&\theta\notin J_s .
 \end{cases}
\end{equation}
Moreover, $\E\|\widehat w_s^n-w_s\|_1\to0$ and
$\supp p_s^*\subseteq\BR_2(w_s,s)$. The expected $\ell^1$ distance
between $\widehat w_s^n$ and the actual distribution of types
conditional on $s$ in steady state $n$ is $O((\log H_n)^{-1/2})$.
\end{theorem}

By \eqref{eq:lifetime-count} and \eqref{eq:type-rates}, the expected
number of times type $\theta\in J_s$ sends $s$ over her lifetime
is asymptotic to $\log H_n/I_{\theta s}$. Since both populations
have the same expected lifetime, the expected number of times a
receiver observes $s$ over his lifetime is
\[
 T_n r_{q^n}(s)\sim
 \log H_n\sum_{\theta\in J_s}\frac{\lambda_\theta}{I_{\theta s}}.
\]
Thus receivers learn the shares of the different types among those
who send $s$ even as its frequency vanishes. These shares depend on the response $p_s^*$ through
the information numbers in the belief formula \eqref{eq:weights}.

\paragraph{Proof Sketch.}
The expected loss from trying $s$ once is bounded away from zero.
A sender who discovers that $s$ is profitable can benefit for
the rest of her planning horizon. Thus we expect the posterior probability
that $s$ is profitable to fall to roughly $1/H$ before she stops.
Equating $\exp(-kI_{\theta s})$ to $1/H$ gives $\log H/I_{\theta s}$
trials to a first approximation.

Appendix~\ref{app:experiments} and Online Appendix~\ref{app:technicalB}
justify this calculation using Gittins indices. A signal's index is the highest constant payoff
the sender would forgo to try it while retaining the option to
switch to that payoff later. An optimal policy chooses a signal
with the highest index. For small $\eta>0$, the sender needs
only $O(\log H)$ trials in expectation to bring all indices
down to $v_\theta+\eta$ or less (Lemma~\ref{lem:sandwich}).
Once the index of $s$ falls below $v_\theta-\eta$, she
never tries $s$ again if an optimal signal's index stays above
this threshold. As $\eta$ decreases to zero, the two thresholds
give the same leading term in the expected trial count, provided
mistaken abandonment of optimal signals contributes negligibly.
Lemma~\ref{rx:rare} bounds receivers' expected posterior error by
$O((T_nr_{q^n}(s))^{-1/2})$, giving the stated rate.

\paragraph{The Rate Restriction.}
A sender who mistakenly abandons an optimal signal may use $s$
for the rest of her life. For any signal $r$ optimal for $\theta$
in the limit and any fixed $\eta>0$, the probability that its Gittins
index ever falls below $v_\theta-\eta$ is $O(H_n^{-1-\rho})$ for
some $\rho>0$ (Lemma~\ref{sa:false}). Thus the expected number
of additional trials per lifetime is at most
$O(T_nH_n^{-1-\rho})=o(1)$ under balance or, more generally, if
\begin{equation}\label{eq:log-rate}
 \frac{\log T_n}{\log H_n}\longrightarrow 1.
\end{equation}
This is the only use of balance in the proof, so
Theorem~\ref{thm:A} also holds under \eqref{eq:log-rate}.

When lifetimes grow fast enough relative to planning horizons,
mistaken abandonment can account for almost all uses of $s$
(Proposition~\ref{prop:rate-signaling}). However, suppose type
$\theta$ uses $r$ in the limit and every receiver best reply
at $r$ gives her at least $v_\theta$. For the index of $r$ to
fall a fixed amount below $v_\theta$, the sender must observe many
responses that receivers rarely choose. The probability of this
event is $o(1/T_n)$ at every joint rate.

\begin{corollary}\label{cor:reference}
Under Assumption~\ref{ass:priors}, the conclusions of
Theorem~\ref{thm:A} hold without any rate restriction if each type
$\theta$ uses some signal $r_\theta$ in the limit at which every
receiver best reply to the on-path Bayes posterior gives this type
at least $v_\theta$.
\end{corollary}

The condition holds if each on-path signal has a unique best reply,
or if each type uses a known outside option.

\paragraph{Boundary Cases.}
If $M_{\theta s}=v_\theta$ and $\theta$ strictly loses from $s$,
a response $z$ giving her $v_\theta$ must put all its weight on
payoff-maximizing actions. Thus $\KL(p_s^*\Vert z)=\infty$. If $J_s$ is empty,
there may be no trials.

If some types in $J_s$ are indifferent to sending $s$, their
expected numbers of trials grow faster than $\log H_n$
(Corollary~\ref{cor:experiment-rates}(b)). Under \eqref{eq:log-rate}
or the on-path condition of Corollary~\ref{cor:reference}, each type
that strictly loses makes only $O(\log H_n)$ trials in expectation.
Thus if all other types strictly lose, receivers' posteriors
concentrate on the indifferent types. When several types are
indifferent, their information numbers are all zero.

\subsection{Example: Entry by Two Types}\label{sec:entry}

We compare learning limits with several equilibrium refinements in a
variant of the entry game in \citet[Section~1.1]{fudenberg2018type}. There are two equally common
types, $h$ and $\ell$. Out ends the game with payoffs $(0,0)$.
After In the receiver can accommodate or fight. The table lists the sender's payoff first.
\begin{center}
\begin{tabular}{lcc}
\toprule
 & Accommodate & Fight\\
\midrule
$h$ & $(2,1-t)$ & $(-2,0)$\\
$\ell$ & $(1,-t)$ & $(-3,0)$\\
\bottomrule
\end{tabular}
\end{center}
The receiver strictly prefers accommodation if and only if his
posterior probability of $h$ exceeds $t\in(0,1)$. At accommodation
probability $x$, entry pays $4x-2$ for $h$ and $4x-3$ for $\ell$. Since the receiver moves only after In, in this example  independence of
senders' beliefs across signals is automatic.

Suppose both types stay out and the receiver always fights. At the accommodation probabilities of $1/2$ for $h$ and
$3/4$ for $\ell$ that would make In indifferent to Out, the likelihoods of $k$ consecutive fights are
$2^{-k}$ and $4^{-k}$. Thus $h$ needs to observe twice as many fights as
$\ell$ to accumulate the same evidence against entry. The information
numbers are $\log 2$ and $\log 4$ by \eqref{eq:pure-information},
so $h$ accounts for two thirds of the experiments.

Now suppose the receiver plays a mixed action that accommodates with probability $0\le x<1/2$, so  both types still strictly lose from entry. By
\eqref{eq:weights}, the experimentation-consistent belief given this receiver response assigns $h$ probability
\begin{equation}\label{eq:entry-share}
 w_h(x)=\frac{\kl(x\Vert3/4)}
 {\kl(x\Vert1/2)+\kl(x\Vert3/4)},
\end{equation}
where \(\kl(x\Vert y)=x\log(x/y)+(1-x)\log((1-x)/(1-y))\) is the Kullback--Leibler divergence between the two Bernoulli distributions. As $x$ increases, both
types experiment more, but $h$'s experimentation increases
proportionately more. Online Appendix~\ref{app:entry-all} shows
that $w_h$ increases strictly from $2/3$ to $1$ as $x$ increases
from $0$ to $1/2$. For $t>2/3$ let $x_t$ solve $w_h(x_t)=t$.

\begin{proposition}\label{prop:entry}\label{prop:entry-all}
Suppose Assumption~\ref{ass:priors} holds. Along every sequence
$(\delta_n,\gamma_n)\to(1,1)$ the following hold.
\begin{enumerate}[label=(\alph*)]
\item\label{entry:two-pooling} If $t>2/3$, there are exactly two limiting
profiles in which both types stay out. The receiver accommodates
with probability zero in one and $x_t$ in the other.
\item\label{entry:no-pooling} If $t<2/3$, there is no limiting profile
in which both types stay out.
\item If $t>1/2$, there is a unique limiting profile with positive
probability of entry. Type $h$ enters for sure, type $\ell$ enters
with probability $(1-t)/t$, and the receiver accommodates with
probability $3/4$.
\end{enumerate}
\end{proposition}

For $t<1/2$, part~\ref{entry:no-pooling} implies a positive entry probability in every joint
limit. Since these limits are Nash by Corollary~\ref{rx:nash-limit} and entry pays
$h$ one unit more than $\ell$, $h$ enters at least as often as $\ell$, so the receiver accommodates and both types enter.

For pooling on Out to be a limit, we must have $x\le1/2$.
At equality $h$ is indifferent
and would account for almost all entries, inducing certain
accommodation. For $x<1/2$, the known payoff from Out implies
that the belief formula holds at every joint rate
(Corollary~\ref{cor:reference}).

To see why both profiles in part~\ref{entry:two-pooling} arise as limits,
suppose receivers accommodate with probability $x$. Under parameters $(\delta_n, \gamma_n)$, let $Q_n(x)$
denote the resulting entry probabilities of the two types, and let
$F_n(x)$ denote the probability with which receivers accommodate
when facing these entry probabilities. A fixed point of $F_n$
gives a steady state under $(\delta_n, \gamma_n)$.
For $0\le x<x_t$, $w_h(x)<t$ and $\lim_{n \to \infty} F_n(x) = 0$. For $x_t<x<1/2$,
$w_h(x)>t$ and $\lim_{n \to \infty} F_n(x) = 1$. Since $F_n(0)\ge0$, continuity
gives fixed points near zero and near $x_t$ for large $n$.\footnote{At $t=2/3$ the receiver is indifferent at $x=0$, so this argument leaves
open whether pooling on Out can arise as a limit.} Online Appendix~\ref{app:entry-all}
gives the proof.

\paragraph{Type Compatibility and D1.}
Following \citet{fudenberg2018type}, we say that $\theta'$ is more compatible
with $s$ than $\theta''$ if every receiver strategy making $s$ a
weak best reply for $\theta''$ makes it a strict best reply for
$\theta'$. With other responses fixed at their limiting values,
the constraint in \eqref{eq:information} is then weaker for
$\theta'$. Thus under Theorem~\ref{thm:A}, if $\theta''\in J_s$,
\[
 I_{\theta's}\le I_{\theta''s},\qquad
 \frac{w_{\theta's}}{w_{\theta''s}}\ge
 \frac{\lambda_{\theta'}}{\lambda_{\theta''}}.
\]
The experimentation-consistent belief assigns zero weight to types with
$M_{\theta s}\le v_\theta$, for whom $s$ is weakly equilibrium
dominated in the terminology of \citet{fudenberg2018type}.
Every type in $J_s$ receives positive weight.

In the entry game $h$ is more compatible with In than $\ell$.
Compatibility requires a posterior probability of $h$ of at
least $1/2$. D1 \citep{Cho1987} requires probability one, since
every response that makes entry weakly profitable for $\ell$
makes it strictly profitable for $h$. Yet against Fight, $\ell$
experiments half as often as $h$ and accounts for one third of
entrants. Thus learning excludes pooling permitted by compatibility
when $1/2<t<2/3$ and permits pooling excluded by D1 when $2/3<t<1$.

\paragraph{The Intuitive Criterion.}
Senders who do not know the receiver's payoffs may experiment
to rule out responses that are never optimal for the receiver.
This can sustain an outcome that violates the Intuitive Criterion
\citep{Cho1987}.

Consider a second entry game with two equally common types, $h$ and $\ell$, who get zero
from Out. After In the receiver chooses a column. The sender's payoff
is listed first.
\begin{center}
\begin{tabular}{lccc}
\toprule
 & $A$ & $F$ & $X$\\
\midrule
$h$ & $(5,1)$ & $(-5,0)$ & $(-1,-1)$\\
$\ell$ & $(-1,-3)$ & $(-2,0)$ & $(2,-1)$\\
\bottomrule
\end{tabular}
\end{center}
The receiver strictly prefers $A$ to $F$ if and only if his
posterior probability of $h$ exceeds $3/4$.

Pooling on Out fails the Intuitive Criterion. Since $F$ strictly dominates $X$ and $\ell$ gets at most $-1$
from any mixture of $A$ and $F$, the Intuitive Criterion excludes
$\ell$ after the off-path In signal. The receiver must then
choose $A$, making entry profitable for $h$.  

Type $h$ experiments to learn whether receivers choose $A$
often enough to make entry profitable, while type $\ell$
experiments to learn whether they choose $X$ often enough. 
For either type, a
response that makes entry as profitable as Out can put at most
$1/2$ on $F$. This bound is attained by mixing equally between
$F$ and $A$ for $h$ and between $F$ and $X$ for $\ell$.
Thus when receivers play $F$, both information numbers are
$\log 2$ by \eqref{eq:pure-information}. Each type therefore
accounts for half the entries, making $F$ the unique best
reply to the experimentation-consistent belief. At every joint rate, one can choose steady states in which both entry
probabilities tend to zero and the probability of $F$ after In tends to
one.\footnote{Receivers
use only $A$ and $F$. Write $x$ for the probability of $A$ and $F_n(x)$ for its probability in $R_n(Q_n(x))$.
For all sufficiently small $x$, both types strictly lose from entry
and the experimentation-consistent belief assigns probability less than $3/4$ to $h$.
Thus $F_n(x)\to0$ for each such $x$ by
Corollaries~\ref{cor:experiment-rates}(c) and~\ref{rx:best-response}.
Continuity gives fixed points tending to zero, so both entry
probabilities vanish by Lemma~\ref{rx:uniform-nash}.}

\section{Experimentation-Consistent Equilibria}\label{sec:stability}

We introduce a refinement for signaling games based on the experimentation-consistent
off-path beliefs from Theorem~\ref{thm:A}. We show that for generic
payoffs its outcomes are exactly the balanced learning limits and
include every Mertens-stable outcome. We then give examples
distinguishing learning from stability.

Recall that $J_s$ is the set of types that could gain by sending $s$
if the receiver responded differently. We write $w_s(p_s^*;v)$ for
the belief in \eqref{eq:weights} to make explicit its dependence on
the receiver's response $p_s^*$ and the senders' equilibrium payoffs $v=(v_\theta)_{\theta \in \Theta}$. The refinement requires the receiver's response following any off-path signal $s$ with $J_s\ne\varnothing$ to be optimal given the mix of experimenters
it induces. 

\begin{definition}\label{def:consistent}
A Nash equilibrium $(q^*,p^*)$ with sender payoffs $v$ is an
\emph{experimentation-consistent equilibrium} (ECE) if
\begin{enumerate}[label=(\roman*)]
\item every unused signal $s$ is strictly unprofitable for every
type $\theta$, i.e., $\mu_{\theta s}(p_s^*)<v_\theta$, and
\item at every unused signal $s$ with $J_s\ne\varnothing$, the
receiver best responds to the experimentation-consistent belief,
\[
 \supp p_s^*\subseteq\BR_2\bigl(w_s(p_s^*;v),s\bigr).
\]
\end{enumerate}
\end{definition}

In the entry game at the start of Section~\ref{sec:entry}, a strategy
profile is a balanced learning limit if and only if it is an ECE
whenever $t\notin\{1/2,2/3\}$ (see Proposition~\ref{prop:entry}
and the discussion that follows). We next show that in general
signaling games, the two concepts select the same outcomes for
almost all payoffs, which provides a learning foundation for ECE. 

\subsection{ECE Generically Outcome-Equivalent to Balanced Learning Limits}
\label{sec:characterization}

Fix the game tree and a full-support distribution over types. A \emph{terminal payoff array} specifies
both players' payoffs for each triple $(\theta,s,a)$ with
$a\in A_s$. We say a property
holds \emph{generically} if it holds outside a set of Lebesgue
measure zero in the space of all terminal payoff arrays,
$\mathcal P=\mathbb R^{2\sum_{\theta,s}|A_s|}$.

For any Nash equilibrium, let $U$ be the set of used signals.
Partition the unused signals into $\mathcal A$, those for which
some type could gain under a different response ($J_s\ne\varnothing$),
and $\mathcal D$, those for which no type could gain
($J_s=\varnothing$).

\begin{theorem}[ECE and balanced learning limits]\label{thm:characterization}
Generically, the following hold for every prior profile satisfying
Assumption~\ref{ass:priors} and every sequence
$\delta_n,\gamma_n\to1$ satisfying \eqref{eq:log-rate}, in particular
every balanced sequence.
\begin{enumerate}[label=(\alph*)]
\item Every limit of steady-state profiles is an ECE.
\item For every ECE $(q^*,p^*)$ and every selection of optimal
policies, there are steady states  with $q^n\to q^*$ and
$p_s^n\to p_s^*$ for all $s\in U\cup\mathcal A$. In particular the ECE 
outcome is the limit of steady-state outcomes.
\end{enumerate}
\end{theorem}

Thus an ECE exists generically. By Lemma~\ref{mod:response} and
 compactness, steady states along a balanced sequence have an
 accumulation point, which is an ECE by part~(a). Since generically
 there are finitely many Nash outcomes (Lemma~\ref{gen:lem:onpath}),
 we obtain the following corollary.

\begin{corollary}\label{cor:prior-free}
Generically, for every prior profile satisfying
Assumption~\ref{ass:priors} and every balanced sequence
$(\delta_n,\gamma_n)$, an outcome is induced by an ECE
if and only if there exists a sequence of steady states
$\pi^n\in\mathcal E(\delta_n,\gamma_n)$ whose outcomes
converge to it. The set of such outcomes is finite.
\end{corollary}

The theorem leaves responses at signals in $\mathcal D$ unspecified.
No type can gain there under any response, so receivers may have few
observations and their responses can depend on their priors. The genericity result need not apply when the terminal payoffs are subject to constraints. For particular
games, Proposition~\ref{prop:attainment} gives sufficient conditions
that can be checked directly.

\paragraph{Proof Outline for Theorem~\ref{thm:characterization}.}\mbox{}\par\nobreak
\emph{Part~(a).} Every limit of steady-state profiles is Nash
(Corollary~\ref{rx:nash-limit}), so no type gains by sending an
unused signal \(s\). If some types are indifferent to sending
\(s\), then generically each  could gain under a different
response. As explained in Section~\ref{sec:signaling}, these types
experiment with \(s\) so much more frequently than the types that
strictly lose that they account for almost all uses of \(s\).
Thus the receiver's limiting response must be optimal against
a belief supported on types who are indifferent to sending \(s\), but generically this is impossible. If the belief assigns positive
probability to \(k\) types and the receiver mixes over \(m\) actions,
there are \(k\) sender indifference conditions and \(m-1\) receiver
indifference conditions, but only \(k-1\) free belief probabilities
and \(m-1\) free response probabilities.
Lemma~\ref{gen:lem:zero-gap} formalizes this argument.
Thus every type strictly loses from sending \(s\), and
Theorem~\ref{thm:A} gives the required restriction on the
receiver's response whenever \(s\in\mathcal A\).

\emph{Part~(b).} Fix an ECE $(q^*,p^*)$. As in the entry
game of Section~\ref{sec:entry}, we compute the receiver's
response to each unused signal using the frequencies with
which the types experiment against the proposed receiver
strategy. That is, we replace $R_n(q)_s$ by $R_n(Q_n(p))_s$
at each unused $s$. This leaves the fixed points unchanged
since $q=Q_n(p)$ there.

To find a fixed point near the ECE when players mix, we use
payoff differences between choices in each equilibrium support
as local coordinates for the mixing probabilities. At each
$s\in\mathcal A$ we compute these differences using the
experimentation-consistent belief with sender payoffs fixed
at their ECE values. Generically, the indifference conditions
locally determine the equilibrium mixtures.

We construct an auxiliary map that increases the relative
payoff of a choice whenever its proposed probability exceeds
the probability induced by learning, subject to small bounds
on the payoff differences. Brouwer's theorem gives a fixed
point. We show that in the limit the proposed mixtures must
earn at least as much as the best replies induced by learning,
so all choices in their supports must tie. We establish this
first on path, which determines sender payoffs, and then at
each $s\in\mathcal A$. Thus the payoff differences converge
to zero, the bounds eventually cease to bind, and the auxiliary
fixed points are steady states.

Appendix~\ref{app:char-proofs} proves the theorem using
Proposition~\ref{prop:attainment}, which is proved in Online
Appendix~\ref{app:attainment-proof}.

\subsection{Stable Outcomes Are Generically ECE Outcomes}\label{sec:stable-outcomes}

We apply  Mertens stability \citep{Mertens1989,Mertens1991} to the strategic form of the signaling game. Pure strategies specify
a signal for each type or a response to each signal; mixed strategies
may correlate choices across contingencies. An outcome is
\emph{Mertens-stable} if some equilibrium in a Mertens-stable set
induces it.

We use three properties of a Mertens-stable set: compactness, connectedness, and robustness to small lower bounds on pure-strategy probabilities that depend continuously on the strategy profile \citep{HJPV2001}. In our application, the lower
bounds on senders' experimentation probabilities depend on the
receiver's response. Each player takes the bounds as given when
optimizing. Every neighborhood of the stable set contains a perturbed
equilibrium for all sufficiently small bounds. At this equilibrium,
the receiver plays the response used to calculate the bounds.
This property is equivalent to robustness to small perturbations of
the best-reply correspondence \citep{Hillas1990} and stronger than robustness to the fixed bounds of
\citet{Kohlberg1986}. Appendix~\ref{app:stability}
states the property formally.

\begin{theorem}[Stable outcomes as learning limits]
\label{thm:generic-attainability}
Generically, every Mertens-stable set induces a single outcome $O$,
and $O$ is the outcome of an ECE.
Hence, for every prior profile satisfying Assumption~\ref{ass:priors}
and every balanced sequence, one can choose steady states whose outcomes
converge to $O$. The same is true of every compact connected set of
Nash equilibria that is robust to continuous perturbations in the
sense just described.
\end{theorem}

The theorem allows on-path mixing and holds under the weaker rate
condition \eqref{eq:log-rate}. 

\paragraph{Proof Outline for Theorem~\ref{thm:generic-attainability}.}
Generically there are finitely many Nash outcomes, so by
connectedness each stable set induces a single outcome.
By Theorem~\ref{thm:characterization}(b), it suffices to find
an ECE in the stable set.

For each \(s\in\mathcal A\), we choose lower bounds on the probabilities
of sending \(s\) to reproduce the relative experimentation frequencies
in Theorem~\ref{thm:A}. For \(\theta\in J_s\), the bound depends on
the receiver's response through \(I_{\theta s}\). As the bounds vanish,
stability gives a sequence of perturbed equilibria converging to a
member of the stable set. Every signal occurs in each perturbed
equilibrium. Since the receiver's required trembles vanish, his limiting
response is optimal given the limiting type shares along a subsequence.

If some types are indifferent to sending \(s\) at the limiting
response, their information numbers converge to zero. We choose
the bounds so that these types then account for almost all uses
of \(s\). The same genericity argument as in the proof of
Theorem~\ref{thm:characterization}(a) rules this out.
Thus every type strictly loses from sending \(s\) and eventually
sends it only as often as required. The type shares converge to
\eqref{eq:weights}. At \(s\in\mathcal D\), genericity gives
\(M_{\theta s}<v_\theta\) for every type. Thus the limiting equilibrium
induces an ECE. Appendix~\ref{app:char-proofs} gives the proof.

\subsection{Differences Between ECE and  Stability}
\label{sec:converse}

\paragraph{An Unstable Learning Outcome.}
In the entry game of Section~\ref{sec:entry} with $2/3<t<1$,
pooling on Out is a learning limit but violates D1. To see directly
why pooling is unstable, impose a lower bound of $d^2$ on the
probability of each pure strategy and an additional $d$ on the
sender strategy that prescribes entry only for $h$. Near pooling,
$\ell$ strictly prefers Out and so enters with probability
of order $d^2$, whereas $h$ enters with probability at least $d$.
Thus the posterior probability of $h$ following entry tends to
one, inducing accommodation and contradicting pooling.
Since the pooling equilibria form a separate component, none
belongs to a Mertens-stable set. Both conclusions persist under
small payoff changes. The
perturbation still makes the share of $h$ among entrants tend
to one, while under learning this share remains strictly below
the receiver's cutoff when he fights, so the fixed-point argument in Online Appendix~\ref{app:entry-all} still
applies.

\paragraph{A Kohlberg--Mertens Stable Outcome Excluded by Learning.}
\citet{Kohlberg1986} defines stability as minimality among closed
equilibrium sets robust to small fixed lower bounds on pure-strategy
probabilities. These sets need not be connected, and
Theorem~\ref{thm:generic-attainability} does not extend to them.

Two equally common types, $\theta_1$ and $\theta_2$, choose between
$r$ and $s$. Signal $r$ ends the game with both payoffs zero. After
$s$ the receiver chooses a column. The sender's payoff appears first.
\begin{center}
\begin{tabular}{lccccc}
\toprule
 & $A$ & $B$ & $C$ & $D$ & $E$\\
\midrule
$\theta_1$ & $(1,-10)$ & $(-7,-3)$ & $(1,0)$ & $(-1,2)$ & $(1,5)$\\
$\theta_2$ & $(1,5)$ & $(-1,2)$ & $(1,0)$ & $(-7,-3)$ & $(1,-10)$\\
\bottomrule
\end{tabular}
\end{center}
Let $\mu$ be the receiver's posterior probability of $\theta_1$. The actions $A$, $B$, $C$, $D$, and $E$ are best
 replies on the intervals $[0,0.3]$, $[0.3,0.4]$, $[0.4,0.6]$, $[0.6,0.7]$, and   $[0.7,1]$, respectively. Each type gains from $s$ unless the receiver is likely to
choose $B$ or $D$. Type $\theta_1$ dislikes $B$ more, and type
$\theta_2$ dislikes $D$ more.

\begin{proposition}\label{prop:km}
In this game some stable set in the sense of \citet{Kohlberg1986}
consists of equilibria in which both types send $r$. Under Assumption~\ref{ass:priors}, this outcome is not a joint limit.
\end{proposition}

A response that is a best reply to some belief deters both types
only if it puts probability at least $1/2$ on $B$, or at least $1/2$
on $D$. Consider a fixed perturbation, and let $\mu_0$ be the
posterior after $s$ when each type sends $s$ only as often as it is
forced to. If $\mu_0>0.4$, type $\theta_2$ can add voluntary
deviations until the posterior falls to $0.4$. There the receiver can
divide his remaining probability between $B$ and $C$ so as to leave
$\theta_2$ indifferent. If $\mu_0<0.6$, type $\theta_1$ can raise
the posterior to $0.6$, where the receiver can divide his remaining
probability between $C$ and $D$ to leave $\theta_1$ indifferent. Whatever the relative tremble rates, at
least one of these adjustments is feasible. The extra probability
of sending $s$ vanishes with the trembles, so the perturbed
equilibria approach pooling on $r$.

Under learning, a pure response $B$ gives information numbers $\log8$
and $\log2$, so $\theta_2$ experiments three times as often as
$\theta_1$. The selected posterior probability of $\theta_1$ is
$1/4$, at which $A$ is preferred to $B$. In Online Appendix~\ref{app:km}
we exclude all deterring mixtures of $B$ with $A$ or $C$ as well.
Symmetrically, deterring responses using $D$ attract mostly
$\theta_1$, favoring $E$. No deterring response is optimal against
its induced belief. These conclusions persist without the sender
payoff ties, as shown in the appendix.

\section{Relative Growth Rates and Equilibrium Selection}\label{sec:rates}

Our results on subgame perfection in perfect-information games
and off-path beliefs in signaling games use different restrictions
on the relative growth rates of lifetimes and planning horizons.
We first show that even at rates that suffice for the belief
formula in Theorem~\ref{thm:A}, a player may expect to visit a
node too few times  to justify experimenting. In our example, this reluctance to experiment deters entry, leading to an outcome
inconsistent with subgame perfection.
When lifetimes grow sufficiently fast relative to planning
horizons, the belief formula can also fail. Senders who mistakenly
abandon their best signal may account for most uses of an off-path
signal even as their share of the population tends to zero.
Finally, we compare balanced learning limits with patiently stable
outcomes in signaling games.

\subsection{Insufficient Experimentation and the Failure of Subgame Perfection}
\label{sec:rate-pi}

In Section~\ref{pos:sec:profile}, player~2's reluctance to experiment
affects only off-path play. We now show that it can drive the
probability of entry to zero even as the expected number of entrants
he faces over his lifetime grows without bound.

Raise player~1's payoff after (In, Try, Good) from $0$ to $2$,
leaving all other payoffs unchanged. The unique SPE is now
(In, Try, Good). Assumption~\ref{ass:strict} still holds. Priors are independent and uniform. As in the three-player centipede game of \citet{fudenberg2006superstition},
infrequent entry discourages player~2 from experimenting to learn how
player~3 plays, which in turn discourages entry. In that paper, lifetimes
tend to infinity before the discount factor approaches one. Here expected
lifetime need only exceed the planning horizon by a logarithmic factor.

\begin{proposition}\label{prop:rate-pi}
In this game there is a constant $C<\infty$ such that, along every
sequence $\delta_n,\gamma_n\to1$ with $T_n/H_n\ge C\log H_n$, there
are steady states in which the probability of Out converges to one.
\end{proposition}

Since $T_n/H_n=C\log H_n$ satisfies \eqref{eq:log-rate}, the
subgame-perfect outcome prediction can fail at rates for which
the belief formula holds.

Entry pays player~1 if Try and Good follow with probability above
$1/2$. When player~2 usually chooses Safe, player~1 enters on the order
of $\log H$ times per lifetime. Thus the entry probability $c$ is
of order $\log H/T$. Player~2's expected lifetime visits $cT$
diverge, yet $cH$ can be made small by choosing $C$ large.

Player~2 bases his decision on his own estimate of $c$. A first
Try costs $1/4$ today, and even perfect information about player~3
is worth only $1/32$ per future visit. Thus player~2 must expect
at least eight discounted future visits to justify a first Try.
This requires an observed entry frequency of at least $4/H$.
An unusually high number of early entries could push the frequency
that high, but the probability it ever does so is at most $cH/4$.
For large $C$ this keeps the fraction choosing Try small.

If $T/(H\log H)\to\infty$, this fraction tends to zero and the
expected number of entries per lifetime is
asymptotic to $\log H/\log 2$. At a fixed large multiple of
$H\log H$ we use only the order of growth. Online
Appendix~\ref{app:rates} gives the proof.

When Nature's probabilities are known, a failure of subgame perfection
requires at least three player decisions on some path. To see this, suppose every path has
at most two player decisions, and omit branches to which Nature
assigns zero probability. A player who moves only at the last
decision on a path knows the expected payoff of each action there,
so full support implies that she plans a best reply even off-path.
If the same player makes both decisions, she can specify both
actions when deviating at the first. Since every joint limit is
Nash under \eqref{eq:prior} by \citet{fudenberg2026patient}, completing play optimally at
unreached nodes yields a subgame-perfect equilibrium with the same
outcome.

\subsection{Mistaken Abandonment and the Failure of the Belief Formula}
\label{sec:rate-signaling}

We give an example in which receivers learn that almost all uses of
an off-path signal come from a type to which \eqref{eq:weights}
assigns zero probability.

There are two equally common types, $\theta_1$ and $\theta_2$, and
two signals, $r$ and $s$. After either signal the receiver chooses
$U$ or $D$. The sender's payoffs are
\begin{center}
\begin{tabular}{lcccc}
\toprule
 & $(r,U)$ & $(r,D)$ & $(s,U)$ & $(s,D)$\\
\midrule
$\theta_1$ & $2$ & $0$ & $1/2$ & $1/2$\\
$\theta_2$ & $1$ & $1$ & $3$ & $0$\\
\bottomrule
\end{tabular}
\end{center}
The receiver's payoff after $r$ is zero whatever he does. After $s$,
the receiver earns one if he chooses $D$ against $\theta_1$ or
$U$ against $\theta_2$, and zero otherwise. He therefore
prefers $D$ when his posterior probability of $\theta_1$ exceeds
$1/2$. After $r$ every choice is optimal for him. In particular it is
optimal to choose $U$ and $D$ with equal probabilities at every
history.

When both types send $r$ and receivers mix equally after it,
each type earns one. Signal $s$ pays $\theta_1$ only $1/2$ and
$\theta_2$ an expected $3x$, where $x$ is the probability of $U$
after $s$. Deterring $\theta_2$ requires $x\le1/3$. For $x<1/3$
the belief formula assigns all weight after $s$ to $\theta_2$.
At $x=1/3$ this type is indifferent and her expected number of
trials grows faster than $\log H$ by
Corollary~\ref{cor:experiment-rates}(b). In either case, under
\eqref{eq:log-rate} receivers would choose $U$, making $s$
profitable for $\theta_2$. With longer lifetimes the belief can
instead concentrate on $\theta_1$. Write
$\kappa=\log 2/\log(4/3)\approx 2.41$.

\begin{proposition}\label{prop:rate-signaling}
Suppose Assumption~\ref{ass:priors} holds in this game.
\begin{enumerate}[label=(\alph*)]
\item Under \eqref{eq:log-rate}, no sequence of steady-state outcomes
converges to pooling on $r$ with receivers choosing $U$ and $D$ equally
often after $r$.
\item Suppose receivers randomize equally after $r$ at every history.
Fix $\alpha>\kappa$. Along every sequence $\delta_n,\gamma_n\to1$
with $T_n\ge H_n^\alpha$, there are steady states in which both types send
$r$ with probability tending to one and receivers choose $D$ after
$s$ with probability tending to one. If type $\theta_1$ has a
uniform prior on the probability of $U$ after $r$, the same
conclusion holds whenever $T_n\ge H_n^\kappa/\log H_n$.
\end{enumerate}
\end{proposition}

The two types use $s$ for different reasons. When $x$ is near
zero, $\theta_2$ tries $s$ on the order of $\log H$ times to
learn whether it pays more than $r$. Type $\theta_1$ knows
what $s$ pays, but can become discouraged about $r$. For $r$
to pay more than $1/2$, the probability of $U$ must exceed $1/4$.
Under any such response the probability of $k$ consecutive $D$'s
is at most $(3/4)^k$. A run of length asymptotic to
$\log H/\log(4/3)$ suffices to drive the index of $r$ below $1/2$.
The sender then uses $s$ for the rest of her life. The true
probability of this run is $H^{-\kappa+o(1)}$. This event alone
makes $\theta_1$'s expected lifetime uses of $s$ grow faster than
$\log H$ for $T\ge H^\alpha$ with $\alpha>\kappa$, for instance
$\alpha=5/2$.

Poor early draws from the best arm also account for large
realized regret under asymptotically efficient bandit policies
\citep{FanGlynn2025,PandaAgrawal2026}. Here the planning horizon
determines how many bad draws suffice to discourage the sender.
Her remaining lifetime determines how many times she then uses $s$.

With a uniform prior, a shorter run suffices. After $k$ observations
of $D$ and none of $U$, even conditional on $r$ being profitable,
its expected advantage over $s$ is only of order $1/k$. The value
of learning whether $r$ is profitable therefore falls below the cost
of another trial after $(\log H-\log\log H)/\log(4/3)+O(1)$ bad
responses. Hence $\theta_1$ sends $s$ with frequency at least
$c(\log H/H)^\kappa$ for some $c>0$. At $T=H^\kappa/\log H$
this gives at least $c(\log H)^{\kappa-1}$ expected uses per
lifetime, still more than order $\log H$ since $\kappa>2$.

The receiver's indifference after $r$ allows him to choose $D$,
the response that can discourage $\theta_1$. If every on-path
best reply gave each type using that signal at least her equilibrium
payoff, Corollary~\ref{cor:reference} would give the belief formula
at every joint rate. Online Appendix~\ref{app:rates} proves the
proposition.

\subsection{Balanced Learning Limits and Patient Stability}
\label{sec:patient}

\citet{fudenberg2018type} calls a profile $\delta$-stable if it is
a steady-state limit as $\gamma\to1$ at fixed $\delta$, and
\emph{patiently stable} if it is a limit of $\delta$-stable profiles
as $\delta\to1$. For each fixed $\delta <1$, \(H/T\to0\) as \(\gamma\to1\). Fix a selection of optimal policies and priors satisfying the conditions of both papers, such as independent uniform priors for senders and receivers.

\begin{corollary}[Patient stability]\label{cor:patient-ece}
For almost all terminal payoff arrays, the following are equivalent
for any outcome in which each type sends a single signal.
\begin{enumerate}[label=(\roman*)]
\item The outcome is induced by a patiently stable profile.
\item It is a balanced learning limit.
\item It is induced by an ECE.
\end{enumerate}
If (i)--(iii) hold, this outcome is a limit of steady-state outcomes
at every joint rate.
\end{corollary}

Different types may pool, and the receiver may mix at unused signals.
Corollary~\ref{cor:prior-free} gives the equivalence of (ii) and (iii). Every patiently stable profile is a joint limit, though the sequence need not be balanced. Conversely, if $O$ is a limit of steady-state outcomes at every joint rate, a patiently stable profile induces $O$. Thus it suffices to extend both parts of Theorem~\ref{thm:characterization} to arbitrary joint rates when each type sends a single signal. In this case the receiver generically has a strict best reply at each used signal, so the argument for Corollary~\ref{cor:reference} applies at every joint rate. 
Online Appendix~\ref{app:patient-ece} gives the proof and shows that, for Nash outcomes, the restriction on sender play is generically equivalent to the on-path condition of Corollary~\ref{cor:reference}.

Even when we allow sender types to mix, balanced learning and
patient stability generically have at least one outcome in common.
Since the indices of Nash equilibrium components sum to one, some
component has nonzero index. Generically there are only finitely
many Nash outcomes (Lemma~\ref{gen:lem:onpath}), so this connected
component induces a single outcome. At every joint rate, some sequence of steady-state outcomes converges to
it (Proposition~\ref{prop:index}).

For the entry game of Section~\ref{sec:entry},
Proposition~\ref{prop:entry}\ref{entry:two-pooling}--\ref{entry:no-pooling} gives a direct comparison. The
construction in Online Appendix~\ref{app:entry-all} works for each
fixed selection. Thus pooling on Out is the outcome of a patiently
stable profile if $t>2/3$, but not if $t<2/3$.

The following example shows why Corollary~\ref{cor:patient-ece} requires a genericity qualification. Both types pool, but the receiver is indifferent after their common signal.

\begin{proposition}\label{prop:patient}
In the game of Section~\ref{sec:rate-signaling}, suppose
Assumption~\ref{ass:priors} holds and receivers randomize equally
after $r$ at every history. Then the profile in which both types send
$r$ and receivers choose $U$ and $D$ equally often after $r$ and
choose $D$ after $s$ is patiently stable.
\end{proposition}

Proposition~\ref{prop:rate-signaling}(a) excludes this outcome
under balance. In the iterated limit, however, lifetimes become
arbitrarily long at a fixed discount factor $\delta<1$, so mistaken
abandonment dominates experimentation. Online
Appendix~\ref{app:rates} gives the proof and shows that the
result also holds with deterministic receiver policies.

\citet[Theorem~3]{fudenberg2018type} shows that patiently stable
off-path responses are supported on best replies to beliefs excluding
equilibrium-dominated types when receivers have unique on-path best
replies. Its Remark~5 suggests that mistaken abandonment could overturn
this conclusion without strictness but gives no example.
Proposition~\ref{prop:patient}, including its deterministic-policy
version, supplies one: $\theta_1$ is equilibrium dominated at $s$,
the receiver is indifferent after $r$, and $D$ is not optimal against
$\theta_2$. Under \eqref{eq:log-rate}, Theorem~\ref{thm:A} excludes
such types without on-path strictness.

\section{Concluding Discussion}

Experimentation affects equilibrium selection in two ways. How often agents experiment determines how much their opponents learn about play off the equilibrium path. How often different types of agents experiment determines what their opponents learn about them.

When each player moves at most once along a path in a game of perfect
information, balanced learning generically selects the unique SPE outcome.
This holds even if agents do not know Nature's randomizing probabilities or believe that
observations in one subgame are informative about play in another.

In signaling games, how the receiver plays after an unused signal
determines how quickly each type learns that sending it is unprofitable.
Types that learn more slowly experiment more often. Whenever some type
could gain under a different response, the receiver's play must be
optimal given the resulting mix of experimenters. For generic payoffs,
this consistency condition, together with strict losses for every type
at every unused signal, characterizes the outcomes of balanced learning.

An important motivation for the restrictions on off-path beliefs
in \citet{BanksSobel1987} and \citet{Cho1987} was that they are
implied by Kohlberg--Mertens stability. We show that Kohlberg--Mertens
stability is neither necessary nor sufficient for an outcome to be
a balanced learning limit, whereas Mertens stability is generically
sufficient.

Our analysis suggests an economic reason for this difference.
Kohlberg--Mertens stability requires robustness to every small
fixed perturbation. Mertens stability also implies robustness to
perturbations whose relative sizes depend continuously on the
receiver's strategy. Under learning, a change in the receiver's
response to an unused signal changes how quickly each type learns
that the signal is unprofitable and hence the relative frequencies
with which the types experiment.

Our results on subgame perfection and off-path beliefs use different
rate restrictions. At \(T=CH\log H\) for large \(C\), an agent may
expect many visits to a subgame over her lifetime but too few within
her planning horizon to justify experimenting there. Subgame perfection
can then fail even though the belief formula still holds. Receivers
learn the distribution of types without experimenting themselves.
If lifetimes grow sufficiently fast, however, the formula can fail.
A sender who mistakenly abandons her best signal may use an inferior
one for the rest of her life, so even rare mistakes can account for
most uses of an off-path signal.

Several issues remain open. In perfect-information games, we do not know how far balance can be relaxed while preserving the subgame-perfect outcome prediction. In signaling games, when several types are indifferent to sending an unused signal and each could gain under a different receiver response, we know that their expected numbers of experiments grow faster than \(\log H\). Determining their relative experimentation frequencies would tell us what receivers learn about the composition of senders in these cases.

\begingroup
\singlespacing
\small
\interlinepenalty=10000
\setlength{\bibsep}{4pt}
\pdfbookmark[1]{References}{bib-section}
\bibliographystyle{plainnat}
\bibliography{Off_Path_References}
\endgroup

\appendix
\onehalfspacing
\small
\paperdisplays
\binoppenalty=10000 % no line breaks at + or - inside formulas
\numberwithin{equation}{section}
\counterwithin{lemma}{section}
\counterwithin{proposition}{section}
\counterwithin{corollary}{section}
\counterwithin{theorem}{section}
\renewcommand{\theHlemma}{appendix.\thesection.\arabic{lemma}}
\renewcommand{\theHproposition}{appendix.\thesection.\arabic{proposition}}
\renewcommand{\theHcorollary}{appendix.\thesection.\arabic{corollary}}
\renewcommand{\theHtheorem}{appendix.\thesection.\arabic{theorem}}
\renewcommand{\theHequation}{appendix.\thesection.\arabic{equation}}
% \section*{Appendices}
\pdfbookmark[1]{Appendices}{proofs}
\noindent 
\section{Proofs of Lemmas~\ref{mod:response} and~\ref{pos:lem:local}}\label{app:local}

\subsection{Proof of Lemma~\ref{mod:response}}

\begin{proof}
Discounted dynamic programming gives optimal policies. For fixed
policies, $P_{it}(\pi_{-i})$ is polynomial in $\pi_{-i}$ since
there are finitely many histories through age $t$ and Nature's
true probabilities are fixed. The tail in \eqref{eq:stationary}
from age $m$ has mass $\gamma^m$, so the aggregate response is
continuous by uniform convergence. Brouwer's theorem on the product
of the mixed-strategy simplexes gives a steady state.
\end{proof}

\subsection{Proof of Lemma~\ref{pos:lem:local}}\label{app:strict-proof}

Fix $\tau$ as in the lemma. We evaluate deviations against $\tau$,
but the original steady states generate the histories. Since
experimentation at one decision may improve play at another, we
bound the agent's discounted loss across all her decisions.
We compare her policy with one that learns separately at each
decision and use relative entropy to relate her expected loss
under her beliefs to the frequency of mistakes under the true law.

\emph{Step 1. Choosing the Node.}
Write $R_j=c_j^nH_n$ for every node $j$, including terminal nodes,
and suppress the sequence index. By passing to a subsequence, we
can suppose that all ratios of $R_j$'s at active nodes converge in
$[0,\infty]$. From any active node $j$, the probability of reaching
an inactive descendant $d$ tends to zero since $R_d/R_j\to0$.
Thus $\tau$ and $\sigma^*$ induce the same continuation outcome
at every active node.

Suppose that at some active node an action used with positive
limiting probability is strictly suboptimal against $\tau$.
Choose such a node $h$ with $s=R_h$ of maximal order, so no such
node $j$ has $R_j/s\to\infty$. Fix a losing action $a^-$ there and
let $i$ be the mover. We call a node $j$ \emph{large} if
$R_j/s\to\infty$, and a decision at such a node a \emph{large decision}. At every other node $R_j=O(s)$.

At large player decision nodes limiting play is pure. To see this, work
backward through the large nodes. Any action used with positive
limiting probability leads to a large child, as does any chance
branch of positive probability. Thus the payoff from each such
action is generated by pure player continuations and Nature's
moves at their true probabilities. Two such actions cannot tie by
Assumption~\ref{ass:strict}(i), and neither can lose by the choice
of $h$.

At each large node $j$ of player $i$, put $N=R_j$ and denote the
limiting action by $0$. Call any competing action $b$ \emph{rare}
if its child has $R=O(s)$. Any other competitor leads to a large
child, so the same argument gives it a strictly lower limiting
payoff than $0$. Call these competitors \emph{inferior}. We impose
no strict payoff gap on rare competitors.

\emph{Step 2. Measuring the Loss from Experimentation.}
Follow an agent in role $i$ with prior $q$ using her optimal policy.
In this proof the sources are her opponents' decision nodes and
the chance nodes in $U_i$. Write $P$ for her true history law
and use $D$ also for the predictive law
under the product reference prior in \eqref{eq:prior}, holding
the policy fixed. Let $\mathcal F_t$ record her history before
match $t$. At any decision of $i$, write $v_a$ for the expected
payoff of action $a$ given the source parameters. A choice of $a$
incurs loss $\max_b v_b-v_a$, with zero loss in matches in which
the agent never moves. Write $W_t$ and $V_t$ for the conditional
expectations under $D$ of current and remaining discounted loss,
respectively. Thus
\[
 V_t=W_t+\beta\E_D[V_{t+1}\mid\mathcal F_t].
\]
The agent cannot affect which of her decisions is reached, so
the full-information benchmark is independent of her policy.
At every feasible history reached by the policy, Bayes' rule bounds
the posterior density under $q$ relative to that under $D$ between
$1/K_f$ and $K_f$, where $K_f=\overline f/\underline f$.
Full support gives every such finite history positive prior
probability. Comparing losses under the two posteriors before and
after applying optimality under $q$ shows that $V_t$ is at most
$K_f^2$ times the remaining expected loss under $D$ of any
comparison policy.

Let $ G_t=\sum_{\text{large }j\text{ of }i}
       R_j\E_D[\max_a v_a-v_0\mid\mathcal F_t]$ and $S_t=e+s+G_t .$ 
On the histories in Step~3, always taking $0$ at large decisions
would give expected discounted loss of order $G_t$ under $D$.
At all other decisions together, the loss is $O(s)$.
Step~5 uses a policy that experiments separately at each decision
to prove
\begin{equation}\label{strict:test}
 V_t\le C S_t^{4/5}.
\end{equation}
The constants $c,C>0$ are uniform along the subsequence and may vary
between uses.

\emph{Step 3. Typical Histories.}
Fix small $\xi,\zeta>0$. With $P$-probability at least
$1-\zeta$ the following bounds hold throughout
$[\xi H,H/\xi]$, with constants allowed to depend
on $\xi,\zeta$.
\begin{enumerate}[label=(\alph*)]
\item Each node $j$ has been visited at most $C(1+R_j)$ times.
At $h$ and all large decisions of $i$, predicted reach under $D$
is within constant factors of true reach. At her other decisions
it is $O(s/H)$.
\item Each large source $j$ outside the subtrees of inferior actions
has at least $cR_j$ observations. Action $0$ has been used at least
$cN$ times at each large decision of $i$.
\item If action $a$ was taken in $n$ previous matches and its
reference posterior mean is $\bar v_a$,
\[
 D(|v_a-\bar v_a|>u\mid\mathcal F_t)\le Ce^{-c(n+1)u^2}.
\]
For all $n$ above a fixed cutoff, $\bar v_a$ is within a preassigned
fixed tolerance of the actual expected payoff. Take this tolerance
small relative to the fixed payoff gaps and separations in Step~5.
\item At $h$ the reference posterior gives probability at least $c$
to parameters at which $a^-$ loses at least $c$.
\end{enumerate}

For (a)--(b), an event of stationary frequency $q'$ has expected
count through age $m=\lceil H/\xi\rceil$ at most
$\gamma^{-m}Tq'=O(Hq')$ by \eqref{eq:lifetime-count} and balance.
By Markov's inequality the count bound in (a) follows simultaneously
for all nodes, including the children of rare actions.
Paths up to $i$'s move are i.i.d. Counts on active prefixes are
comparable to their expected counts by concentration at the two
endpoints, and counts on inactive prefixes are bounded with high
probability. Reference predictions along a path multiply. Each
source factor is comparable to the ratio of child to parent counts
with one added to both, by Dirichlet updating. The same comparison
holds with high probability for chance moves with known positive
probabilities by the law of large numbers on each potential draw
sequence. Known zero-probability branches have zero weight.
The ratios telescope, giving the reach bounds.

A large source $j$ downstream of $i$ outside inferior subtrees must
follow action $0$ at a large decision. Always taking $0$ there
would give order $R_j$ observations of the source by the left
endpoint, by concentration. Departures from $0$ occur on $o(N)$
visits in expectation by the stationary count bound. They cost
$o(R_j)$ observations in expectation since the conditional
probability of reaching $j$ after $0$ is of order $R_j/N$ and
the potential continuation draws are independent of the choice.
This also gives the bound on uses of $0$.

For (c), a coordinate at a source with $m$ observations has
posterior tail probability at most $Ce^{-c(m+1)u^2}$ at distance
$u$ from its mean under $D$, by Chernoff bounds on the two gamma
variables in its beta representation. To compare $v_a$ with $\bar v_a$,
replace source means by posterior draws from the bottom of the
tree up. The weight of each source in the payoff change is at most
$C(m+1)/(n+1)$ by the path calculation above, since probabilities
upstream are still at their means. As $m\le n$, a union bound gives
(c)'s tail estimate. For the mean comparison, replace the means
by the true laws instead. Sources with bounded counts have vanishing
weight as $n$ grows, and summing Hoeffding bounds over all larger
counts gives uniform accuracy on every source stream.

For (d), at sufficiently large counts at least half the reference
posterior mass lies near the true law with high probability, uniformly
over counts. For bounded counts, balls of fixed radius have uniformly
positive mass by full support and compactness. Below $h$, inactive
sources have bounded counts by (a), and at active sources the true
laws converge to those under $\tau$. Center the balls at the opponent
strategies in $\tau$ and Nature's true laws. Independence under $D$,
continuity and the strict loss of $a^-$ against $\tau$ give (d).

\emph{Step 4. Bounding Mistakes under the True Law.}
Let $d_t$ be the conditional relative entropy of the true
next-match law from the reference prediction. We will bound the sum of expected current losses \(W_t\), weighting
them less heavily at histories where the remaining expected loss
\(V_t\) is large. This lets us use the bound \eqref{strict:test}
without requiring a uniform bound on \(G_t\).
Put $\eta=1/8$ and
$L_t=(1+V_t)^{-\eta}$. For $u=(1+V_{t+1})/(1+V_t)$, Jensen's
inequality applied to the likelihood ratio gives
\[
 \E_P[\log u\mid\mathcal F_t]
 \le d_t+\log\E_D[u\mid\mathcal F_t]
 \le d_t+C/H-\frac{W_t}{1+V_t}.
\]
The second inequality follows from the recursion for $V_t$ and
$-\log\beta\le2/H$ for large $H$. Multiply
$1-u^{-\eta}\le\eta\log u$ by $L_t$, take expectations and sum
over the interval in Step~3, stopping just before the first failure
of (a)--(d). For fixed true laws these are conditions on observed
histories. Since $L_tu^{-\eta}=L_{t+1}$ and $0<L_t\le1$,
telescoping gives
\begin{equation}\label{strict:tel}
 \E_P\sum_t\frac{W_t}{(1+V_t)^{1+\eta}}
 \le C+\E_P\sum_t L_t d_t .
\end{equation}

By the chain rule each source contributes to $d_t$ its conditional
observation probability under $P$ times its divergence $d_{j,k}$
after $k$ previous observations. Chance nodes in $U_i$ enter this
sum like any other source. Known chance probabilities contribute
zero. On the preassigned i.i.d.\ stream of source $j$,
$\E_P d_{j,k}^2\le C/(k+1)^2$. Indeed, bound divergence by
$\sum_a(p_a-\hat p_a)^2/\hat p_a$ for truth $p$ and Dirichlet
prediction $\hat p$. For a binomial count $X$ of mean $\mu=kp_a$,
the needed estimate is
$\E[(1+|X-\mu|)^4/(1+X)^2]\le C$, by the fourth central moment
on $X\ge\mu/2$ and the exponential lower tail otherwise.

Inside the expectation we can replace observation probabilities by
indicators since the stopping decision, $L_t$ and $d_{j,k}$ are
known before the match. Each prior count $k$ occurs at most once
among observations of a given source. By (a) and $L_t\le1$, sources
with $R_j=O(s)$ thus contribute at most
$C\sum_{k\le Cs}(k+1)^{-1}=O(\log s)$. For large sources in (b)
the sum runs only from $cR_j$ to $CR_j$, giving $O(1)$.

For sources after inferior actions, observations during the first
fixed number of uses of the action cost $O(1)$ in expectation.
Thereafter (b)--(c) keep its posterior mean payoff below that of
$0$ by a fixed margin. By (a) and independence of reach and continuation
under $D$, $W_t$ thus dominates a positive multiple of the true
probability of using the action, hence of observing the source. For small $\alpha>0$, Young's inequality gives
\[
 L_t d_{j,k}\le \alpha\frac{L_t}{1+V_t}+C_\alpha d_{j,k}^{1+\eta}.
\]
After weighting by observation probabilities, absorb the first
terms into the left side of \eqref{strict:tel}. The others sum to
$O(1)$ in expectation since $\E_P d_{j,k}^{1+\eta}\le C/(k+1)^{1+\eta}$.
Thus the left side of \eqref{strict:tel} is $O(\log s)$.

At each large decision of $i$, departures from $0$ occur $o(N)$
times in expectation. Since the decision is reached with probability
$N/H$ independently of the plan, alternatives are prescribed $o(H)$
times in expectation. Thus except on $o(H)$ dates in expectation,
the conditional probability of prescribing $0$ is at least $1/2$ at
every large decision. Write $p_t$ for the conditional probability of
prescribing $a^-$ at $h$. On these dates (a), (d) and reference independence of reach and continuation
give $HW_t\ge c(G_t+sp_t)$. By \eqref{strict:test},
\[
 \frac{W_t}{(1+V_t)^{1+\eta}}
 \ge \frac{c(G_t+sp_t)}{H(e+s+G_t)^{9/10}}
 \ge \frac{c s^{1/10}}{H}\,p_t .
\]
Since $\log s=o(s^{1/10})$, $\E_P\sum_t p_t=o(H)$ on the stopped
interval. By independence of the plan and reach,
$\sigma_h^n(a^-)=\eps\sum_{t\ge0}\gamma^t\E_P p_t$.
Age weights are at most $1/H$, stopping early costs at most
$\zeta$, and by balance the omitted ages have mass at most
$\xi+e^{-c/\xi}+o(1)$ for a constant depending only
on the balance bound. Letting $\xi,\zeta$ go to zero
contradicts the positive limiting frequency of $a^-$. It remains
to prove \eqref{strict:test}.

\emph{Step 5. The Comparison Policy and the Role of Strictness.}
Fix a history in Step~3 and suppress \(t\). Under the reference
posterior, visits to each decision of \(i\) are independent of the
parameters below it. At each decision with \(R_j=O(s)\) try each
action \(\lceil s^{2/3}\rceil\) times and then choose the action with
the highest sample mean. Sampling costs \(O(s^{2/3})\). The expected
payoff loss per subsequent visit is \(O(s^{-1/3})\) by bounded
rewards and finitely many actions. Since potential samples are
independent of visit times and the expected discounted number of
visits is \(O(s)\), the total expected loss is \(O(s^{2/3})\).

At a large decision put $K_0=\lceil N\rceil$,
$\Delta=\max_a v_a-v_0$ and $r_k=A\sqrt{\log(Sk)/k}$ for large $A$.
Try each competitor once, then choose the action with the highest
upper confidence bound. Action $0$ has fixed score
$\bar v_0+r_{K_0}$. A competitor with $k$ fresh trials has score
equal to its sample mean plus $r_k$. Let
$F_k=\{\exists b\ne0:v_b\ge v_0-2r_k\}$. Expected discounted loss
at this decision is at most
\begin{equation}\label{strict:policy}
 C\left[1+\sum_{k=1}^{K_0}r_k D(F_k)\right].
\end{equation}

The initial trials cost $O(1)$. Call an estimate inaccurate if its
error exceeds its radius.
An inaccurate estimate for $0$ costs
$O(N(SK_0)^{-4})$ in expectation by (b)--(c).
Conditional on the parameters, each fresh estimate on a preassigned
stream is inaccurate with probability at most $C(Sk)^{-4}$ by Hoeffding.
Choosing a competitor whose own estimate is inaccurate costs $O(1)$
in total expectation since each pair $(b,k)$ is used at most once.
If any fresh estimate is inaccurate, also charge $\Delta$ per visit.
Summing over $(b,k)$ bounds the conditional probability of this event
by $CS^{-4}$. By independence of visit times and continuation draws
the expected charge is at most $CN\E_D[\Delta]S^{-4}=O(1)$.

With accurate estimates the winning score is at least the best
payoff. After charging $\Delta$ it need only cover $v_0$, which it
does whenever the estimate for $0$ is accurate. Thus a chosen competitor with an
accurate estimate incurs remaining loss at most $2r_k$ and requires
$F_k$. Choosing $0$ can incur remaining loss only if $\Delta>0$,
so the same bound applies with $k=K_0$. All choices with $k\ge K_0$
together cost at most $CNr_{K_0}D(F_{K_0})$ in remaining expected
loss, absorbed by the sum in \eqref{strict:policy} by monotonicity.

Terms with $k\le S^{3/2}$ contribute at most
$CS^{3/4}\sqrt{\log S}$ to \eqref{strict:policy}.
For \(S^{3/2}<k\le K_0\) put \(u_k=S^{1/5}r_k\). We show that
\begin{equation}\label{strict:strip}
D(F_k)\le C\left[k^{-2}+\frac{\E_D\Delta}{u_k}\right].
\end{equation}
By Markov's inequality the second term covers
\(v_b-v_0>u_k\). Consider the strip
\(-2r_k\le v_b-v_0\le u_k\).

Let \(w\) be the limiting payoff of action \(0\) under pure player
continuations and Nature's true probabilities. Except on an event
of probability \(O(k^{-2})\), \(v_0\) is close to \(w\) and any competitor
in the strip has at most \(C(s+\log k)\) previous uses \(n\).
Indeed, (b)--(c) give error \(Ce^{-cN}\) for \(0\). Rare competitors
satisfy the count bound by (a), and an inferior competitor with
\(n>C'\log k\) is this close to \(w\) with probability at most
\(Ce^{-cn}\) by (c).

Whenever \(v_b=w\), there is a source reached following \(b\) where
shifting probability between two positive coordinates changes
\(v_b\) to first order. Otherwise, working backward, we could select
one positive-probability branch at each reached source without
changing \(v_b\). This would give pure opponent play and a single
branch at each chance node in \(U_i\) following \(b\), with known
chance probabilities unchanged, contrary to
Assumption~\ref{ass:strict}(ii) applied to \((0,b)\).

By compactness, finitely many neighborhoods cover all sufficiently
close values, with both coordinates and the absolute slope bounded
away from zero. If the equality set is empty the strip is empty
for sufficiently small tolerances.

Condition on all other parameters and on the sum of the two
coordinates. Their split \(x\) has a beta distribution. Let \(m\le n\)
be the number of observations of the pair and \(\bar x\) the
posterior mean of \(x\). By the beta concentration bound in (c),
\(|x-\bar x|\le C\sqrt{\log k/(m+1)}\) except on an event of
probability \(O(k^{-2})\). Thus on the indicated interior interval
the absolute log derivative of the beta density at \(x\) is at most
\(C\sqrt{(m+1)\log k}\), and its absolute second log derivative
is bounded by \(C(m+1)\). Since \(m\le C(s+\log k)\) and
\(k>S^{3/2}\), \(u_k\sqrt{(s+\log k)\log k}=o(1)\) uniformly.
Hence translating \(x\) by a fixed multiple of \(u_k\) changes the
density by at most a bounded factor.

Translate \(x\) in the direction that increases \(v_b\). Since the
slope is bounded away from zero and \(v_0\) is unaffected, a
sufficiently large multiple of \(u_k\) sends the strip into
\(\{\Delta\ge u_k\}\). The translation has unit Jacobian, so the
strip has probability at most \(C\E_D\Delta/u_k+O(k^{-2})\).
Summing over the finite cover and competitors proves
\eqref{strict:strip}.

Since \(r_k/u_k=S^{-1/5}\) and \(N\E_D\Delta\le G\),
the remaining terms contribute at most \(C(1+G/S^{1/5})\)
to \eqref{strict:policy}. Thus the total expected loss at
each large decision is \(O(S^{4/5})\). Summing over the finitely
many decisions and applying the posterior comparison in Step~2
proves \eqref{strict:test} and completes the proof.\hfill$\square$

\section{Proofs for Section~\ref{sec:signaling}}\label{app:experiments}

We maintain Assumption~\ref{ass:priors} throughout. Write
$H=(1-\beta)^{-1}$, $L=\log H$, and $\eps=1-\gamma$.
Constants $C,c>0$ may vary and may depend on the fixed priors and
payoffs. We specify below which bounds hold uniformly over true
responses.

\subsection{The Sender's Optimal Policy}\label{sec:index-allocation}

Fix a sender type. Each signal is an arm of a bandit. The state of
an arm is the sequence of responses the sender has observed when
using it. Under her prior, the streams of potential responses
are independent across arms, and using one arm leaves the states of
the others unchanged.

For an arm in state $y$, let $R_n$ be its payoff on use $n+1$.
Its Gittins index is
\begin{equation}\label{eq:index-definition}
 G_\beta(y)=\sup_{\tau\ge1}
 \frac{\E_y\sum_{n=0}^{\tau-1}\beta^n R_n}
      {\E_y\sum_{n=0}^{\tau-1}\beta^n}.
\end{equation}
Here the expectation is under the sender's posterior. The stopping
time $\tau$ uses only this arm's observations and may be infinite.

We call a policy that always chooses a highest-index arm an
\emph{index policy}. Online Appendix~\ref{app:proof-allocation}
proves the following result using the index theorem
\citep{Gittins1979,Whittle1980,Weber1992}.

\begin{proposition}\label{prop:index-allocation}
A policy that always selects an arm with the highest current index
is optimal. Every optimal policy chooses such an arm with probability
one at every finite history it reaches with positive subjective
probability.
\end{proposition}

\subsection{Single-Signal Estimates}\label{sec:single-arm}

Fix one signal and write $A$ for its response set $A_s$.
A response $a$ pays $r_a$. A possible response distribution
$z$ gives mean $\mu(z)=\sum_a z_a r_a$, and $M=\max_a r_a$.
The sender starts with prior $\nu_0$. Generate an i.i.d. sequence of
potential responses from the true distribution $p$. Write
$\widehat p_n$ for its empirical distribution after $n$ draws and
$\nu_n$ for the sender's posterior.
We write $G_\beta(\nu)$ for the index at posterior $\nu$, and
$G_{\beta,n}=G_\beta(\nu_n)$.

\emph{Index Bounds.}

If the sender can earn $x$ for sure, she can limit the cost of
experimenting by switching to $x$ once her cumulative loss exceeds
a fixed amount. This gives a bound on how much probability she can
assign to profitable responses when the index is at most $x$.
Online Appendix~\ref{app:proof-index} gives the proof.

\begin{lemma}\label{sa:index}
For any posterior $\nu$ and threshold $x$,
\begin{equation}\label{sa:index-bounds}
 \E_\nu\mu\le G_\beta(\nu)\le M,\qquad
 G_\beta(\nu)\le x+H\E_\nu[(\mu-x)_+].
\end{equation}
Fix $a>0$ and a bounded interval of thresholds. Uniformly over $x$
in this interval and all posteriors,
\begin{equation}\label{sa:screening-payoff}
 G_\beta(\nu)\le x\quad\Longrightarrow\quad
 \nu\{\mu\ge x+a\}\le C/H.
\end{equation}
\end{lemma}

The following estimates, proved in Online Appendix~\ref{app:proof-information},
hold uniformly over empirical distributions.

\begin{lemma}\label{sa:information}
For $x<M$, let
$I(p,x)=\min_{z:\,\mu(z)\ge x}\KL(p\Vert z)$.
This function is finite and continuous in $(p,x)$ on
$\Delta(A)\times(-\infty,M)$, and it is strictly positive exactly when
$\mu(p)<x$. It can tend to infinity as $x\uparrow M$. For every compact interval
$J\subset(-\infty,M)$ and every $\eta>0$,
\begin{equation}\label{sa:laplace}
 c_\eta e^{-n[I(\widehat p_n,x)+\eta]}
 \le\nu_n\{\mu\ge x\}
 \le C_\eta e^{-n[I(\widehat p_n,x)-\eta]},
 \qquad x\in J,\quad n\ge1.
\end{equation}
Also, for every $d>0$ there are constants $C,c>0$ such that
\begin{equation}\label{sa:posterior-concentration}
 \nu_n\{\|z-\widehat p_n\|_1\ge d\}\le Ce^{-cn}
\end{equation}
at every history of length $n\ge1$.
\end{lemma}

\paragraph{Experimentation Duration.}\label{sec:experiment-duration}

Suppose the sender can earn $x$ for sure. To allow for indifference
between experimenting and taking $x$, define
$N_\beta^-(x)=\inf\{k\ge0:G_{\beta,k}\le x\}$ and
$N_\beta^+(x)=\inf\{k\ge0:G_{\beta,k}<x\}$.
When the sender chooses between the arm and the sure
payoff, an index policy must use the arm at least $N_\beta^-(x)$
times and at most $N_\beta^+(x)$ times on the infinite path of play.

\begin{lemma}\label{sa:crossing}
Suppose $p_j\to p$, $x_j\to x$, and $\beta_j\to1$, with
$\mu(p)<x<M$. For either $\sigma\in\{-,+\}$, under the true law $p_j$,
\begin{equation*}
 \frac{N_{\beta_j}^\sigma(x_j)}{\log H_j}
 \longrightarrow \frac1{I(p,x)}
 \quad\text{in probability and in }L^1.
\end{equation*}
On each compact subset of $\{(p,x):\mu(p)<x<M\}$,
$\E_p[(N_\beta^\sigma(x))^2]=O((\log H)^2)$.

Moreover, for any compact interval $J\subset(-\infty,M)$, there is
a $c_0>0$ such that, for all large $H$ and every $x\in J$, the
index exceeds $x$ at every history of length $k\le c_0\log H$.
\end{lemma}

\begin{proof}
Write $u=\widehat p_k$. For any $\eta>0$, uniformly on compact
threshold intervals below $M$,
\begin{equation}\label{sa:index-test}
\begin{aligned}
 G_{\beta,k}\le x &\ \Longrightarrow\ L\le k[I(u,x)+\eta]+C_\eta,\\
 G_{\beta,k}\ge x &\ \Longrightarrow\ L\ge k[I(u,x)-\eta]-C_\eta.
\end{aligned}
\end{equation}
Indeed, the first premise gives $\nu_k\{\mu\ge x+a\}\le C/H$
by \eqref{sa:screening-payoff}. Under the second, \eqref{sa:index-bounds}
at $x-a$ gives $a\le H(M-x+a)\nu_k\{\mu\ge x-a\}$.
By uniform continuity choose $a>0$ so that $x+a<M$ and
$|I(u,x\pm a)-I(u,x)|\le\eta/2$, then apply \eqref{sa:laplace}
with $\eta/2$.
At $k=0$ take $u$ arbitrary. Full support gives uniformly positive
prior mass above $x+a$, so the first premise is impossible for large $H$.
Boundedness of $I$ now gives the last assertion.

Let $d=I(p,x)$, $L_j=\log H_j$ and choose $0<b<1/d<B$.
Decrease $c_0$ if necessary so $c_0<b$. With probability tending
to one, all empirical laws for $k\ge c_0L_j$ lie in any fixed
neighborhood of $p$, by Hoeffding's inequality and $p_j\to p$.
Taking this neighborhood and $\eta$ small, we have
$1/B<I(u,x_j)-\eta<I(u,x_j)+\eta<1/b$ with uniform slack.
Thus \eqref{sa:index-test} and the last assertion keep the index
above $x_j$ through $\lfloor bL_j\rfloor$ and put it below $x_j$
at $\lceil BL_j\rceil$, proving convergence in probability.

Finally, for bounded $x'$ and $\mu(p')\le x'-g$ with fixed $g>0$,
\begin{equation}\label{sa:crossing-tail}
 \P_{p'}\{N_\beta^+(x')>k\}\le Ce^{-ck},\qquad k\ge C_0L.
\end{equation}
For $x'>M$ this is immediate. Otherwise take the second implication
in \eqref{sa:index-test} at $x'-g/2$. For $u$ close to $p'$ the
information number there is uniformly positive by compactness.
For small $\eta$ and large $C_0$ the implication rules out an index
above $x'-g/2$, except on an event of probability $Ce^{-ck}$
by Hoeffding's inequality. Summing the tail gives the second moment
bound and hence uniform integrability.
\end{proof}

\paragraph{Mistaken Abandonment.}

If the index of an optimal signal falls far enough, a sender may
spend the rest of her life using an inferior signal. We bound the
probability that the index ever falls a fixed amount below the true
mean.

\begin{lemma}\label{sa:false}
For each fixed $g>0$, there are $C,\rho>0$ such that for all large
$H$, uniformly over $x$ in a bounded interval and true laws with
$\mu(p)\ge x+g$,
\begin{equation}\label{sa:false-bound}
 \P_p\{\exists k\ge0:G_{\beta,k}\le x\}
 \le C H^{-1-\rho}.
\end{equation}
\end{lemma}

\begin{proof}
If $\mu(p)\ge x+g$ and $G_{\beta,k}\le x$, then $x\le M-g$ and
$k\ge c_0L$ by Lemma~\ref{sa:crossing}. Hence
$\mu(u)\le x+g/2$ for $u=\widehat p_k$ by
\eqref{sa:index-bounds} and \eqref{sa:posterior-concentration}.
Thus $K=\KL(u\Vert p)\ge d>0$ uniformly. For a fixed sufficiently
small $t>0$, $(1-t)p+tu$ has mean above $x$, so convexity gives
$I(u,x)\le(1-t)K$. Applying \eqref{sa:index-test} with
$\eta=td/2$ gives
\[
 kK\ge L+\eta k-C_\eta.
\]
The probability of each empirical law $u$ under $p$ is at most
$e^{-kK}$ by comparing its likelihoods under $p$ and $u$.
Summing over at most $(k+1)^{|A|}$ laws at each $k\ge c_0L$ gives
\eqref{sa:false-bound} with $\rho=c_0\eta/2$.
\end{proof}

\subsection{Experimentation When All Signals Are Available}\label{sec:multiarm}

Fix the type and suppress its subscript. Consider any sequence of
response profiles $p^n\to p^*$ and $\delta_n,\gamma_n\to1$. Write
$v=\max_j\mu_j(p_j^*)$, $M_s=\max_a u_1(\theta,s,a)$ and, for $x<M_s$,
$I_s(p_s,x)=\min_{z:\mu_s(z)\ge x}\KL(p_s\Vert z)$.
For each signal $j$ generate an independent stream with law $p_j^n$.
Write $G_{j,k}^n$ for its index after $k$ observations and
$N_{j,n}^\pm(x)$ for the corresponding counts. Under any optimal
policy, the stationary frequency of $s$ is
$Q_s^n=\eps_n\E_{p^n}\sum_{t\ge0}\gamma_n^t\1\{s_t=s\}$.
The bounds hold for arbitrary environments $p^n$, as needed for both
parts of Theorem~\ref{thm:characterization}.

\begin{lemma}\label{lem:sandwich}
Choose any $r$ with $\mu_r(p_r^*)=v$, fix $\eta>0$, and write
$L_n=\log H_n$.
\begin{enumerate}[label=(\roman*)]
\item If $v+\eta<M_s$, then
\begin{equation}\label{eq:sandwich-lower}
 Q_s^n\ge \eps_n\E N_{s,n}^-(v+\eta)-O(\eps_n^2L_n^2).
\end{equation}
\item If $\mu_s(p_s^*)<v-\eta$, then
\begin{equation}\label{eq:sandwich-upper}
 Q_s^n\le \eps_n\E N_{s,n}^+(v-\eta)
 +\P\{\exists k:G_{r,k}^n<v-\eta\}.
\end{equation}
\end{enumerate}
\end{lemma}

Part~(i) allows $\mu_s(p_s^*)=v$, and part~(ii) places no restriction
on $M_s$.

\begin{proof}
Full support gives every realized finite history positive subjective
probability, so Proposition~\ref{prop:index-allocation} applies.
Until every index is at most $v+\eta$, only signals with index
above this threshold are chosen. Thus the first
$\tau_n=\sum_j N_{j,n}^-(v+\eta)$ periods contain exactly
$N_{s,n}^-(v+\eta)$ uses of $s$. Lemma~\ref{sa:crossing} gives
$\E\tau_n^2=O(L_n^2)$ since counts with $M_j\le v+\eta$ are zero.
Replacing survival weights in these periods by one costs at most
$\eps_n^2\E\tau_n^2$ in stationary frequency, by
$1-\gamma_n^k\le\eps_n k$. This proves \eqref{eq:sandwich-lower}.

If the index of $r$ stays at or above $v-\eta$, the sender cannot
use $s$ again once its index falls below $v-\eta$. On the complementary
event the normalized sum of survival weights is at most one,
giving \eqref{eq:sandwich-upper}.
\end{proof}

\begin{lemma}\label{lem:comparable-error}
Suppose $\mu_r(p_r^*)=v$ and \eqref{eq:log-rate} holds. For every
fixed $x<v$,
$\P\{\exists k:G_{r,k}^n<x\}=o(\eps_n)$.
\end{lemma}
\begin{proof}
Eventually the mean of $r$ exceeds $x$ by at least $(v-x)/2$.
Lemma~\ref{sa:false} bounds the probability by $C H_n^{-1-\rho}$
for some $\rho>0$. Under \eqref{eq:log-rate},
$T_n H_n^{-1-\rho}=H_n^{-\rho+o(1)}\to0$. This proves the claim since $\eps_n=1/T_n$.
\end{proof}

\begin{corollary}\label{cor:experiment-rates}
Let $p^n\to p^*$ and $\delta_n,\gamma_n\to1$, and let $s$ be any
signal.
\begin{enumerate}[label=(\alph*)]
\item If \eqref{eq:log-rate} holds and $\mu_s(p_s^*)<v$, then
\begin{equation*}
 \frac{Q_s^n}{\eps_n L_n}\longrightarrow
 \begin{cases}
  1/I_s(p_s^*,v),&M_s>v,\\
  0,&M_s\le v.
 \end{cases}
\end{equation*}
\item If $\mu_s(p_s^*)=v<M_s$, then $Q_s^n/(\eps_nL_n)\to\infty$,
whatever the relative rates of $\delta_n$ and $\gamma_n$.
\item The conclusions of part~(a) hold whatever the relative rates of
$\delta_n$ and $\gamma_n$ if some signal $r$ with $\mu_r(p_r^*)=v$ has
an index that never falls below $v$, for instance because $r$ pays
the same after every response.
\end{enumerate}
\end{corollary}
\begin{proof}
Write $D_n=Q_s^n/(\eps_nL_n)$. Since $\eps_n L_n\le L_n/H_n\to0$,
Lemmas~\ref{lem:sandwich}(i) and~\ref{sa:crossing} give
$\liminf_n D_n\ge 1/I_s(p_s^*,v+\eta)$ whenever $v+\eta<M_s$.
As $\eta\downarrow0$ this bound tends to infinity in (b), by
Lemma~\ref{sa:information}.

In (a) and (c), take $0<\eta<v-\mu_s(p_s^*)$. The probability
in \eqref{eq:sandwich-upper} is $o(\eps_n)$ by
Lemma~\ref{lem:comparable-error} in (a) and zero in (c).
If $M_s<v$, take $v-\eta>M_s$ so the count there is also zero.
Otherwise Lemma~\ref{sa:crossing} gives
$\limsup_n D_n\le 1/I_s(p_s^*,v-\eta)$. For $M_s>v$ the bounds
coincide as $\eta\downarrow0$ by continuity. For $M_s=v$ the upper
bound tends to zero. Indeed, every limit of minimizing laws must
be supported on maximizing actions, whereas $p_s^*$ is not, so
lower semicontinuity forces the divergence to infinity.
\end{proof}

\begin{lemma}\label{rx:uniform-nash}
For each type, the stationary expected payoff loss relative to its
best signal tends to zero uniformly over true response profiles and
optimal policies as $\delta,\gamma\to1$.
\end{lemma}
\begin{proof}
Otherwise, by compactness and finiteness of the signal set, along
some sequence $p^n\to p^*$ a signal $s$ with $\mu_s(p_s^*)<v$
has frequency bounded away from zero. Choose $\mu_s(p_s^*)<x<v$
with $x\ne M_s$. In \eqref{eq:sandwich-upper} at $\eta=v-x$,
the first term is zero if $x>M_s$ and $O(\eps_n\log H_n)$ otherwise
by Lemma~\ref{sa:crossing}. Lemma~\ref{sa:false} bounds the second
by $O(H_n^{-1-\rho})$. Both vanish since $\eps_n\le1/H_n$.
\end{proof}

\subsection{Learning the Distribution of Types at a Rare Signal}
\label{sec:receiver-inference}

Write $r(s)=\sum_\theta\lambda_\theta q_\theta(s)$ for the frequency
of $s$ in a fixed environment $q$. For $r(s)>0$, the true conditional
type distribution and the posterior of a receiver of age $t$ after
observing $s$ are respectively
\[
 w_\theta(s)=\frac{\lambda_\theta q_\theta(s)}{r(s)},\qquad
 \widehat w_{\theta,t}(s)=\frac{\lambda_\theta m_{\theta,t}(s)}
 {\sum_\vartheta\lambda_\vartheta m_{\vartheta,t}(s)}.
\]
Here $m_{\theta,t}(s)$ is the receiver's predictive probability
that a sender of type $\theta$ uses $s$, given the receiver's $t$
previous matches. The denominator is positive by full support. The
current signal is independent of the receiver's age and past matches.
Online Appendix~\ref{app:proof-rare} proves the following bound.

\begin{lemma}\label{rx:rare}
For a receiver drawn from the stationary population, uniformly in
$q$ with $r(s)>0$,
\begin{equation}\label{eq:rx-pop-bound}
 \E\|\widehat w_\gamma(s)-w(s)\|_1
 \le C\min\left\{1,\sqrt{\frac{\eps}{r(s)}}\right\}.
\end{equation}
Here $\widehat w_\gamma(s)$ denotes the posterior after $s$ when
the receiver's age has distribution $\eps\gamma^t$.
\end{lemma}

\begin{corollary}\label{rx:best-response}
If the frequencies $r_n(s)$ of $s$ in a sequence of environments
satisfy $r_n(s)/\eps_n\to\infty$ and the conditional type distribution
at $s$ converges to $w$, every limit of the population response to
$s$ is supported on $\BR_2(w,s)$.
\end{corollary}
\begin{proof}
An action suboptimal at $w$ is suboptimal in a neighborhood of $w$.
By Lemma~\ref{rx:rare}, the fraction of receivers with posteriors
outside this neighborhood tends to zero.
\end{proof}

\begin{corollary}\label{rx:nash-limit}
Every joint limit of steady states in the signaling game is Nash.
\end{corollary}
\begin{proof}
Lemma~\ref{rx:uniform-nash} and continuity of payoffs give optimality
for each sender type. At every signal of positive limiting probability,
$r_n(s)/\eps_n\to\infty$ and the conditional distribution converges
to the Bayes posterior. Corollary~\ref{rx:best-response} gives
receiver optimality at all such signals.
\end{proof}

\subsection{Proofs of Theorem~\ref{thm:A} and
Corollary~\ref{cor:reference}}

\begin{proof}[Proof of Theorem~\ref{thm:A}]
By Corollary~\ref{rx:nash-limit}, every signal that type $\theta$ uses
in the limit gives her payoff $v_\theta$. Balance implies \eqref{eq:log-rate},
so Corollary~\ref{cor:experiment-rates}(a) gives the claimed
frequencies, including a zero coefficient when $M_{\theta s}=v_\theta$.
Consequently,
$r_n(s)/(\eps_n\log H_n)\to
\sum_{\theta\in J_s}\lambda_\theta/I_{\theta s}>0$.
Normalizing gives $w_s$. Lemma~\ref{rx:rare} bounds the expected
distance between a receiver's posterior and the actual type
distribution by $C\sqrt{\eps_n/r_n(s)}=O((\log H_n)^{-1/2})$,
giving convergence in mean to $w_s$.
Corollary~\ref{rx:best-response} gives the response restriction.
\end{proof}

\begin{proof}[Proof of Corollary~\ref{cor:reference}]
Fix a type $\theta$ and a signal $r=r_\theta$ as in the corollary.
Since $r$ is used on-path, its probability is bounded away from zero.
Every receiver action outside the set of limiting best replies loses
at least a fixed amount at the limiting Bayes posterior. Thus taking
such an action requires a posterior at least a fixed distance from
the actual conditional type distribution for all large $n$. By
Lemma~\ref{rx:rare} and Markov's inequality the stationary probability
of such an action is $O(\sqrt{\eps_n})$. In particular, by the
hypothesis on $r$, so is the probability that a trial of $r$ pays
less than $v_\theta$.

Fix $\eta>0$ and take $U>0$ bounding absolute payoffs. By
\eqref{sa:posterior-concentration}, for all $k\ge k_0$ with $k_0$
sufficiently large, the posterior mean is within $\eta/2$ of the sample mean
at every history. Since the index is at least the posterior mean,
an index below $v_\theta-\eta$ requires at least a fraction
$a=\min\{\eta/(4U),1/2\}$ of draws to pay less than $v_\theta$.
Increase $k_0$ so that $ak_0/2>1$. Since
$v_\theta-\eta<M_{\theta r}$, Lemma~\ref{sa:crossing} rules out a
crossing before $k_0$ for all large $n$. A union bound over the
positions of low payoffs gives
\[
 \P\{\exists k:G_{r,k}^n<v_\theta-\eta\}
 \le \sum_{k\ge k_0}2^k(C\sqrt{\eps_n})^{ak}=o(\eps_n).
\]
This replaces Lemma~\ref{lem:comparable-error} for each type at the
steady states in question, which is the only place where the proof of
Theorem~\ref{thm:A} uses \eqref{eq:log-rate}. That proof therefore
applies without it.
\end{proof}

\section{Proofs for Section~\ref{sec:stability}}\label{app:stability}

Online Appendix~\ref{app:supportC} proves
Proposition~\ref{prop:ckm-extended-information} and the genericity lemmas.
Assumption~\ref{ass:priors} holds throughout.
Sections~\ref{sec:attainment} and~\ref{app:char-proofs} impose
\eqref{eq:log-rate}.

\subsection{Choosing the Responses to Unused Signals}
\label{sec:ckm-information}

We apply stability to the strategic form. A pure plan for the sender is
a function $f\in\mathcal F=S^\Theta$, and a pure plan for the receiver is
a vector $g\in\mathcal G=\prod_{s\in S}A_s$. Write $x$ for a profile of
mixed strategies over these plans and $p_s(x)$ for the receiver's
marginal distribution of actions after $s$.

A perturbation $\kappa$ imposes a nonnegative lower bound on the
probability of each pure plan, with the bounds summing to less than one
for each player. Write $\BR(\kappa,x)$ for the product of the two
constrained best-response sets against $x$. We use the following
implication of Mertens stability
\citep*{HJPV2001}. For every neighborhood $V$
of a stable set $K$, there is an $\eta>0$ such that for every continuous
map $x\mapsto\kappa(x)$ with $\sup_x\|\kappa(x)\|_\infty<\eta$, there is an
$x\in V$ satisfying
$x\in\BR(\kappa(x),x)$.
Each player takes the bounds $\kappa(x)$ as given when computing a best
response. We call this property \emph{continuous KM robustness}.
 Definition~4 of \citet{HJPV2001} states this property, and its Theorem~1
establishes it for the homotopy-stable sets of Definition~2. As noted after Definition~2, the stable sets of  \citet{Mertens1989} are homotopy stable. All the lower bounds we use are strictly positive, so we need the
property only for completely mixed perturbations.

Take a nonempty compact connected set $K$ of Nash equilibria with this
property and suppose that all its profiles induce the same outcome.
Write $U$ for the set of signals used, and $v_\theta$ for the payoff of
type $\theta$. For $s\notin U$, let $J_s=\{\theta:M_{\theta s}>v_\theta\}$.
Suppose
\begin{equation}\label{eq:ckm-no-maximal-equality}
 M_{\theta s}\ne v_\theta
 \quad\text{for every }\theta\in\Theta,\quad s\notin U.
\end{equation}
We verify both the common outcome property and
\eqref{eq:ckm-no-maximal-equality} for generic payoffs below.

For $\theta\in J_s$, Lemma~\ref{sa:information} shows that
$I_{\theta s}(p;v_\theta)$ in \eqref{eq:information} is finite and
continuous on the entire response simplex. It vanishes exactly when
$\mu_{\theta s}(p)\ge v_\theta$. For fixed $v$ we suppress the second
argument. Write $w_s(p;v)$ for the belief in \eqref{eq:weights}
evaluated at $p$ and $v$, whenever $J_s$ is nonempty and every type
strictly loses by sending $s$.

\begin{proposition}\label{prop:ckm-extended-information}
Under \eqref{eq:ckm-no-maximal-equality}, there is an $x^*\in K$ with
the following property at every $s\notin U$ with $J_s\ne\varnothing$.
The response $p_s^*=p_s(x^*)$ is optimal at a belief $\eta_s$ satisfying
\begin{equation}\label{eq:ckm-strict-weights}
 \begin{cases}
  \eta_s=w_s(p_s^*;v), &\text{if }Z_s=\varnothing,\\
  \supp\eta_s\subseteq Z_s, &\text{otherwise},
 \end{cases}
 \qquad
 Z_s=\{\theta:\mu_{\theta s}(p_s^*)=v_\theta\}.
\end{equation}
\end{proposition}

\subsection{Generic Properties of the Payoff Arrays}\label{gen:sec:genericity}

Hold type shares fixed and vary terminal payoffs independently. In the following lemma, $x$ denotes the vector of free probabilities on fixed supports and $u$ the vector of terminal payoffs.

\begin{lemma}\label{gen:lem:parameters}
Let $F$ be a $C^1$ map from an open subset of
$\mathbb R^n\times\mathbb R^d$ into $\mathbb R^m$, with $m\ge n$.
Suppose $DF(x,u)$ is onto at every zero of $F$. For almost every $u$,
if $m=n$ then $D_xF$ is nonsingular at every zero, and if $m>n$ there
are no zeros.
\end{lemma}

\emph{On-Path Indifferences.}
Fix nonempty sender supports $X_\theta\subseteq S$, let
$U=\bigcup_\theta X_\theta$, and fix receiver supports $B_s\subseteq A_s$
for $s\in U$. All distributions on these supports have strictly positive
coordinates there. Choose $r_\theta\in X_\theta$ and $a_s^0\in B_s$.
For the indifference equations, use the payoff to $r_\theta$ as the
reference value $v_\theta=\mu_{\theta r_\theta}(p_{r_\theta})$. This is
smooth in probabilities and payoffs even away from equilibrium.
Write $F_{\rm on}$ for the vector of differences
\begin{align*}
 F_{\theta s}&=\mu_{\theta s}(p_s)-v_\theta,
 &&s\in X_\theta\setminus\{r_\theta\},
 \\
 F_{sa}&=\sum_\theta\lambda_\theta q_\theta(s)
 [u_2(\theta,s,a)-u_2(\theta,s,a_s^0)],
 &&s\in U,\ a\in B_s\setminus\{a_s^0\}.
\end{align*}
We have multiplied each receiver payoff difference by the positive
probability of the signal. There are
$d_{\rm on}=\sum_\theta(|X_\theta|-1)+\sum_{s\in U}(|B_s|-1)$
equations and as many free probability coordinates.

Generic finiteness of equilibrium outcomes is known for games with
perfect recall, for sequential equilibria by \citet{Kreps1982} and
for Nash equilibria by \citet{GovindanWilson2001}. We also need
regularity of the indifference equations and strict comparisons with
choices outside the supports.

\begin{lemma}\label{gen:lem:onpath}
For almost every payoff array, the following hold for all choices of
supports.
\begin{enumerate}
\item $F_{\rm on}=0$ has at most one solution, and its Jacobian in
the free probability coordinates is nonsingular at any solution.
\item At a solution, no $s\in U\setminus X_\theta$ ties with $r_\theta$
for type $\theta$, and no $a\in A_s\setminus B_s$ ties with $a_s^0$
for the receiver at $s\in U$.
\item At a solution, $u_1(\theta,s,a)\ne v_\theta$ for every
$s\notin U$, $\theta\in\Theta$, and $a\in A_s$.
\end{enumerate}
In particular there are only finitely many Nash outcomes.
\end{lemma}

We use the next lemma both to exclude the second case of
\eqref{eq:ckm-strict-weights} and to rule out indifference to
sending an unused signal in a learning limit.

\begin{lemma}\label{gen:lem:zero-gap}
For almost every payoff array, at every solution of $F_{\rm on}=0$
and every $s\notin U$, no pair $(p_s,\eta_s)$ satisfies both
$\mu_{\theta s}(p_s)=v_\theta$ for every $\theta\in\supp\eta_s$ and
$\supp p_s\subseteq\BR_2(\eta_s,s)$.
\end{lemma}

To count off-path indifference equations, we need differentiability
of the information numbers on each response face.

\begin{lemma}\label{gen:lem:KL-C1}
Fix payoffs $u=(u_a)_{a\in A}$, a number $v<M=\max_{a\in A}u_a$, and a
nonempty $B\subseteq A$. Let $\mathcal Q$ be the set of all
$q\in\Delta(A)$ with $\sum_aq_au_a\ge v$, and let
$I(p,v)=\min_{q\in\mathcal Q}\KL(p\Vert q)$ as in
Lemma~\ref{sa:information}. This function is continuously
differentiable in the free coordinates of $p$ on $\ri\Delta(B)$,
where $\ri$ denotes relative interior.
\end{lemma}

Write $\mathcal A$ for the set of unused signals with $J_s\ne\varnothing$,
and $\mathcal D$ for the remaining unused signals. For $s\in\mathcal A$
fix a receiver support $B_s\subseteq A_s$ and an action $a_s^0\in B_s$.
Use the on-path reference values $v_\theta$ defined above, and
consider the responses $p_s\in\ri\Delta(B_s)$ at which every type
strictly loses, so that $\mu_{\theta s}(p_s)<v_\theta$ for all
$\theta$. At these responses all information numbers entering the
weights are positive and finite, so $w_s(p_s;v)$ is continuously
differentiable in $p_s$ by Lemma~\ref{gen:lem:KL-C1}. Let $G_s$ be the vector
of receiver payoff differences with components
\begin{equation}\label{gen:eq:offpath-equations}
 G_{sa}(p_s;v)=\sum_\theta w_{\theta s}(p_s;v)
 [u_2(\theta,s,a)-u_2(\theta,s,a_s^0)],
 \qquad a\in B_s\setminus\{a_s^0\}.
\end{equation}

\begin{lemma}\label{gen:lem:KL-generic}
For almost every payoff array, the following hold for all choices of
supports, at every solution of $F_{\rm on}=0$, every $s\in\mathcal A$,
and every $p_s\in\ri\Delta(B_s)$ at which every type strictly loses
and $G_s(p_s;v)=0$. The derivative $D_{p_s}G_s$ in the free
coordinates of $B_s$ is nonsingular, and no action outside $B_s$ ties
with $a_s^0$ at $w_s(p_s;v)$.
\end{lemma}

\subsection{Finding Steady States near a Given Outcome}
\label{sec:attainment}

Fix a Nash profile $(q^*,p^*)$ with sender payoffs $v^*$, allowing both
players to mix on-path. Use $U,X_\theta,B_s,\mathcal A$ and $\mathcal D$
as above for this profile.

\begin{proposition}\label{prop:attainment}
Suppose the following hold.
\begin{enumerate}[label=(\roman*)]
\item The on-path Jacobian of $F_{\rm on}$ is nonsingular. Each
type $\theta$ strictly prefers the signals in $X_\theta$ to every
signal in $U\setminus X_\theta$, and the receiver strictly prefers
the actions in $B_s$ to those outside $B_s$ at each $s\in U$.
\item For every unused $s$ and every $\theta$,
$\mu_{\theta s}(p_s^*)<v_\theta^*$ and $M_{\theta s}\ne v_\theta^*$.
\item For each $s\in\mathcal A$,
$B_s=\BR_2(w_s(p_s^*;v^*),s)$ and
$D_{p_s}G_s(p_s^*;v^*)$ is nonsingular in the free coordinates
of $B_s$.
\end{enumerate}
Then for each fixed prior profile satisfying
Assumption~\ref{ass:priors} and each sequence
$\delta_n,\gamma_n\to1$ satisfying \eqref{eq:log-rate}, there are
steady states in which $q^n\to q^*$ and $p_s^n\to p_s^*$ for all
$s\in U\cup\mathcal A$. In particular the outcomes converge to that
of $(q^*,p^*)$.
\end{proposition}

The proof is in Online Appendix~\ref{app:attainment-proof}.

\subsection{Proofs of Theorems~\ref{thm:characterization}
and~\ref{thm:generic-attainability}}\label{app:char-proofs}

Fix a payoff array in the full-measure set $\mathcal P^*$ where
Lemmas~\ref{gen:lem:onpath}, \ref{gen:lem:zero-gap}
and~\ref{gen:lem:KL-generic} all hold.

\begin{proof}[Proof of Theorem~\ref{thm:characterization}]
\emph{Part~(a).} Let $(q^*,p^*)$ be a limit of steady states along a
sequence satisfying \eqref{eq:log-rate}. It is a Nash equilibrium by
Corollary~\ref{rx:nash-limit}, and its on-path coordinates solve
$F_{\rm on}=0$ for its supports. By Lemma~\ref{gen:lem:onpath},
$M_{\theta s}\ne v_\theta$ for every type at every unused signal.
Thus at each $s\in\mathcal D$ we have
$\mu_{\theta s}(p_s^*)\le M_{\theta s}<v_\theta$ for every $\theta$,
so condition~(i) of Definition~\ref{def:consistent} holds there.

Fix $s\in\mathcal A$ and let
$Z_s=\{\theta:\mu_{\theta s}(p_s^*)=v_\theta\}$ be the set of types
that are indifferent to sending $s$. Suppose \(Z_s\ne\varnothing\). Since \(M_{\theta s}\ne v_\theta\),
every type \(\theta\in Z_s\) has
\(M_{\theta s}>\mu_{\theta s}(p_s^*)=v_\theta\), while every type
outside \(Z_s\) strictly loses from sending \(s\). Thus by
Corollary~\ref{cor:experiment-rates}(a)--(b), the expected number
of times a sender uses \(s\) over her lifetime grows faster than
\(\log H_n\) for types in \(Z_s\) and is \(O(\log H_n)\) for all
other types. Consequently \(r_{q^n}(s)/\eps_n\to\infty\) and every
limit point \(\eta_s\) of the conditional distribution of types
given \(s\) is supported on \(Z_s\). By
Corollary~\ref{rx:best-response}, the receiver's limiting response
must then satisfy \(\supp p_s^*\subseteq\BR_2(\eta_s,s)\),
contradicting Lemma~\ref{gen:lem:zero-gap}.

Thus every type strictly loses from sending \(s\), and
Theorem~\ref{thm:A} gives
\(\supp p_s^*\subseteq\BR_2(w_s(p_s^*;v),s)\).

\emph{Part~(b).} Let $(q^*,p^*)$ be an ECE. We verify the hypotheses of
Proposition~\ref{prop:attainment}, with $v^*=v$. The on-path
coordinates solve
$F_{\rm on}=0$ for the supports $X_\theta=\supp q_\theta^*$ and
$B_s=\supp p_s^*$, $s\in U$. Lemma~\ref{gen:lem:onpath} gives the
nonsingular Jacobian and excludes ties with choices outside these
supports. With the Nash property this is~(i). At every unused signal,
Definition~\ref{def:consistent}(i) gives $\mu_{\theta s}(p_s^*)<v_\theta$
and Lemma~\ref{gen:lem:onpath}(3) gives $M_{\theta s}\ne v_\theta$
for every type, proving~(ii). For~(iii), fix $s\in\mathcal A$ and put
$B_s=\supp p_s^*$. By Definition~\ref{def:consistent}(ii), all actions
in $B_s$ are best replies to $w_s(p_s^*;v)$, so $G_s(p_s^*;v)=0$.
Lemma~\ref{gen:lem:KL-generic} gives the nonsingular derivative and
shows that no action outside $B_s$ is a best reply to
$w_s(p_s^*;v)$. Hence
$B_s=\BR_2(w_s(p_s^*;v),s)$. Proposition~\ref{prop:attainment} now
gives the steady states.
\end{proof}

\begin{proof}[Proof of Theorem~\ref{thm:generic-attainability}]
Let $K$ be a nonempty compact connected set of Nash equilibria with
continuous KM robustness. Every Mertens-stable set has these properties
(Section~\ref{sec:ckm-information}). By Lemma~\ref{gen:lem:onpath},
the continuous outcome map takes finitely many values on $K$,
so connectedness gives a single outcome. The same lemma gives
\eqref{eq:ckm-no-maximal-equality} at that outcome.
Proposition~\ref{prop:ckm-extended-information} gives a profile
$x^*\in K$ whose response at each $s\in\mathcal A$ is supported on
best replies to a belief $\eta_s$ satisfying
\eqref{eq:ckm-strict-weights}. Lemma~\ref{gen:lem:zero-gap} rules out
the second case there. Thus every type strictly loses from each
$s\in\mathcal A$, and the response is supported on best replies to
$w_s(p_s^*;v)$. At each $s\in\mathcal D$,
\eqref{eq:ckm-no-maximal-equality} implies $M_{\theta s}<v_\theta$
for every type. Hence the behavioral strategies induced by $x^*$
satisfy Definition~\ref{def:consistent}, and
Theorem~\ref{thm:characterization}(b) applies.
\end{proof}

\clearpage
\setcounter{page}{1}
\section*{Online Appendix}
\pdfbookmark[1]{Online Appendix}{online-appendix}

\section{Subgame Perfection under Independent Beliefs}\label{app:conditional}

We allow payoff ties throughout this appendix. We assume that
observations following any one of an agent's decisions reveal
nothing about the probability of reaching any of her decision
nodes or about play following her other decisions. This lets us
study her incentives to experiment separately at each node.

Consider a finite game of perfect information in which no player
moves more than once along any path. Player $i$ can have several
decision nodes, but they must lie on mutually exclusive branches.
Let $H_i$ be the set of these nodes. As in
Section~\ref{pos:sec:selection}, player $i$'s sources are the
opponents' decision nodes and the chance nodes in $U_i$. For each
$h\in H_i$, let $B_i(h)$ contain all her sources strictly below $h$.
These sets are disjoint for different $h$. Let $R_i$ contain her
remaining sources. Draws at sources in $R_i$, together with chance
moves whose probabilities $i$ knows, determine whether she moves
and, if so, where.

\begin{assumption}\label{ass:independence}
For each player $i$, the prior factors as
\begin{equation}\label{pos:eq:block-prior}
 q_{i,0}=q_i^R\otimes\bigotimes_{h\in H_i}q_i^h,
\end{equation}
where $q_i^R$ is a prior on the sources in $R_i$, $q_i^h$ is a prior
on those in $B_i(h)$, and each factor satisfies \eqref{eq:prior}.
\end{assumption}

Within each of these sets of sources, beliefs may be arbitrarily
correlated subject to \eqref{eq:prior}. In particular, the agent
may learn about the payoff of one action at $h$ by choosing another
action there.

Let $\mathcal O_{\SPE}$ be the set of outcomes induced by subgame-perfect equilibria of the stage game.
We measure distance to this set in total variation.

\begin{theorem}[Subgame-Perfect Outcomes]\label{pos:thm:independent}
Consider a finite game of perfect information in which no player moves
more than once along a path. Under Assumption~\ref{ass:independence},
every outcome that is a balanced learning limit can be induced by a
subgame-perfect equilibrium. Equivalently, for every finite $K\ge0$,
\begin{equation}\label{pos:eq:selection}
 \lim_{\substack{\delta,\gamma\to1\\1-\delta\le K(1-\gamma)}}
 \ \sup_{\pi\in\mathcal E(\delta,\gamma)}
 \dist\bigl(\mathcal O(\pi),\mathcal O_{\SPE}\bigr)=0.
\end{equation}
\end{theorem}

If $\mathcal O_{\SPE}$ is a singleton, as when backward induction
never encounters a tie, steady-state outcomes converge to it along
every balanced sequence. Agreement among pure backward-induction
outcomes alone does not suffice, since mixing at a tie can change
optimal choices earlier in the tree.

\subsection{Learning Conditional on a Visit}

To prove Theorem~\ref{pos:thm:independent}, we need a bound on the
payoff loss conditional on reaching a decision node even when the
probability of reaching it tends to zero. Let $p$ specify opponents' strategies and
Nature's distributions at the nodes in $U_i$, holding known chance
probabilities fixed. Fix a decision node $h$ of player $i$ that
can be reached for some $p$. Write $c_h(p)$ for the probability of reaching
$h$ and $v_i(a;p)$ for the expected payoff from choosing $a$ there. For an agent following policy $\sigma$, let $A_{h,t}$ be the
action she would take at $h$ at age $t$. For $c_h(p)>0$, define
\begin{equation*}
 \mathcal R_h(\delta,\gamma;p,\sigma)
 =\max_a v_i(a;p)
 -(1-\gamma)\sum_{t\ge0}\gamma^t
       \E_p^\sigma[v_i(A_{h,t};p)].
\end{equation*}
Reaching $h$ is independent of the agent's age and personal history.
The age distribution conditional on a visit is therefore
$(1-\gamma)\gamma^t$. Thus $\mathcal R_h$ measures the agent's
expected payoff loss conditional on a visit relative to knowing
all her source parameters.

\begin{lemma}[Uniform Learning Conditional on a Visit]
\label{pos:lem:independent}
Under the game and prior assumptions of Theorem~\ref{pos:thm:independent},
\[
 \lim_{r\to\infty}
 \;\sup_{\substack{
   0<\delta\le1,\ 0<\gamma<1\\
   p:\,c_h(p)H\ge r\\
   \sigma\in\Opt_{\delta\gamma}(q_{i,0})}}\;
 \mathcal R_h(\delta,\gamma;p,\sigma)=0.
\]
Here $p$ ranges over the distributions at all of $i$'s sources, and
$\Opt_{\delta\gamma}(q_{i,0})$ denotes the set of policies optimal
given player~$i$'s prior and $\delta \gamma$.
\end{lemma}

Lemma~\ref{pos:lem:independent} holds at every relative rate and is
uniform over the source parameters. We can therefore apply it to
the same policy in two environments that differ in how opponents
play after $h$. We use balance only to infer that a bounded expected
number of visits within the planning horizon implies a bounded
expected number of visits over a lifetime.

\subsection{Separation of Decisions}

Fix a decision node $h$ of player $i$. Call the path up to $i$'s
move, or to termination if she never moves, the \emph{route}.
Consider the decision problem in which the agent observes the route
in every match but receives payoffs and observes subsequent play
only when the route ends at $h$.

\begin{lemma}[Separation of Decisions]\label{pos:lem:separate}
Under the assumptions of Theorem~\ref{pos:thm:independent}, for each
vector $p$ of source parameters, every optimal policy induces the
same distribution of play at $h$ as some optimal policy for this
decision problem.
\end{lemma}

\begin{proof}[Proof of Lemma~\ref{pos:lem:separate}]
Fix an optimal policy in the full problem. In the problem for $h$, simulate the observations
following each of the agent's other decisions using independent draws
at fixed parameters $z$ for those subtrees. These draws serve as
private randomization. Run the full policy on the resulting history.
Average its prescriptions conditional on the history in the
separate problem. This gives an equivalent policy by perfect recall.
The likelihood of the observed routes and outcomes at $h$ is common
to all simulations consistent with this history, so the resulting
policy does not depend on the unknown parameters of the separate problem.
Its expected discounted payoff from visits to $h$, averaged over
$q_i^R$ and $q_i^h$, is some $F_h(z)\le V_h$,
where $V_h$ is the optimum in the problem for $h$.

By independence, the contribution of $h$ to the full policy's prior
payoff is the integral of $F_h$ over the prior on $z$. Since the agent
observes every route and cannot affect it, she can achieve all the
$V_h$ simultaneously by combining the separate optimal policies.
Payoffs in matches where she never moves are independent of her choices. Thus
full optimality requires $F_h(z)=V_h$ almost surely. This equality
holds everywhere by full support and continuity of $F_h$ (truncate
the discounted sum as in Lemma~\ref{mod:response}). Simulating at
the true $z$ therefore gives an optimal policy with the required
law, even if the full policy uses these observations to break ties.
\end{proof}

\subsection{Learning When Opportunities to Act Are Rare}
\label{pos:app:local-learning}

Consider the separate problem at $h$. Write $\rho$ for the parameters
of the route sources, $\theta$ for those below $h$, and $c=c_h(\rho)>0$.
We allow any joint prior $q_0$ on these sources satisfying
\eqref{eq:prior}. As in Appendix~\ref{app:strict-proof}, fix a policy
and let $P$ be the true law, $D$ the predictive law under the product
Dirichlet reference prior, and $\mathcal F_t$ the history before match
$t$. Write $\widehat c_t$ for the visit probability predicted by $D$
and $d_t$ for the divergence of the true next-match law from the
reference prediction given $\mathcal F_t$. The policy is the same
under both laws. Its choice probabilities cancel from Bayes' rule,
so the reference posterior remains a product of Dirichlet laws.

Put $H=1/(1-\beta)$, $R=cH\ge1$, and $m=\lceil\sqrt R/c\rceil$.
The agent observes the route in every match. By starting our
comparison at $m$ we allow her to learn the visit probability at
a cost of only $O(\sqrt R)$ expected visits.

\begin{lemma}[Prediction of Visits and Histories]
\label{pos:lem:local-inputs}
Uniformly over true parameters and policies, with empty sums set to zero,
\begin{align}
 P\{\widehat c_t\notin[c/2,2c]\}&\le C/[c(t+1)]
                  &&(t\ge0),\label{pos:eq:local-reach-error}\\
 \E_P\sum_{t=m}^{n-1}d_t&\le C[1+\log(1+cn)]
                  &&(n\ge1).\label{pos:eq:local-record}
\end{align}
\end{lemma}

\begin{proof}
By the chain rule the left side of \eqref{pos:eq:local-record} measures
the divergence of the true history law from the law that switches
to reference predictions after the first $m$ matches.
By Step~4 of Appendix~\ref{app:strict-proof}, after $k$ draws on a
source's potential stream the expected divergence from its reference
prediction is at most $C/(k+1)$. A route source reached with
probability $r$ has $N\sim\mathrm{Bin}(t,r)$ past observations,
independently of its own stream. Its expected contribution in match
$t$ is at most $Cr\E[1/(N+1)]\le C/(t+1)$. By the chain rule,
the expected divergence for the entire route has the same bound.
Recording just the visit indicator gives
$\E_P\kl(c\Vert\widehat c_t)\le C/(t+1)$. Outside $[c/2,2c]$,
$\kl(c\Vert x)\ge c\log(c/x)+x-c\ge c(\log 2-1/2)$,
proving \eqref{pos:eq:local-reach-error}.

For $n>m$ the route contributions from $m$ to $n-1$ sum to at most
$C\log(n/m)\le C\log(1+cn)$. For each source below $h$, replace
its conditional observation probabilities by observation indicators
inside the expectation, as in Appendix~\ref{app:strict-proof}.
Each prior count $k$ then occurs at most once and is less than the
number $V$ of visits to $h$ through match $n-1$. Since $V$ is
independent of the source's potential draws, the source's contribution is at most
$C\E_P\sum_{k=0}^{V-1}(k+1)^{-1}\le C[1+\log(1+cn)]$.
\end{proof}
\subsection{From Bayesian Regret to Regret Conditional on a Visit}

Let $I_t$ indicate a visit to $h$, let $a_t$ be the prescribed action,
and let $\ell(a_t,\theta)$ be its payoff loss at $h$ relative to the
best action given $\theta$. For an evaluation discount $\beta\le\lambda<1$
write $L=1/(1-\lambda)$.

\begin{lemma}[Uniform Learning with Two Discount Factors]
\label{pos:lem:general}
Fix the game and the prior $q_0$ as above. Then
\[
 \lim_{r\to\infty}
 \sup_{\substack{0<\beta\le\lambda<1\\
  (\rho,\theta):\,c_h(\rho)H\ge r\\
  \sigma\in\Opt_\beta(q_0)}}
 \frac1{cL}\E_P^\sigma\sum_{t\ge0}\lambda^t I_t\ell(a_t,\theta)=0 .
\]
\end{lemma}

\begin{proof}
Fix an optimal policy. As in Step~2 of Appendix~\ref{app:strict-proof},
let $W_t,V_t$ be the conditional expectations under $D$ of current loss
$I_t\ell(a_t,\vartheta)$ and remaining $\beta$-discounted loss, where
$\vartheta$ denotes the random continuation parameters under $D$.
When the predicted visit probability is close to $c$, sampling
bounds $V_t$ by a constant times $B=R^{2/3}$, as we show below.
To bound current losses on these histories, weight them by
$Z_t^2$, where $Z_t=B/(B+V_t)$. For $u=(B+V_{t+1})/(B+V_t)$,
the recursion $V_t=W_t+\beta\E_D[V_{t+1}\mid\mathcal F_t]$ and
the likelihood-ratio inequality in Step~4 of that appendix give
\[
 \E_P[\log u\mid\mathcal F_t]\le d_t+\log\E_D[u\mid\mathcal F_t]
 \le d_t+2/H-W_t/(B+V_t)
\]
for large $H$. Multiply $1-1/u\le\log u$ by $Z_t$. Since
$Z_t/u=Z_{t+1}$ and $0<Z_t\le1$, summing and using
\eqref{pos:eq:local-record} gives
\[
 \E_P\sum_{t=m}^{n-1}\frac{BW_t}{(B+V_t)^2}
 \le 1+2n/H+\E_P\sum_{t=m}^{n-1}d_t
 \le C[1+n/H+\log(1+cn)] .
\]

On $G_t=\{c/2\le\widehat c_t\le2c\}$, the sampling argument at the
start of Step~5 of Appendix~\ref{app:strict-proof} gives $V_t\le CB$.
Indeed, try each action on $\lceil B\rceil$ visits and then use the
one with the highest sample mean. Under $D$ this costs at most
$C(B+H\widehat c_t/\sqrt B)$ since potential samples are independent
of visit times. The posterior comparison in Step~2 bounds the optimal
policy's reference loss by $K_f^2$ times this cost, where
$K_f=\overline f/\underline f$. Thus each summand
on $G_t$ is at least a constant times $W_t/B$.
Average the bound over an independent $n$ with
$\Pr(n>t)=\lambda^t$. By concavity of the logarithm and $cL\ge R$,
\[
 \frac{1}{cL}\sum_{t\ge m}\lambda^t\E_P[\1_{G_t}W_t]
 \le \frac{CB}{cL}[1+L/H+\log(1+cL)]
 \le C R^{-1/3}[1+\log(1+R)].
\]
This tends to zero even when $L/H$ diverges.

Fix $\xi,\zeta>0$. Let $p_t$ be the conditional probability given
$\mathcal F_t$ of prescribing an action that loses at least $\xi$
at the truth. Such actions lose at least $\xi/2$ throughout a ball
of fixed radius about $\theta$, uniformly in the truth. With
$P$-probability at least $1-\zeta$, the reference posterior on
continuation parameters gives this ball mass at least $\kappa>0$
at all ages, uniformly over truths and policies. This follows from
Step~3(d) of Appendix~\ref{app:strict-proof} with the balls centered
at the true laws \citep[Lemma~A.3]{fudenberg2026patient}. Under $D$
a visit leaves this marginal unchanged. Hence on these histories
and $G_t$, $W_t\ge c\kappa\xi p_t/4$.

A visit under $P$ is independent of the prescribed action and has
probability $c$. Ages below $m$ have weight at most $m/L=O(R^{-1/2})$,
and thereafter $P(G_t^c)\le C/\sqrt R$ by
\eqref{pos:eq:local-reach-error}. The preceding bounds therefore
give $\limsup L^{-1}\sum_t\lambda^t\E_P p_t\le\zeta$ uniformly.
Since payoffs are bounded, letting $\xi$ and $\zeta$ tend to zero
proves the lemma.
\end{proof}

\begin{proof}[Proof of Lemma~\ref{pos:lem:independent}]
Use the separate policy from Lemma~\ref{pos:lem:separate}.
Since a visit is independent of the agent's history and plan,
the expression in Lemma~\ref{pos:lem:general} at
$(\beta,\lambda)=(\delta\gamma,\gamma)$ is precisely
$\mathcal R_h(\delta,\gamma;p,\sigma)$.
\end{proof}
\subsection{Construction of a Subgame-Perfect Equilibrium}

\begin{proof}[Proof of Theorem~\ref{pos:thm:independent}]
Take any balanced sequence of steady states with converging
outcomes and pass to a subsequence with limiting
profile $\sigma^*$ and active and inactive nodes as in
Section~\ref{pos:sec:selection}. As in the proof of
Theorem~\ref{pos:thm:selection}, complete play by backward induction
in each maximal inactive subtree. This preserves the limiting
outcome. It remains to check optimality at active nodes.

Suppose some action used with positive limiting probability at an
active node $h$ of player $i$ is strictly suboptimal after completion.
Approximate the chosen continuations in the maximal inactive subtrees
below $h$ by fixed completely mixed strategies, preserving a strict
gap. Player $i$ never moves there. In each environment $n$ change
only the opponents' strategies in these subtrees, keeping the agent's
policy and Nature's probabilities fixed.
The reach of $h$ is unchanged and the gap stays bounded away from
zero for large $n$. By Lemma~\ref{pos:lem:independent} the probability
that a random agent prescribes this action tends to zero under the
modified law.

Yet the divergence of the original law of the agent's age, history
and plan from the modified law is bounded. By the chain rule each
past visit to a modified subtree contributes at most a constant,
since paths have bounded length and the replacement strategies
are completely mixed. A randomly drawn agent's age exceeds $t$ with
probability $\gamma_n^{t+1}$. Thus for each such subtree with root $D$
the expected number of past visits is
$\gamma_n T_n c_D^n=O(T_n/H_n)=O(1)$ by
\eqref{eq:lifetime-count} and balance. Recording just the indicator
of prescribing the action cannot increase divergence. Its original
probability stays bounded away from zero, so its modified probability
cannot tend to zero. This contradiction proves optimality.

The resulting profile is subgame perfect. If
\eqref{pos:eq:selection} failed, compactness would give a convergent
subsequence of outcomes bounded away from $\mathcal O_{\SPE}$,
contrary to what we have just shown.
\end{proof}
\section{The Limits of the Entry Game}\label{app:entry-all}

\begin{proof}[Proof of Proposition~\ref{prop:entry}]
\emph{Selected Beliefs.} For $0<a<b<1$, let $f(x)=\kl(x\Vert a)$
and $g(x)=\kl(x\Vert b)$. We first show that
\begin{equation}\label{eq:entry-kl-ratio}
 \frac{\kl(x\Vert b)}{\kl(x\Vert a)}
 \quad\text{is strictly increasing on }[0,a).
\end{equation}
Indeed,
\[
 \frac{g(x)-f(x)}{a-x}
 =\frac{\kl(a\Vert b)}{a-x}+\log\frac{b(1-a)}{a(1-b)}
\]
is positive and strictly increasing. By strict convexity of $f$ and
$f(a)=0$, $f(x)/(a-x)$ is positive and strictly decreasing. Dividing
gives the claim. Taking $a=1/2$ and $b=3/4$ shows that
$w_h=g/(f+g)$ increases strictly from $\log4/(\log2+\log4)=2/3$
to one as $x$ increases from zero to $1/2$.

\emph{Possible Limits.} Fix any sequence $\delta_n,\gamma_n\to1$
and optimal policies. Write $F_n(x)$ for the probability of
accommodation in $R_n(Q_n(x))$. Whenever $x_n\to x<1/2$, both types
strictly lose from entry at the limit. Since Out pays zero for sure,
Corollary~\ref{cor:experiment-rates}(c) gives entry frequencies of
order $\eps_n\log H_n$ and an entrant share of $h$ converging to
$w_h(x)$. By Corollary~\ref{rx:best-response}, $F_n(x_n)\to0$ if
$w_h(x)<t$ and $F_n(x_n)\to1$ if $w_h(x)>t$.

Every limit of steady states is Nash by
Corollary~\ref{rx:nash-limit}. If both types stay out, the limiting
accommodation probability satisfies $x\le1/2$. At equality,
Corollary~\ref{cor:experiment-rates}(b,c) implies that the entry
frequency divided by $\eps_n\log H_n$ diverges for $h$ and stays
bounded for $\ell$. Almost all entrants would then be of type $h$,
so Corollary~\ref{rx:best-response} would imply $x=1$. Hence $x<1/2$.
The preceding best replies imply that $x=0$ requires $t\ge2/3$ and
$x>0$ requires $w_h(x)=t$. The latter equation has a unique solution
$x_t\in(0,1/2)$ when $t>2/3$ and none in this interval otherwise.

Suppose $t>1/2$ and entry has positive probability in the limit.
Type $\ell$ must enter with positive probability, since otherwise
entry reveals $h$, inducing accommodation and profitable entry by
$\ell$. Thus $x\ge3/4$ and $h$ enters for sure. If $\ell$ also
entered for sure, the receiver would fight since $1/2<t$. Hence
$\ell$ mixes, so $x=3/4$. Receiver indifference then gives
$1/(1+q_\ell(\mathrm{In}))=t$, or $q_\ell(\mathrm{In})=(1-t)/t$.

\emph{Constructing the Steady States.} By Lemma~\ref{mod:response}, $F_n$ is continuous,
and each fixed point gives a steady state. For $t>1/2$ choose
$1/2<c<3/4<d<1$. By Lemma~\ref{rx:uniform-nash}, only $h$ enters
in the limit at $c$, and both types enter for sure in the limit at $d$.
Thus $F_n(c)\to1$ and $F_n(d)\to0$ by
Corollary~\ref{rx:best-response}. For $t>2/3$ also choose
$0<z<x_t<m<1/2$. Then $F_n(z)\to0$ and $F_n(m)\to1$.

Since $F_n(0)\ge0$, the intermediate value theorem applied to
$F_n(x)-x$ gives a fixed point in $[c,d]$ and, when $t>2/3$, one
in each of $[0,z]$ and $[z,m]$ for all large $n$. Each interval
contains the accommodation probability of just one possible limiting
profile. By compactness, the corresponding steady states converge to
that profile.
\end{proof}

\section{An Outcome That Is Stable for Fixed Perturbations Only}
\label{app:km}

\begin{proof}[Proof of Proposition~\ref{prop:km}]
Let $p_B,p_D$ be the probabilities of $B,D$ after $s$ and let $\mu$
be the posterior probability of $\theta_1$. The two types earn
$1-8p_B-2p_D$ and $1-2p_B-8p_D$ from $s$. The receiver's payoffs
from $A,\dots,E$ are $5-15\mu$, $2-5\mu$, $0$, $5\mu-3$ and
$15\mu-10$, giving the best replies stated in the text.

\emph{Stability.} Let $K_0$ consist of the two pooling equilibria
with responses $\tfrac12 B+\tfrac12 C$ and $\tfrac12 C+\tfrac12 D$
after $s$. Fix small lower bounds on pure-strategy probabilities.
Let $e_i$ be the probability with which these bounds force type
$\theta_i$ to send $s$. If $e_1+e_2>0$, put $\mu_0=e_1/(e_1+e_2)$.

If $\mu_0>0.4$, raise type $\theta_2$'s probability of $s$ from $e_2$
to $1.5e_1$, keeping type $\theta_1$'s at $e_1$. The posterior is
now $0.4$, where $B$ and $C$ are optimal. Divide the receiver's free
probability between them so that $2p_B+8p_D=1$. As $p_D$ is at
its lower bound, $p_B$ is close to $1/2$. Thus $\theta_2$ is
indifferent and $\theta_1$ strictly prefers $r$. If $\mu_0<0.6$,
raise type $\theta_1$'s probability to $1.5e_2$, keeping type
$\theta_2$'s at $e_2$. At the resulting posterior $0.6$, divide the
free probability between $C$ and $D$ so that $8p_B+2p_D=1$. Now
$\theta_1$ is indifferent and $\theta_2$ strictly prefers $r$.

These cases cover every $\mu_0$. In each case put the extra sender
probability on the plan sending $s$ only for the indifferent type
and the remaining free probability on pooling. If $e_1=e_2=0$,
pooling with either adjusted receiver mixture is an equilibrium.
The resulting equilibria approach $K_0$ as the bounds vanish.

Neither singleton is robust. Take vanishing bounds with $\mu_0\to1$.
Near the $C,D$ mixture, $\theta_2$ strictly prefers $r$, so the
actual share of $\theta_1$ after $s$ is at least $\mu_0$. Yet for
the receiver to put positive free probability on both $C$ and $D$
requires $\mu=0.6$. Similarly, $\mu_0\to0$ excludes the $B,C$
mixture. Hence $K_0$ itself is minimal and therefore stable in the
sense of \citet{Kohlberg1986}.

\emph{Learning.} Suppose that along some sequence $(\delta_n,\gamma_n)\to(1,1)$,
steady-state outcomes converge to pooling on $r$. Pass to a convergent
subsequence of profiles.
By Corollary~\ref{rx:nash-limit}, the limiting response satisfies
\begin{equation}\label{eq:km-deter}
 8p_B+2p_D\ge1,\qquad 2p_B+8p_D\ge1.
\end{equation}
Each type can gain from $s$ against some response, and $r$ pays
zero for sure. Thus Corollary~\ref{cor:experiment-rates}(b,c)
implies that each type's frequency of $s$ divided by $\eps_n$
diverges. Pass to a subsequence along which the share of $\theta_1$
after $s$ converges to $\mu$. By Corollary~\ref{rx:best-response},
the limiting response is supported on best replies to $\mu$, hence
on one action or two adjacent actions. By \eqref{eq:km-deter} the
support contains exactly one of $B,D$. By symmetry take $B$. Then
$0.3\le\mu\le0.4$ and $x=1-p_B\le1/2$.

Grouping all actions other than $B$ gives
$I_1=\kl(x\Vert7/8)$ and $I_2=\kl(x\Vert1/2)$.
Indeed, a break-even response puts at most $1/8$ on $B$ for
$\theta_1$ and at most $1/2$ for $\theta_2$. These bounds are
achieved by putting the remaining mass on the other observed
action, which pays both types one, or on $C$ if $B$ is pure.

By Corollary~\ref{cor:experiment-rates}(b,c),
$\mu=I_2/(I_1+I_2)$, including at $x=1/2$, where only
$\theta_2$ is indifferent and her expected number of trials over
her lifetime grows faster than $\log H_n$. For $x<1/2$, \eqref{eq:entry-kl-ratio} gives
$I_1/I_2\ge\log8/\log2=3$. Thus throughout $[0,1/2]$ we have
$\mu\le1/4$, contradicting $\mu\ge0.3$.

\emph{Nearby Payoffs.} Small payoff changes preserve the order of
the five best replies. The two interior cutoffs near $0.4$ and $0.6$
remain ordered, so the two adjustments still cover every forced
share. At a cutoff $u$ near $0.4$ the target frequency for
$\theta_2$ is $e_1(1-u)/u$, and at a cutoff $v$ near $0.6$ the
target for $\theta_1$ is $e_2v/(1-v)$. Both indifference mixtures
remain interior on their respective edges, and the other type still
strictly prefers $r$. The same minimality argument applies.

Consider a sequence of games converging to this one. Suppose pooling on
$r$ is a joint limit in each game. Pass to a subsequence along which the
limiting responses and conditional type shares converge. On the $B$ side the limit has $p_B\ge1/2$ and $I_1>0$.
In each nearby game the share is still $I_2/(I_1+I_2)$, including
zero when $\theta_2$ is indifferent. The information numbers are
continuous in the response, payoffs and outside option by the
strictly feasible mixture argument in the proof of
Lemma~\ref{sa:information} (Online Appendix~\ref{app:proof-information}).
Thus the limiting share is at most $1/4$, outside $[0.3,0.4]$.
On the $D$ side it is at least $3/4$, outside $[0.6,0.7]$.
\end{proof}

\section{Off-Path Responses and Genericity}\label{app:supportC}
We use the notation of Sections~\ref{sec:ckm-information} and~\ref{gen:sec:genericity}.

\begin{proof}[Proof of Proposition~\ref{prop:ckm-extended-information}]
Choose a signal $r_\theta$ that type $\theta$ uses with positive
probability. The pure plan $f^0(\theta)=r_\theta$ serves solely to
construct the perturbation. For each $s\notin U$ let $f^{\theta s}$
agree with $f^0$ except that it prescribes $s$ at $\theta$.

For $d>0$ and $\theta\in J_s$, set
\begin{equation}\label{eq:illustrative-tremble}
 b^d_{\theta s}(x)
 =\frac{d}{I_{\theta s}(p_s(x);v_\theta)+\sqrt d}.
\end{equation}
For $\theta\notin J_s$, let $b^d_{\theta s}(x)=0$.
Define $\kappa^d(x)$ by distributing a total required mass $d^2$
uniformly over each player's pure plans. Require an additional $b^d_{\theta s}(x)$ on
each $f^{\theta s}$. These bounds are continuous by
Lemma~\ref{sa:information} and vanish uniformly since
$b^d_{\theta s}\le\sqrt d$, so they are feasible for small $d$.

Apply continuous KM robustness to neighborhoods shrinking to $K$ and
choose $d_n\downarrow0$ sufficiently fast. We obtain
$x^n\in\BR(\kappa^{d_n}(x^n),x^n)$ with distance to $K$ tending to zero.
Pass to a subsequence along which $x^n\to x^*\in K$. Denote the induced
behavior by $(q^n,p^n)$. Since the perturbation puts positive mass on
every pure plan, every signal occurs. Take a further subsequence along
which the conditional type distributions
$\eta_s^n(\theta)=\lambda_\theta q_\theta^n(s)/\sum_\vartheta\lambda_\vartheta q_\vartheta^n(s)$
converge to beliefs $\eta_s$ at all unused signals.

After assigning the required minimum probabilities, each player puts
the remaining mass on unconstrained best replies. Every best receiver
plan prescribes an optimal action at each signal, since the signal has
positive probability and the receiver can change his action there alone.
The receiver's required mass $d_n^2$ tends to zero. Thus
$\supp p_s^*\subseteq\BR_2(\eta_s,s)$.

Fix an unused $s$ with $J_s\ne\varnothing$.
The uniform part prescribes $s$ at $\theta$ on a fraction $1/|S|$
of plans. Only $f^{\theta s}$ adds to that minimum. Hence
\begin{equation}\label{eq:ckm-forced-marginal}
 q_\theta^n(s)\ge d_n^2/|S|+b_{\theta s}^{d_n}(x^n).
\end{equation}
For $\theta\notin Z_s$ this is eventually an equality, since
$r_\theta$ strictly beats $s$ at the limit.

If $Z_s=\varnothing$, it follows that $q_\theta^n(s)/d_n$ tends to
$1/I_{\theta s}(p_s^*)$ for $\theta\in J_s$ and to zero otherwise.
Bayes' rule gives the first case in \eqref{eq:ckm-strict-weights}.
If $Z_s\ne\varnothing$, \eqref{eq:ckm-no-maximal-equality} implies
$Z_s\subseteq J_s$. For $\theta\in Z_s$,
$\frac{q_\theta^n(s)}{d_n}\ge
\frac1{I_{\theta s}(p_s^n)+\sqrt{d_n}}\longrightarrow\infty$.
For every other type this ratio remains bounded, since
\eqref{eq:ckm-forced-marginal} holds with equality for large $n$. Thus the limiting belief assigns probability one to $Z_s$.
\end{proof}

\begin{proof}[Proof of Lemma~\ref{gen:lem:parameters}]
If nonempty, $F^{-1}(0)$ is a $C^1$ manifold of dimension $n+d-m\le d$.
The differential of the projection $(x,u)\mapsto u$ on this manifold is
onto if and only if for each increment $h$ there is a $k$ with
$D_xF\,k+D_uF\,h=0$. As $DF$ is onto, this is equivalent to $D_xF$
being onto. If the manifold has dimension $d$, the $C^1$ case
of Sard's theorem \citep{Sard1942} implies that the projection's critical
values form a null set. In lower dimensions its whole image is null by
local Lipschitz continuity. In both cases a countable atlas suffices.
An onto linear map from $\mathbb R^n$ to $\mathbb R^m$ is invertible if $m=n$
and cannot exist if $m>n$.
\end{proof}

\begin{proof}[Proof of Lemma~\ref{gen:lem:onpath}]
For a sender equation, add the same constant to $u_1(\theta,s,a)$
for every $a\in A_s$. Since $s\ne r_\theta$, this changes only the
chosen equation and changes it by that constant. For a receiver
equation add a constant to $u_2(\theta,s,a)$ for every $\theta$.
This changes only that equation, by the constant times the signal's
positive probability. Thus the derivative in payoffs is onto.
Lemma~\ref{gen:lem:parameters} gives nonsingularity at every solution
for almost every payoff array. For fixed payoffs, the system is
affine in the free probabilities, so a nonsingular solution is unique.

Append one of the excluded ties as an additional equation. The same
payoff changes, now for the omitted choice, vary this equation without
affecting any of the others. For the equality in part~3, vary the single
payoff $u_1(\theta,s,a)$ at the unused signal. In either case we have
one more equation than variables and the payoff derivative remains onto.
Lemma~\ref{gen:lem:parameters} rules out a solution for almost every
payoff array. There are finitely many supports and possible ties.
Each Nash equilibrium solves the equations for its supports, and its
on-path behavior determines its outcome.
\end{proof}

\begin{proof}[Proof of Lemma~\ref{gen:lem:zero-gap}]
Fix supports $B$ of $p_s$ and $\Theta_0$ of $\eta_s$, of sizes $m$ and
$k$. There are $(m-1)+(k-1)$ new probability coordinates. In addition
to $F_{\rm on}=0$, impose the $k$ sender equalities and the $m-1$
receiver indifferences
$\sum_{\theta\in\Theta_0}\eta_s(\theta)[u_2(\theta,s,a)-u_2(\theta,s,a^0)]=0$
for $a\in B\setminus\{a^0\}$, with $a^0\in B$ fixed.
This gives one more equation than variables. For each
$\theta\in\Theta_0$, shift all of that type's payoffs at $s$ by a
common amount. For each
$a\in B\setminus\{a^0\}$, shift the receiver's payoff to $a$ at $s$
by the same amount across types. These shifts independently vary the
new equations, leaving $F_{\rm on}$ unchanged. Together with the
variations used in Lemma~\ref{gen:lem:onpath}, they make the payoff
derivative onto. Apply Lemma~\ref{gen:lem:parameters} and take the
finite union of exceptional sets over all supports and signals.
\end{proof}

\begin{proof}[Proof of Lemma~\ref{gen:lem:KL-C1}]
For $p\in\ri\Delta(B)$ write
\[
 L(p)=\max_{q\in\mathcal Q}\sum_{a\in B}p_a\log q_a,\qquad
 I(p,v)=\sum_{a\in B}p_a\log p_a-L(p).
\]
A strictly feasible full-support law exists since $v<M$. The
maximum is finite and attained by upper semicontinuity on the
compact feasible set. Every maximizer has positive coordinates
on $B$, and strict concavity in those coordinates implies
that all maximizers agree on $B$. Write $q_B(p)$ for this common
vector.

The strict feasibility argument in the proof of
Lemma~\ref{sa:information} also gives continuity of $I$ in $(p,u,v)$
on this domain, since strict feasibility persists as payoffs vary.
By compactness and lower semicontinuity of divergence, any limit
of minimizers is therefore optimal at the limiting parameters.
Uniqueness on $B$ gives joint continuity of $q_B(p)$.

Holding $u,v$ fixed, compare the maximizers at $p$ and $p+h$ on the
same face. Optimality at the two points gives
\[
 h\cdot\log q_B(p)\le L(p+h)-L(p)\le h\cdot\log q_B(p+h),
\]
where the logarithm is taken coordinate by coordinate on $B$.
Hence the derivative of $L$ along the face is
$h\mapsto h\cdot\log q_B(p)$. It follows that $I$ and its derivative
in the free coordinates of $p$ are continuous in $(p,u,v)$ on this
domain.
\end{proof}

\begin{proof}[Proof of Lemma~\ref{gen:lem:KL-generic}]
Fix supports and an unused signal $s$. For each $a\ne a_s^0$ at
$s$, use the receiver's payoff against one fixed type and the
differences from that payoff against all other types as coordinates.
Varying the first coordinate by $g_a$ shifts the payoff to $a$ by
$g_a$ across types. These shifts affect
neither $F_{\rm on}$ nor the sender's payoffs. By
Lemma~\ref{gen:lem:onpath} we need only consider a unique regular
on-path solution with $M_{\theta s}\ne v_\theta$ for all types
and $J_s\ne\varnothing$. The solution and $w_s(\cdot\,;v)$ are
then fixed along the family.

Since the weights sum to one, the shifted indifferences are
$g_a=-G_{sa}(p_s;v)$ for $a\in B_s\setminus\{a_s^0\}$, with $G_s$
evaluated before the shifts. On the open part of the face where
all types strictly lose, this is a $C^1$ map between spaces of
equal dimension by Lemma~\ref{gen:lem:KL-C1}. Sard's theorem
therefore excludes singular solutions for almost every shift.
Adding a tie with an outside action adds its own shift coordinate,
so the augmented map has lower-dimensional domain and null image.

For fixed $J_s$ the exceptional equations (including singularity
or an extra tie) define relatively closed sets in the open domain
of strict comparisons and interior support probabilities, by the
joint continuity just proved. Their projections onto payoffs are
measurable since each set is a countable union of compact sets.
Fubini's theorem in the shift and remaining payoff coordinates
and a finite union over the choices above give the result.
\end{proof}

\section{Equilibrium Components with Nonzero Index}\label{app:index}

We give a condition under which, at every joint rate, one can choose
steady states approaching a given component of Nash equilibria. The result does not require generic payoffs.

\begin{proposition}\label{prop:index}
Suppose Assumption~\ref{ass:priors} holds, and let $C$ be a component
of Nash equilibria with nonzero index. Along every sequence
$\delta_n,\gamma_n\to1$ there are steady states whose distance from
$C$ tends to zero. If all equilibria in $C$ induce the same outcome, the outcomes of these
steady states converge to it.
\end{proposition}

The proof deforms a map whose fixed points are the Nash equilibria
into the aggregate response map $(q,p)\mapsto(Q_n(p),R_n(q))$.
At every joint rate, limits of aggregate responses are best replies
to the limiting strategies. This prevents fixed points from crossing
the boundary of an isolating neighborhood of the component during
the deformation.

We work with behavioral strategies. Write $x=(q,p)$ for a profile,
and let $i$ range over the sender's types and the receiver's signals,
with $\Delta_\theta=\Delta(S)$ and $\Delta_s=\Delta(A_s)$. Define the
payoff vectors
\begin{equation*}
 h_\theta(x)=\bigl(\mu_{\theta r}(p_r)\bigr)_{r\in S},\qquad
 h_s(x)=\Bigl(\sum_\theta\lambda_\theta q_\theta(s)u_2(\theta,s,a)
        \Bigr)_{a\in A_s}.
\end{equation*}
The receiver's payoffs after $s$ are multiplied by the probability of
$s$, so $h_s$ vanishes when no type sends $s$. Let
$N_i(x)=\operatorname{proj}_{\Delta_i}\bigl(x_i+h_i(x)\bigr)$.
Here the projection is onto the full simplex of choices at $i$.

Let $X=\prod_i\Delta_i$ be the set of profiles and $E$ its affine
hull. Since $X$ is compact and convex, the map $\varrho$ that takes
each point of $E$ to the nearest point of $X$ is continuous. For a
continuous $\Phi\colon X\to X$, the fixed points of $\Phi\circ\varrho$
in $E$ are the fixed points of $\Phi$. If $W\subset E$ is bounded and
open and $\Phi$ has no fixed point on $\partial W$, write
$\operatorname{ind}(\Phi,W)$ for the Brouwer degree at zero of
$\operatorname{id}-\Phi\circ\varrho$ on $W$
\citep[Chapter~1]{Deimling1985}. If
$\operatorname{ind}(\Phi,W)\ne0$, then $\Phi$ has a fixed point in
$W$. The index is unchanged along a continuous deformation of $\Phi$
through maps from $X$ to $X$ that have no fixed point on
$\partial W$. It equals one when $W$ is a ball containing $X$, since
$\Phi\circ\varrho$ can then be deformed to a constant map.

By the characterization of projections, $N_i(x)=x_i$ if and only
if $h_i(x)\cdot(y_i-x_i)\le0$ for all $y_i\in\Delta_i$. For a type
$\theta$ this says that $q_\theta$ is optimal against $p$. For a
signal $s$ with $r_q(s)>0$ it says that $p_s$ is optimal against the
posterior after $s$, and for a signal with $r_q(s)=0$ it says nothing.
The fixed points of $N$ are therefore the Nash equilibria. They form
finitely many connected components, because the set of Nash
equilibria is defined by polynomial inequalities. The index of a
component $C$ is $\operatorname{ind}(N,W)$ for a bounded open
$W\supset C$ whose closure contains no other equilibrium. By
additivity of the degree, the indices of the components sum to one.
\citet{Ritzberger1994}, \citet{DemichelisRitzberger2003}, and
\citet{GovindanWilson2005} relate the index of a component of
equilibria to its robustness and to stability.

For example, consider the entry game of Section~\ref{sec:entry} with
$1/2<t<1$. Its Nash equilibria form two components. In one, both
types stay out. The other is the equilibrium in which type $h$
enters, type $\ell$ enters with probability $y=(1-t)/t$, and the
receiver accommodates with probability $x=3/4$. Write $r$ for
type $h$'s entry probability. Near this equilibrium, type $h$
strictly prefers entry, so the $r$ coordinate of $N\circ\varrho$
equals one. Let $\hat r$ denote her entry probability after projection
by $\varrho$. In the receiver's payoff vector continuously replace
$\hat r$ by $(1-\alpha)\hat r+\alpha$, $0\le\alpha\le1$. This
leaves all local fixed points unchanged, since each already has
$r=\hat r=1$. At $\alpha=1$ the residual has first coordinate $r-1$.
The projections for $y$ and $x$ are locally interior, so the
remaining coordinates are
\[
 (y,x)\longmapsto
 \bigl(-\tfrac12(4x-3),\ -\tfrac14(1-t-ty)\bigr).
\]
The derivative of this two-dimensional map has determinant $t/2>0$.
Thus the isolated equilibrium has index $+1$, and the pooling
component has index zero. At every joint rate, one can choose steady states whose outcomes
converge to the outcome in which $\ell$ mixes
(Proposition~\ref{prop:index}).
For pooling, the belief formula determines the cutoff $t=2/3$
in Proposition~\ref{prop:entry}\ref{entry:two-pooling}--\ref{entry:no-pooling}.

\begin{proof}[Proof of Proposition~\ref{prop:index}]
Fix optimal policies for each $n$ and let
$\Phi_n(q,p)=(Q_n(p),R_n(q))$. By Lemma~\ref{mod:response},
$\Phi_n$ is continuous, and its fixed points are the steady
states for these policies. Fix a bounded open $W\supset C$
whose closure contains no other equilibrium.

Suppose that for infinitely many $n$ some convex combination
of $N$ and $\Phi_n$ has a fixed point on $\partial W$.
Pass to a subsequence with
\[
 x_n=(1-t_n)N(x_n)+t_n\Phi_n(x_n),\qquad
 x_n\to x\in X\cap\partial W,\quad t_n\to t,\quad
 \Phi_n(x_n)\to b.
\]
By Lemma~\ref{rx:uniform-nash} and
Corollary~\ref{rx:best-response}, $b$ is a best reply to $x$,
since the receiver's payoff vector vanishes at every unused
signal. Thus $h(x)\cdot(b-x)\ge0$. Taking the inner product
of the limiting equation with $h(x)$ and using the projection
inequality gives
\[
 0=(1-t)h(x)\cdot(N(x)-x)+t h(x)\cdot(b-x)
 \ge (1-t)\|N(x)-x\|^2.
\]
If $t<1$, then $N(x)=x$. If $t=1$, then $x=b$ is a best
reply to itself. In either case $x$ is a Nash equilibrium,
contradicting the choice of $W$.

Hence $\operatorname{ind}(\Phi_n,W)=\operatorname{ind}(N,W)\ne0$
for all large $n$, so $\Phi_n$ has a fixed point in $W$.
Since $W$ can be taken inside any neighborhood of $C$, we can
choose steady states whose distance from $C$ tends to zero.
If all equilibria in $C$ induce the same outcome, continuity
of the outcome map gives the last assertion.
\end{proof}

\section{Proof of Proposition~\ref{rep:thm:counterexample}}\label{app:repeated}

Fix player~2's play at $h$ and Bad. We first rule out Safe near
retirement. After a long string of Bads, an entrant who chooses
Safe today will probably have to incur a second loss before she can
learn anything about the return to probing. We then work backward
by comparing probing today with postponing the next Probe.

Write $\beta=\delta\gamma$, $H=(1-\beta)^{-1}$, and $\kappa=1/100$.
Let $x$ be the probability of $g$ after In and $p$ the probability of
Good after Probe. The Safe and Probe plans both specify In and differ
only in the action after $h$. We count a Probe only when player~1
chooses the Probe plan and meets $h$. The plans have expected payoffs
\[
 A(x)=\kappa x-8(1-x),\qquad B(x,p)=\kappa x+(1-x)r(p),
 \qquad r(p)=10p-9.
\]
Out pays zero and leaves beliefs unchanged, so we select a policy
that prescribes permanent retirement whenever the optimal value is zero.

After $m$ entries that all led to $h$ and Bad, the posteriors on
$x$ and $p$ are independent and both equal to $\mu_m=\Beta(1,m+1)$.
Write $V_m$ for the optimal discounted value at these beliefs and
$V_m^S$ for the value of choosing the Safe plan now and continuing
optimally. Our goal is to show that $S_m=V_m-V_m^S>0$ for every $m$.
With $j=m+2$, define the benchmark
\[
 U_m=H\E_{\mu_m}[r(p)_+]=H\,10^{-(m+1)}/j.
\]

We first show that $S_m\ge1/2$ whenever $U_m\le15$ and $H$ is large.
Suppose player~1 learns both $x$ and $p$ for free. Her best
payoff per match is $F=\max\{0,A,B\}$. As $m\to\infty$,
\begin{equation}\label{rep:eq:full}
 H\E F=(1/0.99+o(1))U_m,\qquad H\E[xF]=o(U_m).
\end{equation}
Indeed, for $x\le x_0=8/(8+\kappa)$ we have $A\le0$, so $F=B_+$.
Integrating first over $p$ gives
\[
 \frac{H\E[F\1_{\{x\le x_0\}}]}{U_m}
  =(m+1)\int_0^{x_0}\frac{(1-0.99x)^{m+2}}{1-x}\,dx
  \ \longrightarrow\ \int_0^\infty e^{-0.99t}\,dt .
\]
To see the limit, substitute $t=(m+1)x$ and dominate the integrand
by $e^{-0.99t}/(1-x_0)$. An extra factor $x$ makes the limit zero.
The omitted tail is negligible since $F\le1$ and $1-x_0<1/10$.

When $U_m\le15$, $m$ tends to infinity uniformly as $H$ grows.
The Safe plan pays $-8+o(1)$ today. The contribution of the $g$
branch to continuation payoffs is at most $H\E[xF]=o(1)$. After
$h$, player~1 either retires or enters again. On this second entry
even the better of the two plans pays only $-8+o(1)$ in expectation.
Giving her full information thereafter is worth at most
$H\E[F\mid h]\le H\E F/(1-\E x)$. Thus \eqref{rep:eq:full} gives
\[
 V_m^S\le -8+\max\{0,-8+15/0.99\}+o(1)<-1/2.
\]
Since $V_m\ge0$, this proves the bound on $S_m$. If $U_m\le1$,
even full information after a single entry cannot cover its expected
cost, so $V_m=0$.

For $U_m>15$ and $p\sim\mu_m$, entry has positive value for
\emph{every} independent belief about $x$ when $H$ is large.
We need this uniformity because player~1 may learn about $x$
before her next Probe without learning anything about $p$.

Use the Probe plan and retire at the first Bad among the first four
Probes. After four Goods, take $n=j^3$ more Probes. If $K$ of these
yield Good, the posterior mean payoff from probing after $h$ is
$\widehat r=10(5+K)/(j+4+n)-9$.
Continue with the Probe plan forever if $\widehat r>0$ and retire
otherwise.

Draw the potential test outcomes in advance. Let $A_4$ be the event
that the first four are Good and set $\widehat r=0$ off $A_4$.
This event is rare under $\mu_m$ for large $j$, but has probability
$p^4\ge(0.9)^4$ whenever $r(p)>0$. Let $N$ be the number of Probes
the test calls for, whether or not all are reached.
Condition on the potential test outcomes and the independent sequence of $g$ and
$h$ responses. On $A_4$ with $\widehat r>0$, each post-test Probe
has expected payoff $\widehat r$. Each $g$ pays $\kappa$ and each
test Probe costs at most nine. Thus the policy earns at least
\[
 H\E[\1_{A_4}\min\{\kappa,(\widehat r)_+\}]
 -9\E N-\kappa(4+n)\Prb(A_4).
\]
The last term deducts the surplus credited to test Probes in the
first term. This bound allows any number of $g$'s between Probes.
For each fixed $j\ge2$ the coefficient of $H$ is
positive since all Goods give $\widehat r>0$ ($j^3+14>9j$).

As $j\to\infty$, $\E p^i=O(j^{-i})$ for fixed $i$, so
$\E N=1+\E p+\E p^2+\E p^3+n\E p^4=1+o(1)$ and
$(4+n)\Prb(A_4)=o(1)$. Given $A_4$ and $p$, $K$ is binomial
with parameters $n,p$. Thus $\E[\widehat r\mid A_4,p]\ge r(p)-e_j$
with $e_j=10(j-1)/(j+4+n)=O(j^{-2})$. Jensen's inequality gives
\[
 \E[\1_{A_4}(\widehat r)_+]\ge
 \E[p^4(r(p)-e_j)_+]\ge (0.9)^4\E[(r(p)-e_j)_+].
\]
Jensen's inequality conditional on the test outcomes also gives
$\E[\1_{A_4}(\widehat r-\kappa)_+]\le\E[(r(p)-\kappa)_+]$.
For $0\le e\le1$, integration gives
$\E[(r(p)-e)_+]=(1-e)^j\E[r(p)_+]$.
Since $(1-e_j)^j\to1$ and $(1-\kappa)^j\to0$, the policy earns
at least $[(0.9)^4-o(1)]U_m-9-o(1)>0$ for large $j$, as
$15(0.9)^4>9$. The fixed-$j$ argument covers the remaining cases.

For $U_m>15$ we relate the loss from choosing the Safe plan
after $m$ Bads to the loss after $m+1$ Bads. Suppose player~1
chooses the Safe plan today, date zero, and observes $h$. Her
posteriors on $x$ and $p$ are then $\mu_{m+1}$ and $\mu_m$.
Fix a deterministic optimal continuation and let $\tau\ge1$ be the date at which
it first prescribes the Probe plan and meets $h$. Set $\tau=\infty$
if this never happens and $\beta^\infty=0$. Until this first Probe,
the belief about $p$ stays fixed. The entry test above therefore
guarantees that the continuation prescribes entry in every intervening
match.

Now consider probing today after $h$. Relative to Safe, the expected
current cost is
\[
 z_m=-8-\E_{\mu_m}r(p)=1-\frac{10}{m+2}.
\]

Player~1 can save today's outcome and use it in place of the outcome
she would have observed at $\tau$. To do so, she follows the original
continuation but substitutes the Safe plan whenever it calls for the
Probe plan, up to and including $\tau$. Before $\tau$, any such
substitution is immaterial since the response in that match is $g$. At $\tau$,
player~1 plays Safe after $h$ and records the saved outcome as the
result of the prescribed Probe. From then on she follows the original
continuation using this record. In particular, $\tau$
depends only on the sequence of entry responses,
so it is independent of the saved outcome. Moving the Probe forward
costs $z_m$ today and saves $\beta^\tau z_m$ in expectation conditional
on $\tau$.

The advantage of probing today is that player~1 can use the outcome
immediately. After a Bad her posteriors are both $\mu_{m+1}$. The
policy just described commits her to the Safe plan in the next
match, so its continuation value is at most $V_{m+1}^S$. She gains
at least $S_{m+1}$ by reoptimizing after a Bad and loses nothing
by reoptimizing after a Good.
The two plans coincide after $g$ today. Both the probability of $h$
and the conditional probability of Bad are $(m+1)/(m+2)$. Weighting
the discounted gain by these probabilities and bounding the cost by
$(z_m)_+(1-\E\beta^\tau)$ gives
\begin{equation}\label{rep:eq:back}
 S_m\ge\beta\left(\frac{m+1}{m+2}\right)^2 S_{m+1}
             -(z_m)_+(1-\E\beta^{\tau}).
\end{equation}

Write $L=\log H$ and $\lambda=\log 10$. To bound the cost in
\eqref{rep:eq:back}, we show that $1-\E\beta^\tau=o(L^{-3})$
uniformly over $m$ with $U_m>15$.

The sampling argument at the start of Step~5 of
Appendix~\ref{app:strict-proof} bounds the continuation's expected
discounted loss relative to knowing $x,p$ by $O(H^{2/3})$.
Indeed, try each entry plan $\lceil H^{2/3}\rceil$ times and
then choose the best sample mean, including Out at zero. Bounded
payoffs give expected error $O(H^{-1/3})$ per subsequent match.

Before the first Probe the posterior on $p$ remains $\mu_m$.
Conditional on $x$ and the history, a Safe plan therefore costs
at least $(1-x)\omega_m$ in expected loss, where
\[
 \omega_m=\E_{\mu_m}[(10p-1)_+]=\frac{10(0.9)^{m+2}}{m+2},
\]
since $F-A\ge(B-A)_+$. Each Probe plan ends the wait with
probability $1-x$, so the expected discounted number of these
plans through $\tau$, weighted by $1-x$, is at most one.
Since the agent always enters through $\tau$, for $W=1-\beta^\tau$
we obtain
\[
 H\E[(1-x)W]\le 1+O(H^{2/3})/\omega_m .
\]
Since $U_m>15$, $m<L/\lambda$ and
$\omega_m^{-1}=O(LH^\alpha)$ with
$\alpha=\log(10/9)/\lambda<1/3$. Under $\mu_{m+1}$,
$\E(1-x)^{-1}=(m+2)/(m+1)\le2$. Cauchy--Schwarz and $W\le1$
give $(\E W)^2\le2\E[(1-x)W]$, proving the delay bound.

\emph{Working Back from Retirement.}
Let $M$ be the first $m$ with $U_m\le15$. Then $M=O(L)$ and
$S_m\ge1/2$ for all $m\ge M$. Iterating \eqref{rep:eq:back} for $m<M$
and using $(z_m)_+\le1$ gives
\[
 S_m\ge\beta^{M-m}\left(\frac{m+1}{M+1}\right)^2\frac12
                   - M\,o(L^{-3})>0
\]
for large $H$, since $\beta^M\to1$ and the first term is bounded
below by a positive constant times $L^{-2}$.

Let $N_H$ be the first $m$ with $V_m=0$. The test above implies
$N_H\ge M$, and $V_m=0$ once $U_m\le1$ for large $H$.
Thus $U_{N_H}\le15$ and $U_{N_H-1}>1$.
Since $U_{m+1}/U_m=(m+2)/(10(m+3))$ is bounded away from zero,
so is $U_{N_H}$. Hence
\[
 \log U_{N_H}=L-\lambda(N_H+1)-\log(N_H+2)=O(1).
\]
Thus $N_H\sim L/\lambda$. Substituting $\log(N_H+2)=\log L+O(1)$
back into this equality gives
\[
 N_H=\frac{\log H-\log\log H}{\log 10}+O(1).
\]
For $m<N_H$, Out gives $\beta V_m<V_m$ and Safe is strictly
suboptimal. Thus player~1 enters and probes until age $N_H$,
when she retires if she survives that long.

\emph{The Steady State.}
Player~2 strictly prefers Bad at his last move. Given his independent
uniform priors on $c$ and $q$, after $k$ entries each followed by
$h$ and Probe his posterior on $q$ is $\Beta(k+1,1)$. Conditional on
entry, $h$ followed by Bad pays $\E[q-(1-q)/10]\ge1/2-1/20>0$,
whereas $g$ pays zero. Both plans give the same information about
$c$. Choosing $h$ also reveals player~1's second action, which
player~2 can ignore. Since entry has positive subjective probability,
$h$ and Bad are strictly optimal. Specify optimal play at unreached
histories for both players.

All entrants probe, and only agents of ages $0$ through $N_H-1$
enter. Their population share is
$c=(1-\gamma)\sum_{t=0}^{N_H-1}\gamma^t=1-\gamma^{N_H}$.
Thus the policies reproduce $(x,p,q,c)=(0,0,1,1-\gamma^{N_H})$.
Since $1-\gamma\le1-\delta\gamma=1/H$, we have $c\le N_H/H\to0$
at every joint rate.\hfill$\square$

\section{Proofs for Section~\ref{sec:rates}}\label{app:rates}

We use the indices and crossing times of Appendix~\ref{app:experiments}.
Write $H=(1-\delta\gamma)^{-1}$ and $T=(1-\gamma)^{-1}$, suppressing
sequence subscripts where convenient. Constants in the bounds below
are independent of the choice among optimal policies.

\begin{proof}[Proof of Proposition~\ref{prop:rate-signaling}]
Write $x$ for the probability of $U$ after $s$ and $q_i$ for
type $\theta_i$'s stationary probability of sending $s$.
Whenever the response to $r$ tends to the equal mixture, its
mean payoff to $\theta_1$ tends to one. She sends $s$ only if
the index of $r$ falls to $1/2$ or below. Thus $q_1\le CH^{-1-\rho}$
for some $\rho>0$ by Lemma~\ref{sa:false}.

\emph{Part~(a).}
Suppose steady-state outcomes converge to the stated pooling outcome.
Pass to a subsequence on which $x$ converges. Its limit is at most
$1/3$ by Corollary~\ref{rx:nash-limit}. Since $r$ pays $\theta_2$
one for sure, Corollary~\ref{cor:experiment-rates}(b,c) gives
$\liminf Tq_2/\log H>0$, even when $x\to1/3$. Under
\eqref{eq:log-rate}, $Tq_1\to0$, so almost all senders of $s$
are type $\theta_2$. By Corollary~\ref{rx:best-response},
$x\to1$, a contradiction.

\emph{Part~(b).}
Fix $0<\eta<1/3$ and optimal policies with the specified
randomization after $r$. On $[0,\eta]$, uniformly in $x$,
$q_2=O(\log H/T)$ by Corollary~\ref{cor:experiment-rates}(c)
and compactness (pass to a convergent subsequence of $x$'s).
Thus both types' frequencies vanish. It suffices to show
\begin{equation}\label{eq:rate-dominance}
 \inf_{0\le x\le\eta}Tq_1/\log H\longrightarrow\infty .
\end{equation}
Indeed, then $q_2/q_1\to0$ and $Tq_1\to\infty$ uniformly.
By Corollary~\ref{rx:best-response} the receiver population's
probability of $U$ after $s$ in response to these sender frequencies
tends uniformly to zero. By Lemma~\ref{mod:response} this is a
continuous function of $x$, so eventually it maps $[0,\eta]$ into
itself and has a fixed point there. These fixed points tend to zero.

Evaluate the index of $r$ for $\theta_1$ along the hypothetical
sequence in which every response is $D$. Let $k_H=N_\beta^+(1/2)$
on this sequence. A law under which $r$ pays at least $1/2$ on
average must put probability at least $1/4$ on $U$. Applying
Lemma~\ref{sa:crossing} at the point mass on $D$ therefore gives
\[
 k_H\sim\frac{\log H}{\log(4/3)} .
\]
Under the actual response to $r$, the first $k_H$ potential
responses are all $D$ with probability $2^{-k_H}$. On this event
$\theta_1$ uses $r$ at most $k_H$ times. Even if she reaches a tie
earlier, after $k_H$ uses the index of $r$ is strictly below $1/2$
and cannot change again. Putting all these uses first minimizes
the survival-weighted frequency of $s$. Hence, uniformly in $x$,
\begin{equation}\label{eq:rate-run}
 q_1\ge (\gamma/2)^{k_H}=H^{-\kappa+o(1)},
 \qquad \kappa=\frac{\log2}{\log(4/3)}.
\end{equation}
Since $k_H/T\to0$, the survival factor tends to one. This proves
\eqref{eq:rate-dominance} whenever $T\ge H^\alpha$ for fixed
$\alpha>\kappa$.

\emph{Uniform Prior.}
Let $p$ be the probability of $U$ after $r$. Under a uniform prior
for $\theta_1$, her posterior after $k$ observations of $D$ is
$\Beta(1,k+1)$. A further use of $r$ gives expected surplus
$2/(k+2)-1/2$ over $s$. Even if she learned $p$ for free after
this use, the expected continuation surplus would be at most
\[
 H\E[(2p-1/2)_+\mid D^k]
 = H(k+1)\int_{1/4}^1(2p-1/2)(1-p)^k\,dp
 =\frac{2H(3/4)^{k+2}}{k+2}.
\]
Take $k=\lceil(\log H-\log\log H+1)/\log(4/3)\rceil$. This last
bound is at most $(9/8)e^{-1}\log(4/3)+o(1)<1/2$, while the
current expected loss tends to $1/2$. Thus every stopping rule
starting with $r$ has strictly negative expected surplus bounded
away from zero. Its expected discounted duration is at most $H$,
so the index is strictly below $1/2$. The same run argument gives
\begin{equation}\label{eq:rate-uniform}
 q_1\ge(\gamma/2)^k\ge c\left(\frac{\log H}{H}\right)^\kappa
\end{equation}
for some $c>0$. For $T\ge H^\kappa/\log H$ we conclude that
$Tq_1/\log H\ge c(\log H)^{\kappa-2}\to\infty$, proving
\eqref{eq:rate-dominance} also in this case.
\end{proof}

\begin{proof}[Proof of Proposition~\ref{prop:rate-pi}]
We construct a steady state in which player~2 chooses Try after In
with probability at most $1/4$. At any such probability, the true
expected payoff to player~1 from entry is at most $1/2$, compared
with one from Out.

Player~3 strictly prefers Good. Fix optimal policies and let
$c_n(y)$ be player~1's stationary probability of entry when
player~2 chooses Try with probability $y$, and $y_n(c)$
player~2's stationary probability of Try after In when
player~1 enters with probability $c$. Both maps are continuous
by Lemma~\ref{mod:response}. Thus it suffices to show that
$y_n(c_n(y))\le1/4$ for all $y\le1/4$ and all large $n$.

\emph{Player~1.}
Player~1 chooses between a sure payoff of one from Out and
an uncertain payoff from In. Entry has three possible
outcomes, Safe, Try followed by Good, and Try followed by Bad,
with payoffs $0$, $2$, and $0$, respectively. The independent
uniform priors on the probabilities of Try and Good induce
a full-support prior on the simplex of these outcomes.

For $y\le1/4$ the true mean is $2y<1$. A law making entry
worthwhile must put at least half its mass on Try followed by Good.
The true probability of this outcome is $y$, and all remaining
mass is on Safe. Grouping the other outcomes therefore gives
information number $\kl(y\Vert1/2)$, with the minimum achieved by
assigning half the mass to Safe. Since Out pays one for sure,
Corollary~\ref{cor:experiment-rates}(c) gives
\begin{equation}\label{eq:rate-pi-entry}
 \frac{T c_n(y)}{\log H}=\frac1{\kl(y\Vert1/2)}+o(1)
 \qquad (0\le y\le1/4).
\end{equation}
The estimate is uniform since the corollary applies along every
converging sequence of $y$'s in this compact interval. Thus the
ratio is bounded away from zero and above by some $C_1$.

\emph{Player~2.}
Let $X_i$ indicate entry in match $i$ of an infinite sequence of
potential matches. The $X_i$ are i.i.d.\ Bernoulli$(c)$. Write
$S_m=\sum_{i=1}^m X_i$. Until player~2 first plays Try after In, his
belief about the probability of Good remains uniform.
As in Section~\ref{pos:sec:profile}, Try costs $1/4$ today and
even full information about Good is worth at most
$\beta H\widehat c/32$ thereafter, where $\widehat c$ is the
posterior mean of the entry probability. At a first Try in match
$m$, including the current entry, we must therefore have
\[
 \widehat c=\frac{S_m+1}{m+2}\ge\frac8{\beta H},
 \qquad\text{hence}\qquad \frac{S_m}{m}\ge\frac4H ,
\]
since $S_m\ge1$.

Fix $M$ and let $A_m$ be the event that $m$ is the last
date up to $M$ with $S_m/m\ge4/H$. This event depends only on $S_m$
and the later draws. By exchangeability of the first $m$ draws,
\[
 c=\E X_1\ge\sum_{m=1}^M\E[X_1\1_{A_m}]
 =\sum_{m=1}^M\E[(S_m/m)\1_{A_m}]
 \ge\frac4H\Pr\left(\max_{1\le m\le M}S_m/m\ge4/H\right).
\]
Letting $M\to\infty$ bounds the probability of ever playing Try after In
by $cH/4$. After the first Try the expected number of further
visits before death is at most $cT$. Dividing the expected lifetime
number of Try choices by the expected number $cT$ of visits gives
\begin{equation}\label{eq:rate-pi-try}
 y_n(c)\le \frac{(cH/4)(1+cT)}{cT}
 =\frac{H}{4T}+\frac{cH}{4}
 \qquad(c>0).
\end{equation}
The bound extends to $c=0$ by continuity.

\emph{A Fixed Point.}
If $T/H\ge2C_1\log H$, \eqref{eq:rate-pi-entry} and
\eqref{eq:rate-pi-try} give $y_n(c_n(y))\le H/(4T)+1/8\le1/4$
for all $y\in[0,1/4]$ and all large $n$. The composition has a
fixed point there. By \eqref{eq:rate-pi-entry} the resulting entry
probability goes to zero.

If $T/(H\log H)\to\infty$, the same bounds give $y\to0$ at
these fixed points. Hence \eqref{eq:rate-pi-entry} gives
$Tc_n(y)\sim\log H/\log 2$.
\end{proof}

\begin{proof}[Proof of Proposition~\ref{prop:patient}]
Fix $\alpha>\kappa$ and the policy selection. The construction in
Proposition~\ref{prop:rate-signaling}(b) gives steady states converging
to the stated profile along every joint sequence with $T\ge H^\alpha$.
The same holds if receivers choose $U$ after $r$ at even ages and
$D$ at odd ages. Then $U$ has probability $1/(1+\gamma)$, so the
upper bound on $q_1$ still applies, and the lower bound in
\eqref{eq:rate-run} becomes
$(\gamma^2/(1+\gamma))^{k_H}=2^{-k_H}(1+o(1))$
since $k_H=O(\log H)=o(T)$.

For any $\eta>0$, at all sufficiently patient and long-lived
parameter pairs with $T\ge H^\alpha$, some steady state is within
$\eta$ of the target. Otherwise a sequence of exceptions would
contradict the construction. Fix $\delta<1$ sufficiently close to
one. Since $H\le(1-\delta)^{-1}$, the rate inequality holds for
all $\gamma$ sufficiently close to one. A convergent subsequence
of these profiles as $\gamma\uparrow1$ gives a $\delta$-stable
profile at distance at most $\eta$ from the target. Letting $\eta\downarrow0$ and
$\delta\uparrow1$ proves patient stability.
\end{proof}
\section{Supporting Proofs for Section~\ref{sec:signaling}}\label{app:technicalB}

We use the notation and assumptions of Appendix~\ref{app:experiments}.

\subsection{Proof of Proposition~\ref{prop:index-allocation}}
\label{app:proof-allocation}

\begin{proof}
The first assertion follows from the index theorem for independent
arms with bounded rewards \citep{Gittins1979,Whittle1980,Weber1992},
applied to state-conditional expected payoffs. Every highest-index
arm is selected by a state-dependent index policy and hence
maximizes the Bellman equation, so arbitrary history-dependent
tie-breaking among these arms is optimal. A known-payoff arm has
index equal to that payoff.

For necessity, suppose arm $j$ has index strictly below the maximum
at the current state. Offer a bonus $b>0$ on the next use of $j$,
with $b$ smaller than the index gap. Include in the state of $j$
whether the sender has collected the bonus. The arms remain independent.
The index of $j$ rises by at most $b$, since the bonus adds $b$ to
each numerator in \eqref{eq:index-definition} and each denominator
is at least one. An optimal index policy in the modified problem
therefore starts with another arm. Its value is at most $V+\beta b$,
where $V$ is the original optimum, since it can earn the bonus no
earlier than next period. An originally optimal policy starting with
$j$ would earn $V+b$ in the modified problem, a contradiction. An optimal policy can randomize only among optimal initial choices.
The argument applies at every history reached with positive subjective
probability, since the continuation there must also be optimal.
\end{proof}

\subsection{Proof of Lemma~\ref{sa:index}}
\label{app:proof-index}

\begin{proof}
Using the signal once gives the lower bound and no draw pays more
than $M$. Conditional on $z$, any stopping rule earns expected
surplus $(\mu(z)-x)\E_z\sum_{t<\tau}\beta^t$ over $x$, since each
draw is chosen before it is observed. The duration lies in $[1,H]$ in
discounted units. Bounding the surplus above by $H(\mu(z)-x)_+$
and dividing its posterior expectation by expected discounted
duration gives \eqref{sa:index-bounds}.

Stop when cumulative surplus first falls below $-B$. Discounted
surplus is a weighted average of stopped partial sums, with weights
$(1-\beta)\beta^{k-1}$ for $k\ge1$, so it is at least $-B-R$ for
$R=\max_{b\in A}|r_b-x|$. When $\mu(z)\ge x+a$, Hoeffding's inequality
bounds the probability of ever stopping by
$\sum_{k\ge1}\exp[-c(B+ka)^2/k]\le\tfrac12$ for fixed large $B$,
since $(B+ka)^2/k\ge 2Ba+ka^2$. For such $z$, expected discounted
duration is at least $H/2$, so expected surplus is at least $aH/2$. If $G_\beta(\nu)\le x$, the rule has nonpositive expected
surplus under $\nu$, giving \eqref{sa:screening-payoff}.
\end{proof}

\subsection{Proof of Lemma~\ref{sa:information}}
\label{app:proof-information}

\begin{proof}
Choose an open ball $U$ of full-support laws with means above $\sup J$.
Thus $I$ is finite. Compactness and lower semicontinuity of divergence
give attainment, lower semicontinuity of $I$, and the stated zero set.
For any minimizer $z^*$, every $z\in(1-t)z^*+tU$, $0<t<1$,
is strictly feasible and satisfies
$\KL(p\Vert z)\le I(p,x)-\log(1-t)$. Such $z$ remains feasible
nearby and $\KL(\cdot\Vert z)$ is continuous. Letting $t\downarrow0$
gives upper semicontinuity.

With $u=\widehat p_n$, the likelihood relative to its maximum is
$e^{-n\KL(u\Vert z)}$. Its prior integral over $\{\mu\ge x\}$
is at most $e^{-nI(u,x)}$ and at least
$c_\eta e^{-n[I(u,x)+\eta]}$ by taking $-\log(1-t)\le\eta$ above.
Indeed, the balls $(1-t)z^*+tU$ have a fixed positive radius and
hence uniformly positive prior mass by compactness and full support.
Taking $x$ below all payoffs bounds the normalizing integral between
$c_\eta e^{-n\eta}$ and one. This proves \eqref{sa:laplace} and,
since divergence is bounded away from zero for $\|u-z\|_1\ge d$,
also \eqref{sa:posterior-concentration}.
\end{proof}

\subsection{Proof of Lemma~\ref{rx:rare}}
\label{app:proof-rare}

\begin{proof}
Of the $N\sim\mathrm{Bin}(t,\lambda_\theta)$ previous senders of
type $\theta$, let $K$ have sent $s$. Write $z=q_\theta(s)$ and
$A=\sum_j\alpha_{\theta j}$. The reference Dirichlet posterior
for the probability of $s$ has mean $a=(K+\alpha_{\theta s})/(N+A)$
and variance $a(1-a)/(N+A+1)$. The actual posterior has bounded
density relative to it by Assumption~\ref{ass:priors}. Thus Jensen's
inequality and $K\mid N\sim\mathrm{Bin}(N,z)$ give
\[
 \E[(m_{\theta,t}(s)-z)^2\mid N]
 \le C\E\left[\frac{a(1-a)}{N+A+1}+(a-z)^2\,\middle|\,N\right]
 \le C\left(\frac{z}{N+1}+\frac1{(N+1)^2}\right).
\]
Take square roots and average over $N$. The binomial formula gives
$\E[1/(N+1)]\le 1/((t+1)\lambda_\theta)$. Summing over types and
using Cauchy--Schwarz gives
\[
 \E\sum_\theta\lambda_\theta|m_{\theta,t}(s)-q_\theta(s)|
 \le C\left(\sqrt{\frac{r(s)}{t+1}}+\frac1{t+1}\right).
\]
Normalizing the two vectors to sum to one multiplies this bound
by at most $2/r(s)$ by the triangle inequality. Their distance
is also at most two, so $\E\|\widehat w_t(s)-w(s)\|_1
\le C\min\{1,[(t+1)r(s)]^{-1/2}\}$. Averaging over ages gives
\eqref{eq:rx-pop-bound} since
$\eps\sum_{t\ge0}\gamma^t(t+1)^{-1/2}\le C\sqrt{\eps}$.
\end{proof}

\section{Steady-State Limits and Patient Stability}\label{app:construct}

We use the notation of Appendix~\ref{app:stability}.
Proposition~\ref{prop:attainment} assumes \eqref{eq:log-rate}.
The proof of Corollary~\ref{cor:patient-ece} allows arbitrary joint rates.

\subsection{Proof of Proposition~\ref{prop:attainment}}
\label{app:attainment-proof}

\begin{proof}
For each $n$ fix optimal policies and write $Q_n(p),R_n(q)$ for
the stationary sender and receiver responses. By Lemma~\ref{mod:response},
the map
\[
 b=\Psi_n(q,p)=\bigl(Q_n(p),\ (R_n(q)_s)_{s\in U},\
                    (R_n(Q_n(p))_s)_{s\notin U}\bigr)
\]
is continuous. Its fixed points are exactly the steady states for
these policies since $q=Q_n(p)$ at any fixed point.

\emph{A Fixed Point in Payoff Coordinates.}
For each type and each signal in $U\cup\mathcal A$, write $A_i^*$
for the prescribed support $X_\theta$ or $B_s$, and label the
reference choice $0$. Write $x_i$ for a distribution on $A_i^*$. On the product of
these faces use the payoff differences
\[
 d=\bigl(F_{\rm on}(x),\ (G_s(x_s;v^*))_{s\in\mathcal A}\bigr),
 \qquad d_{i0}=0.
\]
With $v^*$ fixed, each block depends on a separate set of probabilities. By (i), (iii)
and the inverse function theorem, the free coordinates in a small
cube $[-a,a]^m$ determine $x(d)$ continuously, with full support on
each $A_i^*$ and the candidate play at $d=0$. Here $m$ counts the free coordinates.

Give each choice $j\notin A_i^*$ probability $z_{ij}\in[0,\rho]$
and distribute the remaining mass according to $x_i(d)$. Allow
arbitrary responses at $\mathcal D$. Write $y=(q,p)$ for this
profile. Choose $a,\rho>0$ small enough to leave positive mass on
each prescribed choice and keep the frequency of each used signal
bounded away from zero. Preserve the strict comparisons in (i)--(iii),
evaluating $w_s$ at $v^*$. Also require every unused signal to pay
each type less than her reference signal throughout the box.
This is possible by continuity (Lemma~\ref{sa:information}), since at
$s\in\mathcal D$ even the highest possible payoff is below $v_\theta^*$
for each type.

Given $b=\Psi_n(y)$, set responses at $\mathcal D$ to $b_s$,
replace $z_{ij}$ by $\min\{\rho,b_{ij}\}$ and project each
$d_{ij}+y_{ij}-b_{ij}$ onto $[-a,a]$ to update the free differences.
Brouwer's theorem gives a fixed point on this product of boxes and simplexes.
For each free $d_{ij}$, $y_{ij}-b_{ij}$ is zero in the interior,
nonnegative at $a$ and nonpositive at $-a$.
Thus $d_i\cdot(y_i-b_i)\ge0$ on each prescribed support.

\emph{Limits of the Fixed Points.}
Write $y^n=(q^n,p^n)$ for the profiles at the auxiliary fixed points.
Take any convergent subsequence of fixed points and outputs, dropping
superscripts for limits. If $b_i$ is supported on $A_i^*$,
then $z_i=0$ since $z_{ij}^n\le b_{ij}^n$ outside $A_i^*$.
Thus $y_i=x_i(d)$ has full support on $A_i^*$. If $b_i$ also
maximizes payoffs with differences $d_i$ there, the inequality
$d_i\cdot(y_i-b_i)\ge0$ forces all these choices to tie, so $d_i=0$.

Apply this observation first to types and used signals. By
Lemma~\ref{rx:uniform-nash} and Corollary~\ref{rx:best-response},
their limiting outputs are best replies. The strict comparisons in
(i)--(ii) exclude choices outside the prescribed supports. Thus
the on-path probabilities are $x_i(d)$ and their payoff differences
are exactly the corresponding coordinates of $F_{\rm on}(x(d))$.
It follows that the on-path block of $d$ vanishes, giving $q=q^*$,
$p_s=p_s^*$ for $s\in U$ and sender payoffs $v^*$.

Now fix $s\in\mathcal A$. All types strictly lose by sending $s$.
By Corollary~\ref{cor:experiment-rates}(a), under $Q_n(p^n)$ the
frequency of $s$ divided by $\eps_n$ diverges and the conditional
type distribution converges to $w_s(p_s;v^*)$. Thus $b_s$ best
responds to this belief by Corollary~\ref{rx:best-response}.
Condition (iii) excludes outside actions, so $z_s=0$ and the
relevant differences are $G_s(x_s(d);v^*)$. The same observation
gives $d_s=0$.

Hence $d^n,z^n\to0$. Eventually no bound on $d$ or upper cap on
$z$ binds, so $y^n=b^n$, including at the reference choices since
probabilities sum to one. These steady states have the claimed
limits. Lemma~\ref{mod:response} supplies any initial terms.
\end{proof}

\subsection{Proof of Corollary~\ref{cor:patient-ece}}
\label{app:patient-ece}

Within $\mathcal P^*$, exclude sender payoff ties across terminal
histories for each type. Also exclude receiver ties at the finitely
many on-path posteriors under pure sending. Pure sending then implies
the condition of Corollary~\ref{cor:reference}. Conversely, at a Nash
profile satisfying it, replies used at $r_\theta$ give type $\theta$
at least $v_\theta$ and average $v_\theta$. Thus the receiver is
pure there. If any type mixes, halve all $q_\theta(s)$ with
$s\ne r_\theta$ and transfer the difference to $r_\theta$. Sender
indifferences are unchanged. No used signal where the receiver mixes
is an $r_\theta$, so every receiver indifference equation is halved.
This gives a second solution to $F_{\rm on}=0$ on the same supports,
contrary to Lemma~\ref{gen:lem:onpath}(1).

Theorem~\ref{thm:characterization} gives the equivalence of (ii) and (iii).
Every patiently stable profile is a joint limit by a diagonal argument.
Conversely, suppose the outcome is a limit at every joint rate
under the fixed policy selection. Apply the last paragraph of the
proof of Proposition~\ref{prop:patient} with distances measured
between outcomes and no rate restriction. By compactness of profiles
and continuity of the outcome map, a patiently stable profile
induces this outcome.

\emph{Necessity.} A joint limit with pure sending is Nash by
Corollary~\ref{rx:nash-limit}. The proof of Corollary~\ref{cor:reference}
bounds the error probability in \eqref{eq:sandwich-upper} by $o(\eps_n)$
at every joint rate. This replaces Lemma~\ref{lem:comparable-error}
in the proof of Corollary~\ref{cor:experiment-rates}(a), so the
proof of Theorem~\ref{thm:characterization}(a) applies at every joint rate.

\emph{Sufficiency.} For an ECE with each type sending $r_\theta$, conditions (i)--(iii)
of Proposition~\ref{prop:attainment} hold as in Theorem~\ref{thm:characterization}(b).
Construct the auxiliary fixed points of
Online Appendix~\ref{app:attainment-proof}. Throughout the box each
used signal has frequency bounded away from zero and a strict best
reply. By Lemma~\ref{rx:rare} and Markov's inequality, $R_n(q^n)$ puts
$O(\sqrt{\eps_n})$ mass on other replies, as does $p^n$ since
$z_{ij}^n\le b_{ij}^n$. Thus $r_\theta$ remains strictly optimal and
pays $v_\theta^*$ except with probability $O(\sqrt{\eps_n})$.
Along any convergent subsequence the union bound in the proof of
Corollary~\ref{cor:reference} therefore replaces Lemma~\ref{lem:comparable-error}
in the proof of Corollary~\ref{cor:experiment-rates}(a) at each $s\in\mathcal A$.
The rest of the proof is unchanged.\hfill$\square$

% ----------------------------------------------------------------------
% Bibliography for a stand-alone build from this .tex file.
% The following block never overwrites an existing bibliography.
\newif\ifmakeoffpathbib
\IfFileExists{Off_Path_References.bib}{}{\makeoffpathbibtrue}
\ifmakeoffpathbib

\fi
\end{document}